\documentclass[11pt]{article}
\usepackage{amsfonts,amsthm,amssymb}
\usepackage[pdftex]{graphicx}
\usepackage{cite}
\usepackage{color}
\usepackage[fleqn]{amsmath}
\usepackage{hyperref}
\usepackage{url}
\usepackage{doi}

\newcommand{\be}{\begin{eqnarray}}
\newcommand{\ee}{\end{eqnarray}}
\newcommand{\bez}{\begin{eqnarray*}}
\newcommand{\eez}{\end{eqnarray*}}
\renewcommand{\d}{\mathrm{d}}
\newcommand{\bd}{\bar{\mathrm{d}}}
\theoremstyle{definition}
\newtheorem{theorem}{Theorem}[section]
\newtheorem{proposition}[theorem]{Proposition}
\newtheorem{corollary}[theorem]{Corollary}
\newtheorem{remark}[theorem]{Remark}
\newtheorem{example}[theorem]{Example}
\newtheorem{lemma}[theorem]{Lemma}

\numberwithin{theorem}{section}
\numberwithin{equation}{section}
\renewcommand{\theequation} {\arabic{section}.\arabic{equation}}
\allowdisplaybreaks

\begin{document}
\title{\bf From the first negative flow to \\ a generalization of the ncAKNS hierarchy: \\ Vectorial Darboux transformations} 
\author{
 {\sc Folkert M\"uller-Hoissen}$^1$ and {\sc Rusuo Ye}$^2$ \\ \small 
 $^1$ Institut für Theoretische Physik, Friedrich-Hund-Platz 1,
 37077 G\"ottingen, Germany \\
 \small  E-mail: folkert.mueller-hoissen@phys.uni-goettingen.de \\
 \small $^2$ College of Mathematics and Physics, Wenzhou University, Wenzhou 325035, PR China \\
 \small E-mail: rusuoye@163.com
}

\date{} 

\maketitle

\begin{abstract}
The first member of the ``negative" AKNS hierarchy, often denoted as AKNS(-1) and also known as the ``generalized coupled (integrable) dispersionless" (generalized CID or CD) system, is a well-studied integrable system. The present work explores 
``noncommutative" generalizations and hierarchies, and derives corresponding \emph{vectorial} binary Darboux transformations. As a concrete application of the latter and guiding example, we present a comprehensive exploration of exact solutions, generated from trivial seed and also from a plane wave solution, for a complex conjugation reduction of AKNS(-1), extending earlier results for the focusing version of this system and now also treating the defocusing case. 
From the ``noncommutative" AKNS(-1) (ncAKNS(-1)) system, in particular 2-component vector versions of the generalized CID system and its reductions are obtained by use of quaternions.
Furthermore, a Miura transformation from the ``noncommutative" generalization of the first negative flow of the Kaup-Newell (KN) hierarchy to the ncAKNS(-1) system is presented. 
A substantial part of this work is devoted to an exploration 
of a generalization and extension of the AKNS hierarchy, which has been obtained previously using bidifferential calculus. This consists of two integrable hierarchies of compatible flows and an infinite family of ``mixed flows", relating them and forming a ``conditional hierarchy" in the sense that there are necessary compatibility conditions, which are satisfied if the dependent variable is a solution of the two integrable hierarchies.
From one branch of the family of mixed flows 
we recover the negative AKNS hierarchy in the usual commutative algebra setting. But the mixed flows comprise much more.    
A vectorial binary Darboux transformation is presented for the  whole extended generalized AKNS hierarchy, and also for its Miura-dual, which is a generalization of the ncKN hierarchy. 
\end{abstract}

\section{Introduction}
Among the most familiar (completely) integrable systems are the \emph{generalized coupled (integrable) 
dispersionless\footnote{This seems to be a misnomer, since these equations are actually dispersive.} (CID, or CD) equations}  
 \cite{Konno+Oono94,Konno+Kaku95,Konno+Kaku96,Kaku+Konno96_2}  
\be  
 f_{xt} + 2 a \, f = 0  \, , \qquad      
 u_{xt} + 2 a \, u = 0  \, ,  \qquad
 a_t = (f u)_x  \, , 
  \label{AKNS(-1)}
\ee
where $f,u,a$ are real or complex functions of independent real variables $x$ and $t$, 
and a subscript indicates a partial derivative with respect to the corresponding independent variable.\footnote{We note that (\ref{AKNS(-1)}) is invariant under coordinate transformations 
$x \mapsto x'$ if $f$ and $u$ are treated as scalars and if  
the function $a$ transforms as $a \mapsto a' = (\partial x/\partial x') \, a$.}  
The system (\ref{AKNS(-1)}) is (completely) integrable in the sense of possessing a Lax pair, i.e., it is the compatibility condition of a linear system. It actually appeared much earlier in \cite{AKNS73} (see (7) therein) and was later recognized as the first member of the so-called ``negative AKNS hierarchy" \cite{Kamc+Pavl02,AFGZ00,AGZ05,AGZ06a,ZJZ09,JZZ09,Li16}, sometimes denoted as AKNS(-1).
In \cite{DMH10AKNS} (also see \cite{Veks12}) negative flows have been obtained in a way different from older approaches, where  
``negative" stems from an extension of the parameter-dependence of the Lax pairs of the original (``positive") AKNS hierarchy to inverse powers, respectively to inverse powers of a recursion operator. We will show in Section~\ref{sec:AKNS_hier} 
that the construction in \cite{DMH10AKNS} actually leads to a much bigger hierarchy. 

(\ref{AKNS(-1)}) has been explored in many publications. 
In \cite{Konno+Kaku95,Konno+Kaku96}, soliton solutions were found by application of the inverse scattering method, also see \cite{Saba+Isma26}. 
A Lagrangian and Hamiltonian has been provided in \cite{Kaku+Konno96}. 
In \cite{Alag+Pors97} (also see \cite{Bane95}), the Painlev\'e property of (\ref{AKNS(-1)}) has been verified, also see \cite{Fu+Mao12}. In \cite{Zhao+Lu99} the Wahlquist-Estabrook prolongation method has been applied, including the derivation of a Lax pair. A class of solutions of (\ref{AKNS(-1)}) has been obtained, via a hodograph (or ``reciprocal") transformation, from a subclass of solutions of a 2-component generalization of the Camassa-Holm equation \cite{CLZ06}, also see \cite{AGZ05,AGZ06a,Li+Wu22}. Kink-type solutions of 
(\ref{AKNS(-1)}) were found in \cite{NHM09}. 
Soliton solutions were derived in \cite{ZJZ09,JZZ09,WTLQJ10} via bilinearization and use of Hirota's direct method. An infinite set of conservation laws was obtained in \cite{WTLQJ10}. 
Travelling wave solutions (also see \cite{LYG12}) were found in \cite{LZL11} in terms of Jacobi elliptic functions. Some special exact solutions were found in \cite{DYW11} by using a certain ansatz and solutions of a Riccati equation. In \cite{Li16} algebro-geometric solutions of the whole hierarchy, to which (\ref{AKNS(-1)}) belongs, were obtained. In  \cite{DMH10AKNS,Mats11} a 2-component short pulse equation was shown to be related to (\ref{AKNS(-1)}) by a hodograph transformation.
A Darboux transformation has been derived in \cite{Zhaq11} 
(also see \cite{Riaz+Hass18,Riaz19,Huang+Li22}), a binary Darboux transformation in \cite{Amja+Khan21}. 
A generalization of (\ref{AKNS(-1)}) to higher dimensions appeared in \cite{CJW24}. 

The system (\ref{AKNS(-1)}) admits two important reductions.\footnote{Nonlocal variants of these reductions can be considered as well \cite{JHZ17,CDLZ18,CLZ19,JYZ20,WWZ20}.}
Imposing
\be
     u = \epsilon \, f \, ,  \label{KO-reduction}
\ee
where $\epsilon = \pm 1$ distinguishes the ``focusing" ($\epsilon=1$) and the ``defocusing" ($\epsilon=-1$) cases, 
results in the Konno-Oono or CD (CID) system \cite{Konno+Oono94}
\be
 f_{xt} + 2 a \, f = 0  \, , \qquad 
 a_t = \epsilon \, (f^2)_x \, .   \label{KO}
\ee
For real $f$ and $\epsilon = 1$, and with appropriate boundary conditions, it is equivalent to the sine-Gordon equation \cite{Kotl94,Hiro+Tsuj94,Konno+Oono94b}, which in turn is related by a hodograph transformation to the real short pulse equation \cite{Yosh07,Sako+Sako07}. The latter is also known as the cubic Rabelo equation \cite{Sako+Sako07}. 
In \cite{Konno+Oono94} single soliton solutions were obtained by use of the inverse scattering method. 
In \cite{ACN04,Alag+Pors96} the Painlev\'e property was verified, a B\"acklund transformation derived, and single solitons with its help. 
A Darboux transformation for (\ref{KO}) has been derived in \cite{Chen+Li07}, revovering the previously found single solitons and presenting moreover a double soliton solution, also see \cite{Riaz+Hass18,Riaz19}. 
A bilinearization (correcting that in \cite{Alag+Pors96}), which allows to apply Hirota's direct method, was achieved in \cite{Yong+Chen08}.
This method has also been used in \cite{ZJZ09} (Appendix B therein) and 
\cite{WTLQJ10} to generate soliton solutions.
An integrable discretization has been presented in \cite{Vine+Yu13a}, 
and in \cite{Vine+Yu13b} for (\ref{AKNS(-1)}), using Hirota's bilinearization, also see \cite{AHM24}.

Another reduction,
\be
     u = \epsilon \, f^\ast \, ,  \label{CCD-reduction}
\ee
where $f^\ast$ denotes the complex conjugate of $f$ (now a complex function), leads to the \emph{complex coupled dispersionless} (CCD) equations
\cite{Kotl94,Konno95}
\be
 f_{xt} + 2 a \, f = 0  \, , \qquad 
 a_t = \epsilon \, (f^\ast f)_x 
  \, ,    \label{CCD}
\ee
where $a$ is a \emph{real} function.\footnote{According to a Painlev\'e test, (\ref{CCD}) is not integrable if $a$ is allowed 
to be complex \cite{Sako22}. Also see Appendix~\ref{app:CCD_beyond_integrability}.}
For $\epsilon=1$, it is related 
to the Pohlmeyer-Lund-Regge model and the Getmanov equation  \cite{Kotl94,IKK98pre,IKK98}.  
The system (\ref{CCD}) describes, for example, a current-fed string moving in three-dimensional Euclidean space, interacting with an external magnetic ﬁeld \cite{Kaku+Konno99,Kaku+Konno02}. Soliton solutions were obtained via Hirota's direct method in \cite{ZJZ09} (Appendix B therein). 
A Darboux transformation has been exploited in \cite{Riaz+Hass18,Riaz19} 
to generate soliton solutions from trivial seed and in \cite{Chang+Zhaq25}
with a Jacobi elliptic function seed solution. 
A generalized\footnote{Since iteration of the original Darboux transformation requires a different value of the spectral parameter in each step, V.B. Matveev introduced a generalization that allows to treat the ``multiple pole" case. See \cite{Matv92} for the KdV case, and also \cite{GLL12} for a related limit procedure. } 
Darboux transformation was applied in \cite{Zhaq12} to generate higher order rogue wave solutions on a plane wave background, also see \cite{Yao+Wen25}. 
A hodograph transformation between (\ref{CCD}) (with $\epsilon=1$) and  
the Sch\"afer-Wayne short pulse equation appeared in \cite{KBK08}. 
A corresponding relation with a complex short pulse equation has been established and exploited in \cite{SFO16,FLZ16,FMO17}, 
also see \cite{HJY21}.  

The system (\ref{AKNS(-1)}) has been generalized to
\be
   \Phi_{xt} = \frac{1}{2} \, \big[ \, [ J , \Phi ] \, , \, \Phi_x \big]    \label{genAKNS(-1)}
\ee
with an $m \times m$ matrix $\Phi(x,t)$ of functions and a constant $m \times m$ matrix $J$ \cite{Kaku+Konno96,Kaku+Konno97,Kaku+Konno99,IKK99,KBK06,KBBK09,Hass09,Haid+Hass12,DMH10AKNS,DKMH11acta,MH23}.
We recover (\ref{AKNS(-1)}) by choosing $m=2$ and $J = \mathrm{diag}(1,-1)$, 
writing
\be
\Phi = \left( \begin{array}{cc} \int^x a \, dx & f \\[4px]
	u & - \int^x \tilde{a} \, dx \end{array} \right)  \label{Phi_decomp}
\ee
and setting $\tilde{a} = a$.\footnote{The reduction to the CCD equations (\ref{CCD}) is obtained via 
$\Phi^\dagger = A \, \Phi \, A$, where $A = \mathrm{diag}(1,\epsilon)$ and $^\dagger$ denotes Hermitian conjugation (transposition and complex conjugation).} 
More generally, in (\ref{genAKNS(-1)}) we may consider matrices over any (possibly noncommutative) unital associative algebra $\mathcal{A}$ over the field $\mathbb{C}$ of complex numbers, with multiplicative identity element $\boldsymbol{1}$. 
We note that (\ref{genAKNS(-1)}) 
is invariant under $J \mapsto J + c \, \boldsymbol{1}_m$ with any $c \in \mathbb{C}$ (or, more generally, any $c$ in the center of $\mathcal{A}$).
Moreover, (\ref{genAKNS(-1)}) is invariant under similarity transformations of $\Phi$ and $J$ with any invertible constant $m \times m$ matrix over $\mathcal{A}$.   
If $\mathcal{A}$ is the algebra of complex functions on $\mathbb{R}^2$, the latter implies that $J$ can be restricted 
to Jordan normal form, and because of the first symmetry one eigenvalue of $J$ can be set to $0$, without restriction of generality. Moreover, by a simultaneous real scaling of $x$ and $t$, we can achieve that one of the remaining non-zero eigenvalues has real part equal to $1$. 
If (\ref{genAKNS(-1)}) is restricted to be real, or if $J$ is restricted to be Hermitian, then for $m=2$, up to equivalence, there are only two cases, $J = \mathrm{diag}(1,-1)$ (or equivalently $J = 2 \, \mathrm{diag}(1,0)$) and 
$J$ a Jordan block with eigenvalue $0$. The latter case is of little 
interest, however, see Appendix~\ref{app:phi_eq_m=2_J_Jordan}. For $m>2$, there are more inequivalent choices of the constant matrix $J$, of course, and we have to deal with more dependent variables.

Equation (\ref{genAKNS(-1)}) makes sense with $\Phi$ and $J$ taking values in any Lie algebra. In this work, however, we consider them with values 
in an associative algebra.
 
An important and widely used method to generate exact solutions, in particular multi-solitons, of an integrable system is the Darboux transformation \cite{Matv+Sall91}. 
Whereas the classical Darboux transformation has to be iterated in order to generate multiple solitons (on a given ``background" solution), a \emph{vectorial} Darboux transformation (see \cite{Manas96} for the case of the scalar Nonlinear Schr\"odinger (NLS) equation) achieves this in a single step. Moreover, solutions associated with a \emph{multiple} spectral parameter (``multiple pole" solutions in the language of inverse scattering),
notably higher order rogue waves, are reached directly, without the need of modifying the method or taking certain limits of parameters in the directly obtained class of multiple soliton solutions.  

A particular feature of vectorial Darboux transformations is the appearance of a matrix Sylvester equation (or an operator generalization of it). Whereas ``ordinary" multi-soliton solutions are obtained under an assumption (``spectrum condition") guaranteeing that this equation possesses a unique solution, there are relevant solutions, which are  recovered in this approach by elaborating ``degenerate" cases of the Sylvester (in this work, Lyapunov) equation, and apparently hitherto unknown solutions result in this way. This has been shown recently for the Fokas-Lenells equation \cite{MH+Ye25FL,MH+Ye26}. A particularly nice feature of vectorial Darboux transformations is a superposition property: data sets of solutions, generated from the same seed solution, can be easily combined, so that the new data set determines a solution, which is a kind of nonlinear superposition of the two constituent solutions (see Remark~\ref{rem:superposition} below).

For (\ref{AKNS(-1)}), a vectorial binary Darboux transformation has been derived in \cite{MH23} and reduced to a corresponding vectorial Darboux transformation for the focusing version of (\ref{CCD}), i.e., with $\epsilon = 1$.
The present work in particular extends the previous treatment \cite{MH23} of the focusing case of (\ref{CCD}) by elaborating also ``degenerate" cases of the Lyapunov equation. Furthermore, it extends the analysis to the defocusing case. In Section~\ref{sec:DT} we recall the vectorial binary Darboux transformation for (\ref{AKNS(-1)}) and deduce from it vectorial Darboux transformations for the systems (\ref{KO}) and (\ref{CCD}). 
Concerning the concrete generation of exact solutions via the vectorial Darboux transformation,  in 
Section~\ref{sec:CCD_solutions} we restrict our considerations to (\ref{CCD}). Various classes of solutions are presented in Section~\ref{subsec:trivial_seed}, obtained from the trivial seed solution. In Section~\ref{subsec:pw_seed}, we elaborate corresponding classes generated from a plane wave seed solution.  

In Section~\ref{sec:ncAKNS(-1)} we consider a ``noncommutative" version\footnote{A ``noncommutative equation" is short for 
an equation with dependent variables in an associative and typically 
noncommutative algebra, e.g., a matrix version of a scalar equation. Alternatively, it is called ``non-Abelian equation".} 
(ncAKNS(-1) system) of (\ref{AKNS(-1)}), derived from (\ref{genAKNS(-1)}), 
also see \cite{Hass09,Haid+Hass12,SGX19,SGXL19}.   
We establish a corresponding vectorial binary Darboux transformation, based on results in \cite{MH23}. In particular, the family of integrable equations, reached in this way, include 2-component vector generalizations of (\ref{KO}) and 
(\ref{CCD}) that inherit corresponding vectorial Darboux transformations. The 2-component vector version of (\ref{CCD}) has been, apparently first, proposed in \cite{Yu+Lao16}, also see \cite{XYZ16,Sarf+Sale18,SFZ22}.  

In Section~\ref{subsec:relations}, we show that the ncAKNS(-1) system is related by a Miura transformation to a noncommutative version (ncKN(-1) system) of the first flow of the ``negative" Kaup-Newell hierarchy. We obtain a vectorial binary Darboux transformation, which simultaneously serves ncAKNS(-1) and ncKN(-1). 

Furthermore, in Section~\ref{sec:AKNS_hier} we consider an extension of (\ref{genAKNS(-1)}) to an infinite family of what we call ``mixed flows" (also see \cite{DMH10AKNS}). We find that they do \emph{not} commute, but their noncommutativity vanishes if the dependent variables also satisfy equations of a hierarchy, from which one recovers the ``positive" AKNS hierarchy, or from a hierarchy, which can be cast into the form of the nonlinear part of the noncommutative potential Kadomtsev-Petviashvili (ncKP) hierarchy. We show explicitly how, in the case $m=2$ and the (commutative) algebra of functions (of all independent variables), the second and third flows of the negative AKNS hierarchy are recovered.

Commonly, an \emph{integrable hierarchy} means an infinite family of compatible, i.e. mutually commuting flows (here systems of PDEs), with increasing complexity. The mixed flows rather form a ``conditional hierarchy", the flows only commute if  additional equations are satisfied. We will nevertheless take the freedom to simply speak of a hierarchy also in the latter case. 

Finally we are led to an extended generalized\footnote{Here ``generalized" refers to the freedom of 
choosing any constant matrix $J$.} AKNS hierarchy, for which we establish a vectorial binary Darboux transformation. 
Following \cite{DMH10AKNS}, Section~\ref{sec:AKNS_hier} in particular presents a different view of negative AKNS flows and 
reveals a crucial structure: they mediate between two separate hierarchies (now in the strict sense). We also consider the ``Miura-dual" of the extended generalized AKNS hierarchy in Section~\ref{sec:dual_hier}. 
All this, and further results, considerably extend previous results in \cite{DMH10AKNS}. 

Sections~\ref{sec:DT} - \ref{sec:CCD_solutions}, Section~\ref{sec:ncAKNS(-1)}, and Sections~\ref{sec:AKNS_hier} - \ref{sec:dual_hier}, can be read independently.  
Section~\ref{sec:conclusion} contains some conclusions and further remarks.

\section{A vectorial Darboux transformation for the CID system} 
\label{sec:DT}
We recall the \emph{vectorial} binary Darboux transformation derived in \cite{MH23} for the system (\ref{AKNS(-1)}).

\begin{theorem}
\label{thm:AKNS(-1)}
Let $a_0, f_0, u_0$ be a solution of (\ref{AKNS(-1)}). For $n \in \mathbb{N}$, 
let $\theta_i$ and $\eta_i$, $i=1,2$, be $n$-component row, respectively column, vector solutions of the linear system
\bez
    &&   \theta_{1x} \Delta = - a_0 \, \theta_1 - f_{0x} \, \theta_2 \, , \qquad
    \theta_{2x} \Delta = a_0 \, \theta_2 - u_{0x} \, \theta_1 \, , \nonumber \\  
    &&  \theta_{1t} = \frac{1}{2} \theta_1 \Delta + f_0 \, \theta_2  \, , \hspace{1.3cm}
    \theta_{2t} = - \frac{1}{2} \theta_2 \Delta - u_0 \, \theta_1  \, , \nonumber \\
    && \Gamma \, \eta_{1x} = a_0 \, \eta_1 + u_{0x} \, \eta_2  \, , \hspace{1.cm}
        \Gamma \, \eta_{2x} =  - a_0 \, \eta_2 + f_{0x} \, \eta_1   \, , \nonumber \\
    && \eta_{1t} = - \frac{1}{2} \Gamma \, \eta_1 + u_0  \, \eta_2  \, , \hspace{1.1cm}
       \eta_{2t} = \frac{1}{2} \Gamma \, \eta_2 - f_0 \, \eta_1  \, , 
\eez
where $\Delta$ and $\Gamma$ are invertible constant $n \times n$ matrices. 
Let $\Omega$ be an invertible $n \times n$ matrix solution of the linear equations
\be
    &&     \Gamma \, \Omega - \Omega \, \Delta = \eta_1 \theta_1 + \eta_2 \theta_2 \, , \label{Sylv} \\
    &&    \Omega_x \Delta = - \eta_{1x} \theta_1 - \eta_{2x} \theta_2 \, , \qquad
    \Omega_t = - \frac{1}{2} \eta_1 \theta_1 +  \frac{1}{2} \eta_2 \theta_2 \, .  \label{Omega_diff_eqs}
\ee
Then, wherever $\Omega$ is invertible, 
\be
   a = a_0 - (\theta_1 \Omega^{-1} \eta_1)_x \, , \qquad
   f = f_0 - \theta_1 \Omega^{-1} \eta_2 \, , \qquad
   u = u_0 - \theta_2 \Omega^{-1} \eta_1  \, ,      \label{f,u_new_solutions}
\ee
also constitutes a solution of (\ref{AKNS(-1)}). \hfill $\qed$
\end{theorem}
\vskip.3cm

Imposing the complex conjugation reduction condition (\ref{CCD-reduction}), 
the system (\ref{AKNS(-1)}) reduces to (\ref{CCD}). 
In order to implement the reduction in the solution-generating method, we set
\be
    \theta_1 = \eta_1^\dagger \, , \qquad  \theta_2 = \epsilon \,  \eta_2^\dagger 
    \, , \qquad \Delta = - \Gamma^\dagger \, .
                \label{conj_red}
\ee
Then, if $f_0,u_0$ satisfy (\ref{CCD-reduction}), the expressions for $f$ and $u$ in (\ref{f,u_new_solutions}) also satisfy (\ref{CCD-reduction}) if
\bez
  \eta_1^\dagger (\Omega^\dagger)^{-1} \eta_2 = \eta_1^\dagger \Omega^{-1} \eta_2 \, .
\eez
If $a_0$ is real, then $a$ given by the expression in (\ref{AKNS(-1)}) is also real if
\bez
    \eta_1^\dagger (\Omega^\dagger)^{-1} \eta_1 = \eta_1^\dagger \Omega^{-1} \eta_1 \, .
\eez
Both conditions are fulfilled if $\Omega$ is Hermitian, which we will assume in the following. If $a_0$ is \emph{real}, then also $a$, given in (\ref{f,u_new_solutions}).

\begin{corollary}
\label{cor:CCD_vDT}
Let $a_0,f_0$ be a solution of (\ref{CCD}) with real $a_0$. For $n \in \mathbb{N}$, let $n$-component column vectors $\eta_i$, $i=1,2$, 
be solutions of the linear system
\be 
     && \Gamma \, \eta_{1x} = a_0 \, \eta_1 + \epsilon \, f^\ast_{0x} \, \eta_2 \, , \qquad
            \Gamma \, \eta_{2x} = - a_0 \, \eta_2 + f_{0x} \, \eta_1  \, , \label{eta_x} \\
      && \eta_{1t} = - \frac{1}{2} \Gamma \, \eta_1 + \epsilon \, f^\ast_0 \, \eta_2   \, , \qquad
       \eta_{2t} = \frac{1}{2} \Gamma \, \eta_2 -  f_0 \, \eta_1  \, , \label{eta_t}
\ee
where $\Gamma$ is an invertible constant $n \times n$ matrix.
Furthermore, let $\Omega$ be an invertible solution of the Lyapunov equation
\be
  \Gamma \, \Omega + \Omega \, \Gamma^\dagger 
   = \eta_1 \eta_1^\dagger + \epsilon \, \eta_2 \eta_2^\dagger \, ,  \label{Lyap} 
\ee
and 
\be
    &&  \Omega_x  \Gamma^\dagger=  \eta_{1x} \eta_1^\dagger + \epsilon \, \eta_{2x} \eta_2^\dagger  \,   \, , \label{Omega_x} \\
    &&  \Omega_t = - \frac{1}{2} \eta_1 \eta_1^\dagger + \frac{1}{2} \, \epsilon \,  \eta_2 \eta_2^\dagger \, .  \label{Omega_t}
\ee
If furthermore 
\be
    \Omega^\dagger = \Omega \, ,   \label{Omega_herm}
\ee
then, wherever $\Omega$ is invertible, 
\be
    a = a_0 - (\eta_1^\dagger \, \Omega^{-1} \eta_1)_x \, , \qquad   
    f = f_0 - \eta_1^\dagger \, \Omega^{-1} \, \eta_2    \label{a,f_new_solution}
\ee
is also a solution of (\ref{CCD}) with real $a$. 
\begin{proof}
This follows straightly from Theorem~\ref{thm:AKNS(-1)} by using 
(\ref{CCD-reduction}) and (\ref{conj_red}). 
\end{proof} 
\end{corollary}

Without restriction of generality, in the preceding theorem $\Gamma$ can be restricted to Jordan normal form. 

\begin{remark} 
Using a familiar formula for the determinant of a $2 \times 2$ block matrix,
$f$ in (\ref{a,f_new_solution}) can be expressed as
\bez
    f = \frac{1}{\det(\Omega)} \, \det\left( \begin{array}{cc} \Omega & \eta_2 \\ \eta_1^\dagger & f_0 \end{array} \right) \, .
\eez
\hfill $\Box$
\end{remark}

\begin{remark} 
Corollary~\ref{cor:CCD_vDT} generates complex functions $f$, which have the remarkable property that $f_{xt}/f$  is real (in any open set of $\mathbb{R}^2$ where $f \neq 0$). 
\hfill $\Box$ 	
\end{remark}

\begin{remark}
(\ref{Lyap}), (\ref{Omega_x}) and (\ref{Omega_t}) imply 
\bez
  \Omega_x^\dagger = \Omega_x \, , \qquad  
  \Omega_t^\dagger = \Omega_t \, , 
\eez
so that the derivatives of $\Omega$ are Hermitian.  
(\ref{Omega_x}) thus implies
\be
   \Gamma  \Omega_x =  \eta_1 \eta_{1x}^\dagger + \epsilon \, \eta_2 \eta_{2x}^\dagger  \, .  \label{Omega_x_ha}
\ee 
Adding (\ref{Omega_x}) and (\ref{Omega_x_ha}) yields the $x$-derivative of the Lyapunov equation (\ref{Lyap}). If the spectrum condition $\mathrm{spec}(\Gamma) \cap \mathrm{spec}(-\Gamma^\dagger) = \emptyset$ holds, then the Lyapunov equation (\ref{Lyap}) implies that $\Omega$ is Hermitian and, moreover, that (\ref{Omega_x}) and (\ref{Omega_t}) are satisfied. 
\hfill $\qed$
\end{remark}

\begin{proposition}
\label{prop:linsys_decoupled}
If $a_0, f_0$, with $f_0 \neq 0$ and real $a_0$, solve (\ref{CCD}), then the linear system (\ref{eta_x}), (\ref{eta_t}) 
is equivalent to
\be
   && \eta_{1tt}  - \frac{f_{0t}^\ast}{f_0^\ast} \, \eta_{1t} -  \Big( \frac{1}{4} \Gamma^2 
           +  \frac{f_{0t}^\ast}{2 f_0^\ast} \Gamma - \epsilon \, |f_0|^2 1_n \Big)  \, \eta_1 = 0 \, , \label{eta_tt} \\
   &&  \Gamma \, \eta_{1x} - \frac{f_{0x}^\ast}{f_0^\ast} \eta_{1t} - \Big( a_0 1_n 
       + \frac{f_{0x}^\ast}{2 f_0^\ast} \Gamma \Big) \, \eta_1 = 0  \, ,  \label{eta_x_eta_t} \\
   && \eta_{2} = \frac{\epsilon}{f_0^\ast} \, (\eta_{1t} + \frac{1}{2} \Gamma \, \eta_1) \, , \label{eta2}
\ee
where $1_n$ denotes the $n \times n$ identity matrix.
\end{proposition}
\begin{proof}
This is easily verified.
\end{proof}

\begin{remark}
	\label{rem:superposition}
Vectorial Darboux transformations possess a \emph{superposition property}. In the 
case under consideration, let $(\Gamma^{(i)},\eta^{(i)}_1,\eta^{(i)}_2,\Omega^{(i)})$,
$i=1,2$, be data that determine solutions $a^{(i)},f^{(i)}$ of 
(\ref{CCD}), with the same seed solution $a_0,f_0$. Let
\bez
	\Gamma = \left( \begin{array}{cc} \Gamma^{(1)} & 0 \\
		0 & \Gamma^{(2)} \end{array} \right) \, , \quad
	\eta_1 = \left(\begin{array}{c} \eta^{(1)}_1 \\ \eta^{(2)}_1
	\end{array} \right) \, , \quad
	\eta_2 = \left(\begin{array}{c} \eta^{(1)}_2 \\ \eta^{(2)}_2
	\end{array} \right) \, , \quad	
	\Omega = \left( \begin{array}{cc} \Omega^{(1)} & \Omega^{(12)} \\
		\Omega^{(21)} & \Omega^{(2)} \end{array} \right) \, .
\eez
Then the linear system in Corollary~\ref{cor:CCD_vDT} is solved and it only remains to determine the matrices $\Omega^{(12)}$ and $\Omega^{(21)}$ in order to obtain a new solution of (\ref{CCD}), which is then a kind of nonlinear superposition of the solutions we started with. The Lyapunov equation (\ref{Lyap}) reduces to the two Sylvester equations
\bez
	&&  \Gamma^{(1)} \Omega^{(12)} + \Omega^{(12)} \Gamma^{(2)\dagger}
	= \eta^{(1)}_1 \, \eta^{(2)\dagger}_1
	+ \epsilon \, \eta^{(1)}_2 \, \eta^{(2)\dagger}_2 \, , 
	\\
	&& \Gamma^{(2)} \Omega^{(21)} + \Omega^{(21)} \Gamma^{(1)\dagger}
	= \eta^{(2)}_1 \, \eta^{(1)\dagger}_1
	+ \epsilon \, \eta^{(2)}_2 \, \eta^{(1)\dagger}_2 \, .
\eez
If $\Gamma^{(1)}$ and $-\Gamma^{(2)\dagger}$ have no common eigenvalue, these equations have unique solutions $\Omega^{(12)}$ and $\Omega^{(21)}$. Otherwise additional equations, obtained from (\ref{Omega_x}), (\ref{Omega_t}) and (\ref{Omega_herm}), have to be solved.	
\hfill $\Box$
\end{remark}

\begin{remark}
Clearly, the complexity of the generated solution increases with $n$ and one can consider a limit $n \to \infty$. Indeed, the above Darboux transformation admits a generalization to a setting of linear operators on a separable Hilbert space $\mathcal{H}$. In Corollary~\ref{cor:CCD_vDT} we then have to make the following changes. $\eta_1$, $\eta_2$ and $\Omega$ shall be bounded linear operators on $\mathcal{H}$, depending differentiably on  independent variables $x$ and $t$, and solving the obvious operator versions of (\ref{eta_x}), (\ref{eta_t}), (\ref{Lyap}), (\ref{Omega_x}) and (\ref{Omega_t}), $\Omega$ has to be self-adjoint.
$\Gamma$ has to be a bounded linear operator on $\mathcal{H}$, not depending on $x$ and $t$, and $\eta_1^\dagger, \eta_2^\dagger$ are the adjoint operators of $\eta_1,\eta_2$. Then, at values $(x,t)$, where $\Omega$ possesses an inverse,
\bez
a = a_0 - \mathrm{Tr}(\eta_1^\dagger \, \Omega^{-1} \eta_1)_x \, , \qquad   
f = f_0 - \mathrm{Tr}(\eta_1^\dagger \, \Omega^{-1} \, \eta_2)  
\eez
is also a solution of (\ref{CCD}) with real $a$, provided that the traces exist. 
We mention that the spectrum condition also plays an important role in the problem how to solve the operator version of the Sylvester (here Lyapunov) equation \cite{Davi+Rose74}.
\hfill $\Box$ 
\end{remark}

\subsection{Vectorial Darboux transformation for the Konno-Oono system}
Imposing the reduction condition (\ref{KO-reduction}), 
reduces (\ref{AKNS(-1)}) to the 
Konno-Oono or CID system (\ref{KO}). Setting 
\bez
\theta_1 = \eta_1^T \, , \qquad
\theta_2 = \epsilon \, \eta_2^T \, , \qquad
\Delta = - \Gamma^T \, ,
\eez
reduces the linear system in Theorem~\ref{thm:AKNS(-1)} to
\be
&&  \Gamma \, \eta_{1x} = a_0 \, \eta_1 + \epsilon \, f_{0x} \, \eta_2 \, , \qquad
\Gamma \, \eta_{2x} = - a_0 \, \eta_2 + f_{0x} \, \eta_1 \, , \nonumber \\
&& \eta_{1t} = - \frac{1}{2} \Gamma \, \eta_1 
+ \epsilon \, f_0 \, \eta_2 \, , \qquad
\eta_{2t} = \frac{1}{2} \Gamma \, \eta_2 - f_0 \, \eta_1 \, . \label{CID_linsys}
\ee
Now Theorem~\ref{thm:AKNS(-1)} leads to the following vectorial Darboux transformation for the Konno-Oono system (\ref{KO}). 

\begin{corollary}
Let $a_0, f_0$ be a solution of (\ref{KO}). For $n \in \mathbb{N}$, let $n$-component column vectors $\eta_i$, $i=1,2$, constitute a solution of the linear system (\ref{CID_linsys}), where $\Gamma$ is an invertible constant $n \times n$ matrix. Furthermore, let $\Omega$ be an invertible and symmetric $n \times n$ matrix solution of the Sylvester equation
\bez
	\Gamma \, \Omega + \Omega \, \Gamma^T 
	= \eta_1 \eta_1^T + \epsilon \, \eta_2 \eta_2^T  
\eez 
and the linear ODEs
\bez
	\Gamma \, \Omega_x = \eta_1 \eta_{1x}^T + \epsilon \, \eta_2 \eta_{2x}^T \, , \qquad
	\Omega_t = - \frac{1}{2} \eta_1 \eta_1^T + \frac{1}{2} \epsilon \, \eta_2 \eta_2^T \, .
\eez
Then, wherever $\Omega$ is invertible, 
\bez
	a = a_0 - (\eta_1^T \Omega^{-1} \eta_1)_x \, , 
	\qquad
	f = f_0 - \eta_1^T \Omega^{-1} \eta_2
\eez
also solve (\ref{KO}). \hfill $\Box$
\end{corollary}

As expected, this is obtained from Corollary~\ref{cor:CCD_vDT} 
simply by replacing $^\dagger$ 
by $^T$ and dropping all appearances of $^\ast$.

\section{Application of the vectorial Darboux transformation to the CCD equations}
\label{sec:CCD_solutions}
In this section we generate various classes of exact solutions of (\ref{CCD}), using the vectorial Darboux transformation in
Corollary~\ref{cor:CCD_vDT}. In all these cases, we only display the expression for the generated solution $f$, since the associated function $a$ is then given by $a = - \frac{1}{2} f_{xt}/f$ at points of $\mathbb{R}^2$ where $f \neq 0$. It is 
worth to emphasize that (\ref{a,f_new_solution}) shows that possible singularities of the function $a$ can only occur at points of $\mathbb{R}^2$ where $\Omega$ is not invertible.

\subsection{Solutions from trivial seed}
\label{subsec:trivial_seed}
If $f_0=0$, we choose $a_0 = -\frac{1}{2}$. The linear system for $\eta$ then has the solutions
\bez
\eta_1 = e^{-\frac{1}{2} (\Gamma^{-1}x+\Gamma t )} \, A \, , \qquad 
\eta_2 = e^{\frac{1}{2}(\Gamma^{-1}x+\Gamma t)} \, B \, ,
\eez
where $A=(a_1,\ldots,a_n)^T$ (here $^T$ denotes transposition) and $B=(b_1,\ldots,b_n)^T$.   
(\ref{a,f_new_solution}) yields 
\be
 f &=& - \eta_1^\dagger \Omega^{-1} \eta_2 
 = -A^\dagger \, e^{-\frac{1}{2}(\Gamma^{\dagger -1}x +\Gamma^\dagger t)} \, \Omega^{-1} \, e^{\frac{1}{2}(\Gamma^{-1}x+\Gamma t)} \, B \nonumber \\
 &=& -\frac{1}{\det(\Omega)} A^\dagger \, e^{-\frac{1}{2}(\Gamma^{\dagger -1}x+\Gamma^\dagger t)} \, \mathrm{adj}(\Omega) \, e^{\frac{1}{2}(\Gamma^{-1}x+\Gamma t)} \, B \, ,    \label{f_zero_seed}
\ee
where $\mathrm{adj}$ takes the adjugate of a matrix. Here it remains to determine $\Omega$ via (\ref{Lyap}) - (\ref{Omega_herm}). 
We note that the distinction between focusing ($\epsilon=1$) and 
defocusing ($\epsilon=-1$) case is only in the equations determining $\Omega$.   
In the following, we set
\be
   \varphi^\pm(\gamma) = \gamma^{-1} x \pm \gamma t  \, . \label{varphi}
\ee

\begin{example}
Let $\Gamma = \mathrm{diag}(\gamma_1,\ldots,\gamma_n)$, with $\gamma_i \neq -\gamma_j^\ast$  for $i,j=1,\ldots,n$. Then $\Omega$ is completely determined by the Lyapunov equation 
(\ref{Lyap}) and given by the Cauchy-like matrix with components 
\bez
	\Omega_{ij} = \frac{1}{\gamma_i+\gamma_j^\ast} \Big( a_i a_j^\ast \,  e^{-\frac{1}{2} \big( \varphi^+(\gamma_i) + \varphi^+(\gamma_j)^\ast \big)} + \epsilon \, b_i b_j^\ast \, e^{\frac{1}{2} \big( \varphi^+(\gamma_i) + \varphi^+(\gamma_j)^\ast \big)} \Big) \, .
\eez
For $n=1$, we get the single soliton solution with
\bez
	f = - \frac{2 \mathrm{Re}(\gamma) \, A^\ast B \, e^{ \mathrm{i} \, \mathrm{Im}(\varphi^+(\gamma))}}{|A|^2 e^{-\mathrm{Re}(\varphi^+(\gamma))} + \epsilon \, |B|^2 e^{\mathrm{Re}(\varphi^+(\gamma))}} \, ,
\eez
which is regular on $\mathbb{R}^2$ in the focusing case\footnote{As noted in 
\cite{Konno95} (also see \cite{Konno+Oono94}), the function $a$ then forms a dark soliton.}	 
and has a singularity in the defocusing case.
\hfill $\Box$
\end{example}

\begin{example}
Let $\Gamma=\mathrm{i}\,\mathrm{diag}(k_1,\ldots,k_n)$ with $k_i\in\mathbb{R}\backslash \lbrace 0\rbrace$, and $k_i\neq k_j$ for $i\neq j$. Then the Lyapunov equation leads to the constraints 
\bez
	|a_{i}|^2 + \epsilon \, |b_{i}|^2 = 0 \qquad i=1,\ldots,n 
\eez
and only determines the off-diagonal components of $\Omega$,
\bez
\Omega_{ij} &=& \frac{1}{\mathrm{i}\,(k_i-k_j)} \Big(a_i a_j^\ast \, e^{-\frac{\mathrm{i}}{2}(k_i-k_j) \, (t+x/(k_i k_j))} + \epsilon \, b_i b_j^\ast \, e^{\frac{\mathrm{i}}{2}(k_i-k_j)\,(t+x/(k_i k_j))}\Big) 
\qquad i \neq j \, .
\eez
The constraints only allow a non-trivial solution in the defocusing case $\epsilon = -1$, which we shall now assume. 
The differential equations (\ref{Omega_x}) and (\ref{Omega_t}) now reduce to 
\bez
	\Omega_{iix} = -\frac{|a_i|^2}{k_i^2}\, , \qquad 	\Omega_{iit} = -|a_i|^2 \, ,
\eez
so that 
\bez
		\Omega_{ii} = -\frac{|a_i|^2}{k_i^2} \, (x+k_i^2t) + c_i \qquad \quad
		i=1,\ldots,n \, .
\eez
$\Omega$ is Hermitian if all the constants $c_i$, $i=1,\ldots,n$, are real. 
For $n=1$, we obtain the quasi-rational solution
\bez
 f = \frac{k^2\, A^\ast B }{|A|^2 \, (x+k^2t) - c \, k^2} \, e^{\mathrm{i}(kt-x/k)} \, ,
\eez
which has singularities on a line in $\mathbb{R}^2$.
\hfill $\Box$
\end{example}

\begin{example}
	\label{ex:pw_seed_anti-conj_gammas}
We consider a pair of anti-conjugate spectral parameters, 
i.e.,  
$n=2$ and $\Gamma = \mathrm{diag}(\gamma,-\gamma^\ast)$, and assume $\gamma \neq -\gamma^\ast$. Then
\bez
\Gamma \Omega + \Omega \Gamma^\dagger =	2  \mathrm{Re}(\gamma) \, \left(\begin{array}{cc}  \Omega_{11} & 0 \\ 0 & - \Omega_{22} \end{array}\right) 
 \, ,
\eez
so that the Lyapunov equation (\ref{Lyap}) yields
\bez
\Omega_{11} &=& \frac{1}{2\mathrm{Re}(\gamma)} \big(|a_1|^2 e^{-\mathrm{Re}(\varphi^+(\gamma))}
  + \epsilon \, |b_1|^2 e^{\mathrm{Re}(\varphi^+(\gamma))} \big) \, , \\
\Omega_{22} &=& -\frac{1}{2\mathrm{Re}(\gamma)} \big(|a_2|^2 e^{\mathrm{Re}(\varphi^+(\gamma))}
 + \epsilon \, |b_2|^2 e^{-\mathrm{Re}(\varphi^+(\gamma))} \big) \, ,
\eez
and the constraint 
\be
 a_1 a_2^\ast + \epsilon \, b_1 b_2^\ast = 0 \, . \label{Lyapunov_con1}
\ee
The differential equations for $\Omega$ lead to
\bez
 \Omega_{12x} = \frac{a_1 a_2^\ast}{\gamma^2} \, , \qquad \Omega_{12t} = -a_1 a_2^\ast  \, , \qquad
 \Omega_{21x} = \frac{a_1^\ast a_2}{\gamma^{\ast 2}} \, , \qquad \Omega_{21t} = -a_1^\ast a_2 \, ,
\eez
so that 
\bez
 \Omega_{12} = a_1 a_2^\ast \gamma^{-1} \, \varphi^-(\gamma) + c \, , \qquad 
 \Omega_{21} = a_1^\ast a_2 \gamma^{\ast -1} \, \varphi^-(\gamma)^\ast + \tilde{c} \, ,
\eez
with complex constants $c,\tilde{c}$. $\Omega$ is Hermitian if
$\tilde{c} = c^\ast$. Now we obtain
\bez
    f = \frac{F}{\det(\Omega)} \, ,
\eez
where
\bez
F &=& e^{\varphi^+(\gamma)} \Big( a_2^\ast b_1 \, \big( a_1^\ast a_2 \, \gamma^{\ast -1} \varphi^-(\gamma^\ast) + c^\ast \big) + \frac{1}{\mathrm{Re}(\gamma)} a_1^\ast b_1 |a_2|^2 \Big)  \\
&& + e^{-\varphi^+(\gamma^\ast)} \Big( a_1^\ast b_2 \, \big( a_1 a_2^\ast \gamma^{-1} \varphi^-(\gamma) + c \big) 
   - \frac{1}{\mathrm{Re}(\gamma)} a_2^\ast b_2 |a_1|^2 \Big) \, , \\
\det(\Omega) &=& - \frac{1}{4 \mathrm{Re}(\gamma)^2} \big( \epsilon \, |a_2|^2 |b_1|^2 e^{2\mathrm{Re}(\varphi^+(\gamma))} + \epsilon \, |a_1|^2 |b_2|^2 e^{-2 \mathrm{Re}(\varphi^+(\gamma))} + \big|a_1|^2 |a_2|^2 + |b_1|^2 |b_2|^2 \big) \\
&& - \big|a_1 a_2^\ast \gamma^{-1} \varphi^-(\gamma) + c \big|^2 \, .
\eez
If $a_1 a_2 \neq 0$ (which requires $b_1 b_2 \neq 0$ via (\ref{Lyapunov_con1})), besides the exponential dependence on $x$ and $t$ via $\varphi^+(\gamma)$, there is also a rational dependence via $\varphi^-(\gamma)$.

If $\epsilon=1$, the resulting solution of (\ref{CCD}) is obviously regular on $\mathbb{R}^2$. 
Fig.~\ref{fig:n=2_anti-conj}  shows a plot of the absolute value of $f$ for a special choice of parameters.  

\begin{figure}[h]
	\begin{center}
		\includegraphics[scale=.4]{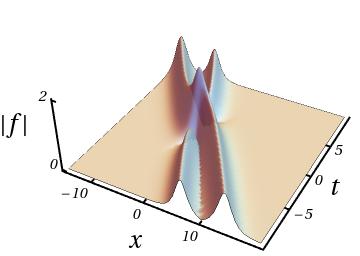} 
		\caption{Plot of the absolute value of a solution from the class in Example~\ref{ex:pw_seed_anti-conj_gammas}, with $\epsilon=1$. Here we chose $\gamma=a_1=a_2=b_2=1$ and $b_1=-1$.	\label{fig:n=2_anti-conj} } 
	\end{center}
\end{figure}

Let now $\epsilon=-1$. If $a_2 b_1 \neq 0$, respectively $a_1 b_2 \neq 0$, we have $\det(\Omega) \to + \infty$ as  $\mathrm{Re}(\varphi^+(\gamma)) \to +\infty$, respectively $\mathrm{Re}(\varphi^+(\gamma)) \to -\infty$. 
If $c \neq 0$ and either $a_1=0$ or $a_2=0$, $\det(\Omega)$ becomes negative as 
$\mathrm{Re}(\varphi^+(\gamma)) \to -\infty$, respectively $\mathrm{Re}(\varphi^+(\gamma)) \to +\infty$. 
By continuity, $\det(\Omega)$ has a zero. 
If $a_1 a_2 \neq 0$, we have 
$\det(\Omega) \sim -|2 a_1 a_2^\ast \, t - c|^2 < 0$ as $t \to \pm \infty$  
on the line $t = - x/\gamma^2$ (where $\varphi^+(\gamma) = 0$). Again, by continuity, $\det(\Omega)$ has a zero. 
By adjusting parameters, such a zero could in principle be cancelled by a zero of the numerator of $f$.
But, again by continuity, the intersection of the graph of $\det(\Omega)$ with the $(x,t)$-plane cannot be just a single point, it has to be one-dimensional.
Hence, $f$ has singularities in the defocusing case.
\hfill $\Box$
\end{example}

\begin{example} 
	\label{ex:pw_2x2Jordan}
We consider the case of a $2 \times 2$ Jordan block spectral matrix, i.e., 
$n=2$ and 
\bez
 \Gamma = \left(\begin{array}{cc} \gamma & 0 \\ 1 & \gamma \end{array}\right)\, .
\eez
Then
\bez
\eta_{1} = e^{-\frac{1}{2} \varphi^+(\gamma)} \left(\begin{array}{c} a_1  \\ a_2 + \frac{1}{2} a_1 \gamma^{-1} \varphi^-(\gamma) \end{array}\right)\, , \qquad 
\eta_2 = e^{\frac{1}{2} \varphi^+(\gamma)} \left(\begin{array}{c} b_1  \\ b_2 - \frac{1}{2} b_1 \gamma^{-1} \varphi^-(\gamma) \end{array}\right) \, .
\eez
After determining $\Omega$, (\ref{f_zero_seed})
yields a class of solutions of (\ref{CCD}). 

\paragraph{(1)} If $\kappa := 2 \mathrm{Re}(\gamma) \neq 0$, then the solution $\Omega$ of the Lyapunov equation is given by (cf. Appendix A in \cite{MH+Ye26} for instance)
\be
 \Omega_{11} = \frac{K_{11}}{\kappa} \, , \qquad \Omega_{12} = \frac{K_{12}}{\kappa} -  \frac{K_{11}}{\kappa^2} = \Omega_{21}^\ast \, , \qquad \Omega_{22} =  \frac{K_{22}}{\kappa} -  \frac{K_{12} + K_{21}}{\kappa^2} + \frac{2K_{11}}{\kappa^3} \, , \label{Lyap_2x2Jordan_sol}
\ee
where now
\bez
K = e^{-\frac{1}{2} (\Gamma^{-1} x + \Gamma t )} \, A \, A^\dagger \, e^{-\frac{1}{2} (\Gamma^{\dagger -1} x + \Gamma^\dagger t )} + \epsilon \, e^{\frac{1}{2} (\Gamma^{-1} x + \Gamma t )} \, B \, B^\dagger \, e^{\frac{1}{2} (\Gamma^{\dagger -1} x + \Gamma^\dagger t )} \, .
\eez
If $a_1 b_1 \neq 0$, besides the exponential dependence on $x$ and $t$ via $\varphi^+(\gamma)$, as in the preceding example there is also a rational dependence via $\varphi^-(\gamma)$. 
Using $\det(\Omega) = \kappa^{-4} \, K_{11}^2  
  + \kappa^{-2} \, \det(K)$, we obtain
\bez
 \mathrm{det}(\Omega) = \frac{1}{\kappa^4} \Big( \big(|a_1|^2 e^{-\mathrm{Re}(\varphi^+(\gamma))} + \epsilon \, |b_1|^2 e^{\mathrm{Re}(\varphi^+(\gamma))} \big)^2 + \epsilon \, \kappa^2 \, |\det(\eta_1,\eta_2)|^2 \Big) \, ,
\eez
where
\bez
    \det(\eta_1,\eta_2) = a_1 \, b_2 - a_2 \, b_1 
    - \frac{1}{ \gamma} a_1 b_1 \, \varphi^-(\gamma) \, .
\eez

For $\epsilon =1$, $\det(\Omega)$ is obviously different from zero, so that the generated solution of (\ref{CCD}) is regular. 

Let now $\epsilon=-1$. 
If $a_1 \neq 0$, respectively $b_1 \neq 0$, we have $\det(\Omega) \to + \infty$ as  $\mathrm{Re}(\varphi^+(\gamma)) \to -\infty$, respectively $\mathrm{Re}(\varphi^+(\gamma)) \to +\infty$. If   either $a_1=0$ or $b_1=0$, $\det(\Omega)$ becomes negative as 
$\mathrm{Re}(\varphi^+(\gamma)) \to -\infty$, respectively $\mathrm{Re}(\varphi^+(\gamma)) \to +\infty$. By continuity, $\det(\Omega)$ has a zero. 
If $a_1 b_1 \neq 0$, then $\det(\Omega)$ becomes negative as $t \to \pm \infty$ on the line $t = - x/\gamma^2$, where $\varphi^+(\gamma) = 0$. Again by continuity,  $\det(\Omega)$ has a zero. But if the set of zeros of 
$\det(\Omega)$ is non-empty, it is necessarily one-dimensional. Hence $f$ has singularities.

\paragraph{(2)} Let $\gamma$ be imaginary, i.e., $\gamma \in \mathrm{i} \, \mathbb{R}$.  
Then the Lyapunov equation requires
\be
 |a_1|^2 + \epsilon \,|b_1|^2 = 0 \, , \label{3rd_zero_constr1} 
\ee
which restricts us to the defocusing case, i.e., $\epsilon=-1$. 
Furthermore, we get 
\be
 \Omega_{11} &=& a_1 \, ( a_2^\ast + \frac{1}{2} a_1^\ast \gamma^{-1} \varphi^-(\gamma) ) - b_1 \, (b_2^\ast - \frac{1}{2} b_1^\ast \gamma^{-1} \varphi^-(\gamma) ) \nonumber \\
 &=& a_1^\ast \, ( a_2 + \frac{1}{2} a_1 \gamma^{-1} \varphi^-(\gamma) ) - b_1^\ast \, ( b_2 - \frac{1}{2} b_1 \gamma^{-1} \varphi^-(\gamma) ) \, , \label{3rd_zero_Om11_and_constr2} \\
 \Omega_{12} + \Omega_{21} &=& | a_2 + \frac{1}{2} a_1 \gamma^{-1} \varphi^-(\gamma) |^2 
 - | b_2 - \frac{1}{2} b_1 \gamma^{-1} \varphi^-(\gamma) |^2 \, .
\label{3rd_zero_Om12+Om21}
\ee
The constraint resulting from the second equality in (\ref{3rd_zero_Om11_and_constr2}) is  
\bez
  \mathrm{Im}\big( a_1 a_2^\ast - b_1 b_2^\ast \big) = 0 \, .
\eez
Using (\ref{3rd_zero_constr1}), the first equality in (\ref{3rd_zero_Om11_and_constr2}) reads
\bez
 \Omega_{11} = |a_1|^2 \gamma^{-1} \varphi^-(\gamma) + \mathrm{Re}(a_1 a_2^\ast - b_1 b_2^\ast) \, .
\eez
The remaining components of $\Omega$ are determined by
\bez
  \Omega_{21x} &=& \frac{1}{2 \gamma^2} \Big( a_1^\ast ( a_2 + \frac{1}{2} a_1 \gamma^{-1} \varphi^-(\gamma) ) + b_1^\ast ( b_2 - \frac{1}{2} b_1 \gamma^{-1} \varphi^-(\gamma) ) - \frac{1}{\gamma} (|a_1|^2+|b_1|^2) \Big) \, , \\
  \Omega_{21t} &=& -\frac{1}{2} \Big( a_1^\ast (a_2 + \frac{1}{2} a_1 \gamma^{-1} \varphi^-(\gamma) ) + b_1^\ast (b_2 - \frac{1}{2} b_1 \gamma^{-1} \varphi^-(\gamma) ) \Big) \, , \\
 \Omega_{22x} &=& \frac{1}{2 \gamma^2} \Big( |a_2 + \frac{1}{2} a_1 \gamma^{-1} \varphi^-(\gamma)|^2 + |b_2-\frac{1}{2}  b_1 \gamma^{-1} \varphi^-(\gamma)|^2 \\
 && - \frac{1}{\gamma} \big( a_1 \, (a_2^\ast + \frac{1}{2} a_1^\ast \gamma^{-1}  \varphi^-(\gamma) ) + b_1 \, (b_2^\ast- \frac{1}{2} b_1^\ast \gamma^{-1} \varphi^-(\gamma)) \big) \Big) + \frac{1}{\gamma} \Omega_{21x} \, , \\
 \Omega_{22t} &=& -\frac{1}{2} \big( |a_2+\frac{1}{2} a_1 \gamma^{-1} \varphi^-(\gamma)|^2 + |b_2-\frac{1}{2} b_1 \gamma^{-1} \varphi^-(\gamma)|^2 \big) \, ,
\eez
and hermiticity of $\Omega$. Solving this system, using (\ref{3rd_zero_constr1}) and (\ref{3rd_zero_Om12+Om21}), we get
\bez
 \Omega_{21} &=& \frac{1}{2} (a_1^\ast a_2+b_1^\ast b_2) \, \gamma^{-1}  \varphi^-(\gamma) - \frac{|a_1|^2}{\gamma^3} x + z_1 \, , \qquad 
 \Omega_{12} = \Omega_{21}^\ast \, , \\
 \Omega_{22} &=& \frac{1}{12} |a_1|^2 \gamma^{-3} \varphi^-(\gamma)^3 + \frac{1}{4} \mathrm{Re}(a_1 a_2^\ast-b_1 b_2^\ast) \, \gamma^{-2} \varphi^-(\gamma)^2 + \frac{1}{2} (|a_2|^2+|b_2|^2) \, \gamma^{-1} \varphi^-(\gamma) \\
 && + \frac{\mathrm{i}}{\gamma^3} \big( \mathrm{i} \, \frac{ |a_1|^2}{\gamma} - \mathrm{Im}(a_1 a_2^\ast + b_1 b_2^\ast) \big) \, x + c_2 \, ,
\eez
where $z_1$ is a complex and $c_2$ a real constant. We note that 
$x = \frac{1}{2} \gamma \, \big( \varphi^+(\gamma) + \varphi^-(\gamma) \big)$. 
(\ref{3rd_zero_Om12+Om21}) fixes the real part of $z_1$, 
\bez
    z_1 = \frac{1}{2} \big( |a_2|^2-|b_2|^2 \big) + \mathrm{i} \, c_1 \, ,
\eez
with a real constant $c_1$. We obtain
\bez
 f &=& \frac{e^{\varphi^+(\gamma)}}{\det(\Omega)} \Big( b_1 \, \big( (a_2^\ast + \frac{1}{2 \gamma} a_1^\ast \varphi^-(\gamma) ) \, \Omega_{21} - a_1^\ast \Omega_{22} \big) \\
 && -\big( b_2-\frac{1}{2 \gamma} b_1 \varphi^-(\gamma) \big) \, \big( (a_2^\ast + \frac{1}{2 \gamma} a_1^\ast \varphi^-(\gamma)) \, \Omega_{11} -a_1^\ast \Omega_{12} \big) \Big) 
 \, ,
\eez
where
\bez
 	\det(\Omega) &=& \frac{1}{12 \gamma^4} |a_1|^4 \varphi^-(\gamma)^4 + \frac{1}{3 \gamma^3} |a_1|^2 (a_1 a_2^\ast - b_1 b_2^\ast) \, \varphi^-(\gamma)^3 \\
 	&& + \frac{1}{4 \gamma^2} \Big( |a_1|^2(|a_2|^2+|b_2|^2) + (a_1 a_2^\ast - b_1 b_2^\ast)^2 -2 \mathrm{Re}(a_1 a_2^\ast b_1^\ast b_2) \Big) \, \varphi^-(\gamma)^2 \\
 	&& - \frac{1}{2 \gamma} \Big( \frac{2|a_1|^4}{\gamma^4}\,x+2\mathrm{Re}\big((a_1a_2^\ast+b_1b_2^\ast)\,z_1\big)-(a_1a_2^\ast-b_1b_2^\ast)\,(|a_2|^2+|b_2|^2)-2c_2|a_1|^2\Big) \, \varphi^-(\gamma) \\
 	&& + \frac{\mathrm{i}}{\gamma^3} (a_1 a_2^\ast-b_1 b_2^\ast)\,\Big(\big(\mathrm{i} \frac{|a_1|^2}{\gamma} - \mathrm{Im}(a_1 a_2^\ast+b_1b_2^\ast)\big)\,x - \mathrm{i} \, c_2 \gamma^3 \Big) - \big| \frac{|a_1|^2}{\gamma^3} x - z_1 \big|^2 \, .
\eez
Since 
\bez
 &&	\det(\Omega) \sim \frac{1}{12 |\gamma|^4}|a_1|^4 |\varphi^-(\gamma)|^4 > 0 \qquad \mbox{as} \quad |\varphi^-(\gamma)| \to \infty \, , \\
 && \det(\Omega) \sim -\frac{|a_1|^4}{|\gamma|^6} x^2 <0 \qquad \mbox{on} \quad \varphi^-(\gamma) = 0 \quad \mbox{as} \quad x \to \pm \infty \, ,
\eez
it follows, by continuity, that $\det(\Omega)$ has a zero and $f$ has singularities. 
\hfill $\Box$
 \end{example}

\subsection{Solutions with plane wave background}
\label{subsec:pw_seed}
Choosing as the ``seed" $f_0$ the plane wave solution
\be
   f_0 = C \, e^{\mathrm{i} \, (\alpha \, x - \beta \, t)} 
   \, ,       \label{plane_wave_seed}
\ee
with a complex constant $C \neq 0$ and real constants $\alpha$ and $\beta$, (\ref{CCD}) determines 
\bez
   a_0 = - \frac{1}{2} \alpha \beta \, . 
\eez  
Writing
\be
     \eta_1 = e^{ -\frac{1}{2} \mathrm{i} \, (\alpha \, x - \beta \, t) } \, \tilde{\eta}_1 \, ,  \qquad
     \eta_2 = e^{ \frac{1}{2} \mathrm{i} \, (\alpha \, x - \beta \, t) } \, \tilde{\eta}_2 \, ,   \label{eta->teta}
\ee
the linear system, as rewritten in Proposition~\ref{prop:linsys_decoupled}, is converted into
\be
 &&  \tilde{\eta}_{1tt}  - R^2 \, \tilde{\eta}_1 = 0  \, ,  \qquad
   \mathrm{i} \, \alpha \, \tilde{\eta}_{1t} + \Gamma \, \tilde{\eta}_{1x} = 0 \, , 
                              \label{linsys_plane_wave} \\
 && \tilde{\eta}_2 = \frac{\epsilon}{C^\ast} \Big(  \tilde{\eta}_{1t} + \frac{1}{2} \tilde{\Gamma} \, \tilde{\eta}_1 \Big)  \, ,             \label{teta2}  
\ee
where
\bez
    \tilde{\Gamma} = \Gamma + \mathrm{i} \beta \, 1_n 
\eez
and $R$ is a matrix root of
\be
    R^2 = \frac{1}{4} \tilde{\Gamma}^2 - \epsilon \, |C|^2 1_n \, .    \label{R_eq}
\ee
Then (\ref{a,f_new_solution}) yields 
\be
 f = f_0 \, \big( 1 - \frac{1}{C} \, \tilde{\eta}_1^\dagger \, \Omega^{-1} \, \tilde{\eta}_2 \big) \, ,  \label{f_pw_seed}
\ee
where it still remains to determine a solution 
$\Omega$ of (\ref{Lyap}) - (\ref{Omega_herm}).

\subsubsection{The regular case of the linear system}
Let $R$ be invertible. In this ``regular" case, the above linear system is solved by
\bez
  \tilde{\eta}_1 = e^{\Theta} \, A + e^{-\Theta} \, B \, , \qquad 
  \Theta = t \, R -  \mathrm{i} \, \alpha \, x \, \Gamma^{-1} R \, ,
\eez
with constant vectors $A = (a_1,\ldots,a_n)^T$, $B = (b_1,\ldots,b_n)^T$, and (\ref{teta2}) reduces to
\bez
 \tilde{\eta}_2 = \frac{\epsilon}{C^\ast} \Big((R + \frac{1}{2} \tilde{\Gamma}) \, e^{\Theta} \, A - (R - \frac{1}{2} \tilde{\Gamma}) \, e^{-\Theta} \, B \Big) \, .
\eez
 
\begin{example}
Let $\Gamma$ be diagonal, i.e., $\Gamma = \mathrm{diag}(\gamma_1,\ldots,\gamma_n)$, and satisfy the spectrum 
condition. For $\sigma=1,2$, let $\tilde{\eta}_{\sigma j}$, $j=1,\ldots,n$, be the components of the column vector $\tilde{\eta}_\sigma$. Then we have
\bez
  \Omega = \big( \Omega_{ij} \big) \, , \qquad
  \Omega_{ij} = \frac{\tilde{\eta}_{1i} \tilde{\eta}_{1j}^\ast 
     + \epsilon \, \tilde{\eta}_{2i} \tilde{\eta}_{2j}^\ast
     }{\gamma_i + \gamma_j^\ast} \, .
\eez
For $n=1$, we find
\bez
\Omega = \frac{1}{8\mathrm{Re}(\gamma)} \Big( 
4 |e^{\theta} A + e^{-\theta} B|^2 + \frac{\epsilon}{|C|^2} \big|(2r+\tilde{\gamma}) \, e^{\theta} A -(2r-\tilde{\gamma}) \, e^{-\theta} B \big|^2 \Big) \, ,
\eez
where now $\theta=r\,(t-\mathrm{i}\alpha x/\gamma)$, with $r=\pm\frac{1}{2}\sqrt{\tilde{\gamma}^2-4\epsilon\,|C|^2}$,  and $\tilde{\gamma}=\gamma+\mathrm{i}\beta$.  (\ref{f_pw_seed}) yields the solution
\bez
f =f_0 \, \Big( 1-\frac{4\mathrm{Re}(\gamma) \, (e^{\theta^\ast} A^\ast + e^{-\theta^\ast} B^\ast) \, ((2r+\tilde{\gamma}) \, e^{\theta} A -(2r-\tilde{\gamma}) \, e^{-\theta} B)}{4\epsilon \, |C|^2 \, |e^{\theta} A + e^{-\theta} B|^2 + \big|(2r+\tilde{\gamma}) \, e^{\theta} A -(2r-\tilde{\gamma}) \, e^{-\theta} B \big|^2} \Big) \, .
\eez
For $\epsilon=1$, $f$ is obviously regular. See \cite{MH23} for more about this solution. 

Let now $\epsilon=-1$. We assume $A B \neq 0$, since otherwise $f$ reduces to a plane wave. Then
\bez
\mathrm{det}(\Omega) &\sim& \frac{|A|^2}{8\mathrm{Re}(\gamma)|C|^2}\big(4|C|^2-|2r+\tilde{\gamma}|^2\big)\,e^{2 \mathrm{Re}(\theta)}\qquad \mbox{as} \quad \mbox{Re}(\theta) \to +\infty \, ,\\
\mathrm{det}(\Omega)&\sim& \frac{|B|^2}{8\mathrm{Re}(\gamma)|C|^2}\big(4|C|^2-|2r-\tilde{\gamma}|^2\big)\,e^{-2 \mathrm{Re}(\theta)}\qquad \mbox{as} \quad \mbox{Re}(\theta) \to -\infty \, .
\eez
Since
\bez
\Big( 4 |C|^2 - |2r- \tilde{\gamma}|^2 \Big) \, \Big( 4 |C|^2 -|2r+ \tilde{\gamma}|^2 \Big) &=& 8 \, |C|^2 \Big( 4 |C|^2 - \big( 4 |r|^2 + |\tilde{\gamma}|^2 \big) \Big) \\
&=& -16 \, |C|^2 \big( 4 \mathrm{Im}(r)^2 + \mathrm{Re}(\tilde{\gamma})^2 \big) <0 
\eez
by using
\bez
\mathrm{Im}(r^2-\frac{1}{4}\tilde{\gamma}^2) = 2 \mathrm{Re}(r) \, \mathrm{Im}(r) - \frac{1}{2} \mathrm{Re}(\tilde{\gamma}) \, \mathrm{Im}(\tilde{\gamma}) = 0 \, ,
\eez
 by continuity, $\det(\Omega)$ has a zero and $f$ has singularities.
\hfill $\Box$	
\end{example}
 
\begin{example}
	\label{ex:dark soliton}
Let $n=1$ and  $\mathrm{Re}(\gamma)=0$. We write $\gamma = \mathrm{i} k$ with real $k$. 
The Lyapunov equation (\ref{Lyap}) then becomes the constraint 
\bez
    |\tilde{\eta}_1|^2 + \epsilon \, |\tilde{\eta}_2|^2 = 0 \, , 
\eez
which restricts us to the defocusing case $\epsilon=-1$. 
Since the constraint has to hold for all $x$ and $t$, it can only be satisfied if either $A=0$ or $B=0$. Without restriction of generality, we can choose $B=0$, so that 
\bez
	\tilde{\eta}_1 = e^{\Theta} \, A \, , \qquad \tilde{\eta}_2 = -\frac{1}{C^\ast} \big(r+\frac{1}{2}\mathrm{i}\,(\beta+k)\big) \,e^{\Theta} \, A \, ,
\eez
where now
\bez
	r = R = \pm \frac{1}{2} \sqrt{4|C|^2-(\beta+k)^2} \, .
\eez
Then the above constraint amounts to 
\be
    |r + \frac{1}{2} \mathrm{i} \, (\beta+k)|^2 = |C|^2 \, , \label{3rd_constr}
\ee
which is automatically satisfied if $r$ is real.  This condition requires 
\bez
	4|C|^2 > (\beta+k)^2 \, .
\eez
Then $\Theta = r \, (t- \alpha\, x/k)$ is real and from (\ref{Omega_x}) and (\ref{Omega_t}) we obtain
\bez
	\Omega_x = \frac{\alpha \, |A|^2}{k} e^{2\Theta} \, , \qquad \Omega_t = -|A|^2 \, e^{2\Theta} \, ,
\eez
which integrates to 
\bez
	\Omega = - \frac{|A|^2}{2r} e^{2\Theta} - c \, |A|^2 ,
\eez
where (\ref{Omega_herm}) requires the integration constant $c$ to be real. The resulting solution of (\ref{CCD}) is given by\footnote{A corresponding factor 2 in front of $|C|^2$ is missing in \cite{MH23}, after (3.22).}
\bez
  f &=& f_0 \, \Big(1-\frac{1}{|C|^2} \frac{r\,(2r+\mathrm{i}\,(\beta+k)) \, e^{2\Theta}}{e^{2\Theta}+2cr} \Big) \\
  &=& f_0 \, \Big( 1-\frac{r\,\big(2r+\mathrm{i}\,(\beta+k)\big)}{2|C|^2}\big(1+\mathrm{tanh}(\Theta+\delta)\big) \Big) \, ,
\eez
with a complex constant $\delta$ determined by
\bez
     e^{2\delta} = \frac{1}{2 c \,r} \, ,
\eez
assuming $c \neq 0$.  If $c \, r<0$, the solution has singularities on the line $\Theta = \mathrm{log}(-2cr)/2$. But if $c \, r>0$, the solution is regular on $\mathbb{R}^2$. The absolute square of $f$ is then given by
\bez
 |f|^2 = |C|^2 - \frac{4r^2}{\big(e^{\Theta+\delta}+e^{-\Theta-\delta}\big)^2} \, ,
\eez
which shows that $f$ represents a dark soliton, i.e., a dip in the constant density background. Fig. \ref{fig:dark soliton} shows an example.

\begin{figure}[h]
	\begin{center}
	\includegraphics[scale=.4]{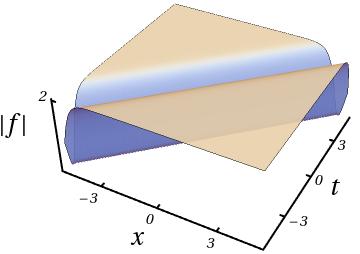} 
	\caption{Plot of the absolute value of a dark soliton solution of the defocusing CCD equations, from the class in Example~\ref{ex:dark soliton}. We chose $k=\alpha =\beta=A=c=1$, $C=2$, $r=\sqrt{3}$.	\label{fig:dark soliton} } 
	\end{center}
\end{figure}
\hfill $\Box$
\end{example}

\begin{example}
	 \label{ex:n-dark soliton}
In the defocusing case $\epsilon=-1$ we generalize Example \ref{ex:dark soliton} to arbitrary $n$, choosing $\Gamma = \mathrm{i} \, \mathrm{diag}(k_1,\ldots,k_n)$, with real constants $k_i$, $i=1,\ldots,n$, subject to $k_i\neq k_j$ for $i \neq j$. Then $\tilde{\Gamma} = \mathrm{diag}(\tilde{\gamma}_1,\ldots,\tilde{\gamma}_n)$ with $\tilde{\gamma}_i = \mathrm{i} \, (\beta+k_i)$. Assuming $4|C|^2 > (\beta+k_i)^2$, we have $R = \mathrm{diag}(r_1,\ldots,r_n)$ with real roots
\bez
	r_i = \pm \frac{1}{2}\sqrt{4|C|^2-(\beta+k_i)^2} \qquad i=1,\ldots,n,
\eez
$\Theta=\mathrm{diag}(\theta_1,\ldots,\theta_n)$ with real $\theta_i=r_i\,(t-\alpha x/k_i)$, $i=1,\ldots,n$, and the solution
\bez
	\tilde{\eta}_1 = e^{\Theta} \, A \, , \qquad 
	\tilde{\eta}_2 = - \frac{1}{C^\ast} \big( R+\frac{1}{2} \tilde{\Gamma} \big) \, e^{\Theta} \, A \, ,
\eez
of the linear system. The Lyapunov equation determines 
\bez
	\Omega_{ij} = \frac{\tilde{\eta}_{1i} \, \tilde{\eta}_{1j}^\ast - \tilde{\eta}_{2i} \, \tilde{\eta}_{2j}^\ast}{\mathrm{i}\,(k_i-k_j)} \qquad 
	\mathrm{for} \quad i \neq j \, ,
\eez
and imposes the constraint
\bez
	0 = |\tilde{\eta}_{1i}|^2 - |\tilde{\eta}_{2i}|^2 = \big( 1-\frac{1}{|C|^2} \, \big| r_i + \frac{1}{2} \tilde{\gamma}_i \big|^2 \big) \, |\tilde{\eta}_{1i}|^2 \qquad i=1,\ldots,n,
\eez
which, in fact, is satisfied by the above roots. The Lyapunov equation does not determine the diagonal entries of $\Omega$, but they are controlled by the differential equations for $\Omega$, 
\bez
	\Omega_{iix}&=&\frac{1}{\mathrm{i} \, k_i}\Big((\frac{1}{2}\mathrm{i}\alpha\tilde{\eta}_{1i}-\tilde{\eta}_{1ix})\,\tilde{\eta}_{1i}^\ast+(\frac{1}{2}\mathrm{i}\alpha\tilde{\eta}_{2i}+\tilde{\eta}_{2ix})\,\tilde{\eta}_{2i}^\ast \Big)=\frac{\alpha\, |a_i|^2}{k_i}e^{2\theta_i}\, , \\
	\Omega_{iit}&=&-\frac{1}{2}\big(|\tilde{\eta}_{1i}|^2 + |\tilde{\eta}_{2i}|^2\big)=-|a_i|^2e^{2\theta_i}\, ,
\eez
which integrate to
\bez
	\Omega_{ii} = -\frac{|a_i|^2}{2r_i} \, e^{2\theta_i} - c_i |a_i|^2 \, ,
\eez
with constants $c_i$, which hermiticity of $\Omega$ requires to be real. If $c_ir_i>0$, the generated solution of (\ref{CCD}), given by (\ref{f_pw_seed}), constitutes a nonlinear superposition of $n$ dark solitons. Fig. \ref{fig:2-dark soliton} shows a plot of the absolute value for an $n=2$ solution from this class. 
\begin{figure}[h]
		\begin{center}
		\includegraphics[scale=.4]{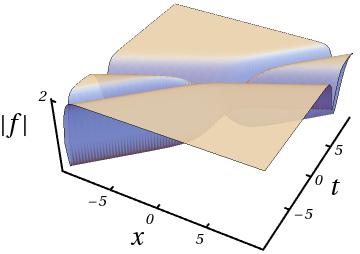} 
		\caption{Plot of the absolute value of solution of the defocusing CCD equations, from the class in Example~\ref{ex:n-dark soliton}, representing a superposition of two dark solitons. We chose $\alpha =\beta=k_1=a_1=a_2=c_1=c_2=1$, $k_2=C=2$, $r_1=\sqrt{3}$, $r_2=\sqrt{7}/2$.	\label{fig:2-dark soliton} } 
		\end{center}
\end{figure}
This class of dark soliton solutions has been obtained previously in \cite{FLZ16} by taking a certain limit of solutions directly generated via the classical iterative Darboux transformation.
\hfill $\Box$
\end{example}

\begin{example}
Let $n=2$ and $\Gamma = \mathrm{diag}(\gamma,-\gamma^\ast)$, $\gamma \neq -\gamma^\ast$, hence $\tilde{\Gamma} = \mathrm{diag}(\tilde{\gamma},-\tilde{\gamma}^\ast)$, with $\tilde{\gamma}=\gamma+\mathrm{i}\beta$.  Then we have
\bez
	R = \mathrm{diag}(r,r^\ast) \, , \quad 
	r = \pm \frac{1}{2} \, \sqrt{ \tilde{\gamma}^2 - 4 \epsilon \, |C|^2} \, ,   \qquad 
	\Theta = \mathrm{diag}(\theta,\theta^\ast) \, , \quad 
	\theta = r \, (t - \mathrm{i} \alpha\, x/\gamma) \, .
\eez
The Lyapunov equation reads
\bez
	2  \mathrm{Re}(\gamma) \, \left(\begin{array}{cc}  \Omega_{11} & 0 \\ 0 & - \Omega_{22} \end{array}\right) 
	= \Gamma \, \Omega + \Omega \, \Gamma^\dagger 
	= \left(\begin{array}{cc} |\tilde{\eta}_{11}|^2 + \epsilon \,    |\tilde{\eta}_{21}|^2 & \tilde{\eta}_{11}\tilde{\eta}_{12}^\ast  + \epsilon \, \tilde{\eta}_{21} \tilde{\eta}_{22}^\ast \\
		\tilde{\eta}_{11}^\ast \tilde{\eta}_{12} + \epsilon \, \tilde{\eta}_{21}^\ast\tilde{\eta}_{22} & |\tilde{\eta}_{12}|^2 + \epsilon \, |\tilde{\eta}_{22}|^2 \end{array}\right)   \, ,
\eez
which leads to
\bez
	\Omega_{11} = \frac{1}{2 \mathrm{Re}(\gamma)} \, ( |\tilde{\eta}_{11}|^2 + \epsilon \, |\tilde{\eta}_{21}|^2 ) \, , \qquad
	\Omega_{22} =  - \frac{1}{2 \mathrm{Re}(\gamma)} \,  ( |\tilde{\eta}_{12}|^2 + \epsilon \, |\tilde{\eta}_{22}|^2 ) \, ,
\eez
and the constraint
\bez
	\tilde{\eta}_{11} \tilde{\eta}_{12}^\ast + \epsilon \,  \tilde{\eta}_{21} \tilde{\eta}_{22}^\ast = 0 \, .
\eez

Using the solution of the linear system with $B=0$, we obtain
\bez
	\tilde{\eta}_{11} \tilde{\eta}_{12}^\ast +\epsilon\, \tilde{\eta}_{21} \tilde{\eta}_{22}^\ast = \Big( 1+\frac{\epsilon}{4|C|^2}(4r^2-\tilde{\gamma}^2) \Big) \, \tilde{\eta}_{11} \tilde{\eta}_{12}^\ast \, ,
\eez
which vanishes as a consequence of the expression for the root $r$. The differential equations for $\Omega$ lead to 
\bez
	\Omega_{12x} &=& \frac{1}{\gamma} \Big( (\frac{1}{2} \mathrm{i} \, \alpha \,  \tilde{\eta}_{11} - \tilde{\eta}_{11x}) \, \tilde{\eta}_{12}^\ast -\epsilon\, (\frac{1}{2} \mathrm{i} \, \alpha \, \tilde{\eta}_{21} + \tilde{\eta}_{21x}) \, \tilde{\eta}_{22}^\ast \Big) = \frac{\mathrm{i} \, \alpha \, a_1 a_2^\ast}{\gamma} \, e^{2\theta} \, , \\
	\Omega_{12t} &=& -\frac{1}{2} \, (\tilde{\eta}_{11} \tilde{\eta}_{12}^\ast -\epsilon\, \tilde{\eta}_{21} \tilde{\eta}_{22}^\ast) = -a_1 a_2^\ast \, e^{2\theta} \, ,
\eez
so that 
\bez
	\Omega_{12} = -\frac{a_1 a_2^\ast}{2r} \, e^{2\theta} + c \, , 
\eez
with a complex constant $c$. The corresponding differential equations for $\Omega_{21}$ together with hermiticity of $\Omega$ imply
\bez
     \Omega_{21} = \Omega_{12}^\ast \, .
\eez 
Now (\ref{f_pw_seed}) leads to 
\bez
	f = f_0 \, \Big( 1 + \frac{\epsilon\,F}{|C|^2 \, \det(\Omega)} \Big) \, ,
\eez
where
\bez
	F &=& \frac{|a_1|^2 |a_2|^2}{16 |C|^2 \mathrm{Re}(\gamma)} \, \Big( (2r + \tilde{\gamma}) \, \big(4 |C|^2 +\epsilon\, |2r - \tilde{\gamma}|^2 \big) - (2 r^\ast - \tilde{\gamma}^\ast) \, \big( 4 |C|^2 +\epsilon\, |2r+ \tilde{\gamma}|^2 \big) \\
	&&
	- \frac{4 |C|^2 \mathrm{Re}(\gamma)}{|r|^2} \, \big( r \, (2 r + \tilde{\gamma}) + r^\ast (2 r^\ast - \tilde{\gamma}^\ast) \big) \Big) \, e^{4 \mathrm{Re}(\theta)} + \frac{1}{2} \big( c^\ast a_1 a_2^\ast \, (2 r + \tilde{\gamma}) \, e^{2\theta} \\
	&& + c \, a_1^\ast a_2 \, (2 r^\ast - \tilde{\gamma}) \, e^{2 \theta^\ast} \big) \, , \\
	\det(\Omega) &=& -\frac{|a_1|^2 |a_2|^2}{64 |C|^4 \mathrm{Re}(\gamma)^2} \Big(4 |C|^2 +\epsilon\, |2r- \tilde{\gamma}|^2 \Big) \, \Big(4 |C|^2 +\epsilon\, |2r + \tilde{\gamma}|^2 \Big) \, e^{4 \mathrm{Re}(\theta)} - \frac{1}{4 |r|^2} |a_1 a_2^\ast  e^{2\theta} - 2 c r |^2 \, . 
\eez

For $\epsilon=1$, $\mathrm{det}(\Omega)$ is obviously different from zero, so that the generated solution of (\ref{CCD}) is regular. As special cases, it includes Akhmediev- and Kuznetsov-Ma-type breathers. 

For $\epsilon=-1$, if $c \, a_1 a_2 \neq 0$, then $\det(\Omega)$ has a zero, so that $f$ has singularities. Indeed, we have
\bez
		\det(\Omega) &\sim& -\frac{|a_1|^2 |a_2|^2}{64 |C|^4 \mathrm{Re}(\gamma)^2} \Big(4 |C|^2 - |2r- \tilde{\gamma}|^2 \Big) \, \Big(4 |C|^2-|2r + \tilde{\gamma}|^2 \Big) \, e^{4 \mathrm{Re}(\theta)} \\
		&& = \frac{|a_1|^2 |a_2|^2}{4 |C|^2 \mathrm{Re}(\gamma)^2} \,\big(4 \mathrm{Im}(r)^2 + \mathrm{Re}(\tilde{\gamma})^2 \big) \, e^{4 \mathrm{Re}(\theta)} > 0 \quad \mbox{as} \quad \mathrm{Re}(\theta) \to \infty \, .
\eez
On the other hand, since 
\bez
  \det(\Omega) \to -|c|^2 < 0 \quad \mbox{as} \quad \mathrm{Re}(\theta) \to -\infty \, ,
\eez
if $c \neq 0$, by continuity $\det(\Omega)$ has a zero.
\hfill $\Box$
\end{example}

\begin{example}
	\label{ex:pw_n=2_Jordan}
Let $n=2$ and 
\bez
	\Gamma = \left(\begin{array}{cc}  \gamma & 0 \\ 1 & \gamma \end{array}\right) \, .
\eez
Then
\bez
	R = \left(\begin{array}{cc}  r & 0 \\ \tilde{\gamma}/(4r) & r \end{array}\right) \, , \qquad r = \pm\frac{1}{2}\sqrt{ \tilde{\gamma}^2 -4\epsilon\, |C|^2}\, ,
\eez
and 
\bez
	\Theta &=& \left( \begin{array}{cc} 
		\theta & 0 \\
		\rho & \theta
	\end{array} \right)  \, , \qquad 
	\theta = r \, (t-\mathrm{i} \alpha\, x/\gamma) \, , 
	\qquad 
	\rho = \frac{\tilde{\gamma}}{4 r^2} \theta +\frac{\mathrm{i}\,\alpha\, r \, x}{\gamma^2}\, , \\
	e^\Theta &=& e^{\theta} \left( \begin{array}{cc} 1 & 0 \\
		\rho & 1
	\end{array} \right) \, , \qquad
	e^{-\Theta} = e^{-\theta} \left( \begin{array}{cc} 1 & 0 \\
		- \rho & 1
	\end{array} \right) \, .   	 
\eez
It follows that 
\bez
	\tilde{\eta}_1 &=& \left( \begin{array}{c} 
		a_1 e^{\theta} + b_1 e^{-\theta} \\
		(a_2 + a_1 \rho)   \, e^{\theta} + (b_2 - b_1 \rho) \, e^{-\theta} 	
	\end{array} \right) \, , \\
	\tilde{\eta}_2 &=&  \frac{\epsilon}{C^\ast}\left( \begin{array}{c}
		a_1 (r + \frac{1}{2} \tilde{\gamma}) \, e^{\theta} - b_1 (r -\frac{1}{2} \tilde{\gamma}) \, e^{-\theta}  \\
		(r + \frac{1}{2} \tilde{\gamma}) \big( a_2 + a_1 (\rho + 1/(2r) ) \big) \, e^{\theta}
		- (r - \frac{1}{2} \tilde{\gamma}) \big(b_2 - b_1 (\rho + 1/(2r) ) \big) \, e^{-\theta}
	\end{array} \right) \, .
\eez

\paragraph{(1)}  If $\kappa := 2 \mathrm{Re}(\gamma) \neq 0$, then $\Omega$ is given by (\ref{Lyap_2x2Jordan_sol}), where now
\be
K = \tilde{\eta}_1 \tilde{\eta}_1^\dagger +\epsilon\, \tilde{\eta}_2 \tilde{\eta}_2^\dagger \, .
\label{K_n=2Jordan}
\ee
We have everything at hand to obtain a family of solutions 
via (\ref{f_pw_seed}). If $a_1 b_1 \neq 0$, besides the exponential depencence on $x$ and $t$ via $\theta$, the generated $f$ also has a rational dependence via $\rho$. We have
\bez
\mathrm{det}(\Omega) = \frac{1}{\kappa^4} \Big( K_{11}^2 + \epsilon \, \kappa^2 \, |\mathrm{det}(\tilde{\eta}_1,\tilde{\eta}_2)|^2 \Big) \, ,
\eez
where
\bez
K_{11} &=& \frac{1}{4|C|^2} \Big( |a_1|^2 (4|C|^2+\epsilon \, |2r+\tilde{\gamma}|^2) \, e^{2\mathrm{Re}(\theta)} + a_1 b_1^\ast (4|C|^2-\epsilon \, (2r+\tilde{\gamma})(2r^\ast-\tilde{\gamma}^\ast)) \, e^{2\mathrm{i}\,\mathrm{Im}(\theta)} \\
&& + a_1^\ast b_1 (4|C|^2-\epsilon \, (2r-\tilde{\gamma})(2r^\ast+\tilde{\gamma}^\ast)) \, e^{-2\mathrm{i} \, \mathrm{Im}(\theta)} + |b_1|^2 (4|C|^2+\epsilon \, |2r-\tilde{\gamma}|^2) \, e^{-2\mathrm{Re}(\theta)} \Big) \, , \\
\mathrm{det}(\tilde{\eta}_1,\tilde{\eta}_2) &=& \frac{\epsilon}{4rC^\ast} \Big( a_1^2 \, (2r+\tilde{\gamma}) \, e^{2\theta}+b_1^2\,(2r-\tilde{\gamma}) \, e^{-2\theta}+4\big(4a_1b_1r^2\rho-r\,(2r\,(a_1b_2-a_2b_1)-a_1b_1) \big) \Big) \, .
\eez
Besides the exponential dependence on $x$ and $t$ via $\mathrm{Re}(\theta)$,  this also  depends on $x$ and $t$ through the linear expression $\rho$ and  trigonometric functions via $\mathrm{Im}(\theta)$.

Let $\epsilon=1$. Then $\mathrm{det}(\Omega)>0$, for all $(x,t) \in \mathbb{R}^2$, so that the generated solution of (\ref{CCD}) is regular. Fig.~\ref{fig:breather_double_pole} shows a plot of the modulus of $f$ for a choice of parameter values.  

\begin{figure}[h]
	\begin{center}
	\includegraphics[scale=.4]{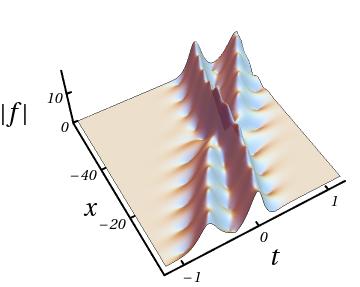} 
	\caption{Plot of the absolute value of a ``double pole'' solution 
	of the focusing CCD equations, 	
	with spatial modulation, from the class in Example~\ref{ex:pw_n=2_Jordan}(1). We chose $\alpha=a_2=b_1=b_2=C=1$, $\beta=2$, $a_1=1+2\mathrm{i}$,   $\gamma=10-2\mathrm{i}$, $r=2\sqrt{6}$.	\label{fig:breather_double_pole} } 
	\end{center}
\end{figure}

Let now $\epsilon=-1$.
If $a_1 \neq 0$, as $\mathrm{Re}(\theta)\to+\infty$ we have
\bez
\det(\Omega) &\sim&  \frac{|a_1|^4}{16|C|^4|r|^2\kappa^4}\Big(|r|^2(4|C|^2-|2r+\tilde{\gamma}|^2)^2-|C|^2\kappa^2|2r+\tilde{\gamma}|^2\Big) \, e^{4 \mathrm{Re}(\theta)} \\
&& =\frac{|a_1|^4 }{1024|C|^4|r|^2\kappa^6}\Big(\big(4\mathrm{Re}(r)+\kappa\big)^2\big(16\mathrm{Im}(r)^2+\kappa^2\big)^3\Big)\,e^{4 \mathrm{Re}(\theta)}>0 \, ,
\eez
where we used the identity
\bez
|r|^2(4|C|^2-|2r+\tilde{\gamma}|^2)^2-|C|^2\kappa^2|2r+\tilde{\gamma}|^2 &=& \frac{1}{64\kappa^2}\Big(\big(4\mathrm{Re}(r)+\kappa\big)^2\big(16\mathrm{Im}(r)^2+\kappa^2\big)^3\Big) \, .
\eez
If $b_1 \neq 0$, as $\mathrm{Re}(\theta)\to-\infty$ we have
\bez
\det(\Omega) &\sim&  \frac{|b_1|^4}{16|C|^4|r|^2\kappa^4}\Big(|r|^2(4|C|^2-|2r-\tilde{\gamma}|^2)^2-|C|^2\kappa^2|2r-\tilde{\gamma}|^2\Big) \, e^{-4 \mathrm{Re}(\theta)} \\
&& =\frac{|b_1|^4 }{1024|C|^4|r|^2\kappa^6}\Big(\big(4\mathrm{Re}(r)+\kappa\big)^2\big(16\mathrm{Im}(r)^2+\kappa^2\big)^3\Big)\,e^{-4 \mathrm{Re}(\theta)}>0\, .
\eez 
If $a_1=0$, $a_2b_1\neq 0$,
\bez
\mathrm{det}(\Omega)\sim -\frac{4|a_2|^2|b_1|^2|r|^2}{|C|^2\kappa^2}<0\, ,\qquad \mbox{as} \quad \mathrm{Re}(\theta) \to +\infty\, .
\eez
If $b_1=0$, $a_1b_2\neq 0$, 
\bez
\mathrm{det}(\Omega)\sim -\frac{4|a_1|^2|b_2|^2|r|^2}{|C|^2\kappa^2}<0\, ,\qquad \mbox{as} \quad \mathrm{Re}(\theta) \to -\infty\, .
\eez
If $a_1b_1\neq 0$, 
\bez
\det(\Omega) \sim -\frac{16|r|^2|a_1|^2|b_1|^2}{|C|^2\kappa^2}|\rho|^2 < 0 \qquad \mbox{as} \quad t \to \pm \infty 
\eez
on the line $t = \alpha \,\mathrm{Re}(\mathrm{i}/\gamma)\,x$, where $\mathrm{Re}(\theta) = 0$. Hence $\det(\Omega)$ has a zero and $f$ has singularities. 
 
\paragraph{(2)} If $\gamma$ is imaginary, $\gamma = \mathrm{i} \, k$ with $k \in \mathbb{R} \setminus \{ 0 \}$, the Lyapunov equation requires
\be
	&& |\tilde{\eta}_{11}|^2 +\epsilon\,|\tilde{\eta}_{21}|^2 = 0 \, , \label{3rd_constr1} \\
	&& \Omega_{11} = \tilde{\eta}_{11} \, \tilde{\eta}_{12}^\ast +\epsilon\,\tilde{\eta}_{21} \, \tilde{\eta}_{22}^\ast 
	= \tilde{\eta}_{11}^\ast  \tilde{\eta}_{12}+\epsilon\, \tilde{\eta}_{21}^\ast  \tilde{\eta}_{22} \, , \label{3rd_Om11_and_constr2} \\
	&& \Omega_{12} + \Omega_{21} = |\tilde{\eta}_{12}|^2+\epsilon\, |\tilde{\eta}_{22}|^2 \, .
	\label{3rd_Om12+Om21}
\ee
(\ref{3rd_constr1}) restricts us to the defocusing case, i.e., $\epsilon=-1$. In order to be able to solve the first equation, we   set $b_1 =0$ (or alternatively $a_1=0$),
so that
\bez
	\tilde{\eta}_1 &=& \left( \begin{array}{c} 
		a_1 \, e^{\theta} \\
		( a_1 \rho + a_2 )   \, e^{\theta} + b_2 \, e^{-\theta} 	
	\end{array} \right) \, , \\
	\tilde{\eta}_2 &=&-\frac{1}{C^\ast}  \left( \begin{array}{c}
		a_1 \, (r+\frac{1}{2}\tilde{\gamma}) \, e^{\theta}   \\
	(r+\frac{1}{2}\tilde{\gamma}) \, \big(  a_1 (\rho + 1/(2r)) + a_2 \big) \, e^{\theta}
		- b_2 \, (r-\frac{1}{2}\tilde{\gamma})\, e^{-\theta}
	\end{array} \right) \, ,
\eez
where now
\bez
	\theta = r \, (t- \alpha\, x/k) \, , \qquad
	\rho = \mathrm{i} \, \Big( \frac{\beta+k}{4 r^2} \, \theta -\frac{\alpha\,r \,x}{k^2} \Big) \,    .
\eez
Assuming $a_1 \neq 0$, (\ref{3rd_constr1}) becomes (\ref{3rd_constr}), which is  automatically satisfied if $4|C|^2 > (\beta+k)^2$, in which case $r$ and $\theta$ are real.  
The constraint resulting from the second equality in (\ref{3rd_Om11_and_constr2}) is  
\bez
	0 = \mathrm{Im}(\tilde{\eta}_{11} \tilde{\eta}_{12}^\ast - \tilde{\eta}_{21} \tilde{\eta}_{22}^\ast) 
	= \frac{ r \, \mathrm{Im}\big( a_1 b_2^\ast \, ( 2 r + \tilde{\gamma}) \big)}{|C|^2}  \, ,
\eez
hence  
\bez
 \tilde{\gamma} \, \mathrm{Re}(a_1 b_2^\ast) + 2 \mathrm{i}r \, \mathrm{Im}(a_1 b_2^\ast)  
	= 0 \, ,
\eez
and thus
\bez
	a_1 b_2^\ast = -\frac{c_0\,(\tilde{\gamma}-2r)}{2r} \, ,
\eez
with a real constant $c_0$. Assuming $a_1 \neq 0$, we use this equation 
to eliminate $b_2$. The first equality in 
(\ref{3rd_Om11_and_constr2}) now leads to
\bez
	\Omega_{11} = K_{12} = 2 \, c_0 -\frac{|a_1|^2}{2 r} \, e^{2 \theta} \, .
\eez
The remaining components of $\Omega$ are determined by
\bez
	\Omega_{21t} &=& - \frac{1}{2} \big( \tilde{\eta}_{11}^\ast \tilde{\eta}_{12} + \tilde{\eta}_{21}^\ast \tilde{\eta}_{22} \big) 
	= - \frac{c_0 \tilde{\gamma}}{2r} - \big(|a_1|^2(\rho + \frac{1}{4r}) + a_1^\ast a_2 \big) \, e^{2\theta} \, , \\
	\Omega_{21x} &=& \frac{1}{\gamma} \Big( (\frac{1}{2} \mathrm{i} \alpha \tilde{\eta}_{12} - \tilde{\eta}_{12x}) \, \tilde{\eta}_{11}^\ast + (\frac{1}{2} \mathrm{i} \alpha \tilde{\eta}_{22} + \tilde{\eta}_{22x}) \, \tilde{\eta}_{21}^\ast \Big) = - \frac{\mathrm{i} \alpha}{\gamma} \Omega_{21t} - \frac{\mathrm{i} \alpha}{2 \gamma^2} (|a_1|^2 e^{2 \theta} + 4 c_0 r) \, , \\
	\Omega_{22t} &=& - \frac{1}{2} \big(|\tilde{\eta}_{12}|^2 + |\tilde{\eta}_{22}|^2\big) = \Big( |a_1|^2 \rho^2 - 2 \mathrm{i} \, \mathrm{Im}(a_1 a_2^\ast) \, \rho - |a_2|^2 - \frac{\mathrm{Re}(a_1 a_2^\ast)}{2r} - \frac{|a_1|^2}{8 r^2} \Big) \, e^{2\theta} \\
	&& - \frac{c_0^2 \, |C|^2}{|a_1|^2 \, r^2} e^{-2 \theta} + \frac{c_0 \tilde{\gamma}}{r} \rho + \frac{c_0}{2r} \big(1-\frac{2 \mathrm{i} \tilde{\gamma} \, \mathrm{Im}(a_1 a_2^\ast)}{|a_1|^2} \big) \, , \\
	\Omega_{22x} &=& \frac{1}{\gamma} \Big( \Omega_{21x} -\mathrm{i} \alpha \, \Omega_{22t} - \big(\tilde{\eta}_{12}^\ast \tilde{\eta}_{12x} - \tilde{\eta}_{22}^\ast \tilde{\eta}_{22x} \big) \Big) = - \frac{\mathrm{i} \alpha}{\gamma} \Omega_{22t} + \frac{\alpha}{\gamma^2} \big(\mathrm{i} |a_1|^2 \rho + \mathrm{Im}(a_1 a_2^\ast) - \frac{\mathrm{i} |a_1|^2 \tilde{\gamma}}{8 r^2} \big) \, e^{2\theta} \\
	&& + \frac{4 \mathrm{i} \alpha r c_0}{\gamma^2} \big( \rho - \frac{1}{\gamma} + \frac{3 \tilde{\gamma}}{8 r^2} - \frac{\mathrm{i} \, \mathrm{Im}(a_1 a_2^\ast)}{|a_1|^2} \big) \, ,
\eez 
and hermiticity of $\Omega$. Solving this system, and using (\ref{3rd_Om12+Om21}), we get
\bez
	\Omega_{21} &=& -2 c_0 \rho - \frac{1}{2r} \, \big(|a_1|^2 (\rho+\frac{1}{4r} - \frac{\tilde{\gamma}}{8 r^2}) + a_1^\ast a_2 \big) \, e^{2 \theta} + z_1 \, , \qquad 
	\Omega_{12} = \Omega_{21}^\ast \, , \\
	\Omega_{22} &=& \frac{1}{2r} \Big( |a_1|^2 \rho^2 - \big(2 \mathrm{i} \, \mathrm{Im}(a_1 a_2^\ast) + \frac{|a_1|^2 \tilde{\gamma}}{4 r^2}\big) \, \rho - |a_2|^2 - \frac{\mathrm{Re}(a_1 a_2^\ast)}{2 r} - \frac{|a_1|^2 |C|^2}{8 r^4} + \frac{\mathrm{i} \tilde{\gamma} \, \mathrm{Im}(a_1 a_2^\ast)}{4 r^2} \Big) \, e^{2 \theta} \\
	&& + \frac{c_0^2 \, |C|^2}{2 |a_1|^2 \, r^3} e^{-2 \theta} + 2 c_0 \rho^2 - \frac{4 \mathrm{i} c_0 \, \mathrm{Im}(a_1 a_2^\ast) \, \rho}{|a_1|^2} + \frac{c_0}{2 r} \big( \frac{\mathrm{i} \alpha}{ \gamma^3} \, (2 \gamma \tilde{\gamma} + \mathrm{i} \gamma \beta - 8 r^2) \, x + t \big) + c_2 \, ,
\eez
where $z_1$ is a complex and $c_2$ a real constant. (\ref{3rd_Om12+Om21}) fixes the real part of $z_1$, so that
\bez
	z_1 = \frac{c_0}{2} \big(\frac{1}{r} +4 \mathrm{Re}(\frac{a_2}{a_1}) \big) + \mathrm{i} \, c_1 \, ,
\eez
with an arbitrary real constant $c_1$. We obtain
\be
	f = f_0 \, \Big( 1 - \frac{1}{C \, \det(\Omega)} \big( \tilde{\eta}_{11}^\ast \, (\Omega_{22} \, \tilde{\eta}_{21} - \Omega_{12} \, \tilde{\eta}_{22}) + \tilde{\eta}_{12}^\ast \, (\Omega_{11} \, \tilde{\eta}_{22} - \Omega_{12}^\ast \,  \tilde{\eta}_{21}) \big) \Big) \, .  \label{pw_n=2_Jordan_imag_gamma_solution}
\ee
If $c_0=c_1=c_2=0$, this reduces to a plane wave. In Appendix~\ref{app:pw_n=2_Jordan(2)} we show that $f$ generically has singularities.
\hfill $\Box$
\end{example}

\subsubsection{The degenerate case of the linear system}
Now we address the case where the expression in (\ref{R_eq}) is not invertible. We will focus on the case, where (\ref{R_eq}) is nilpotent, so that zero is its only eigenvalue.
Corresponding results in the focusing case $\epsilon=1$ 
have already been provided in \cite{MH23}, notably the appearance of 
rogue waves (see \cite{Zhaq12} for earlier work). 
In the following, we therefore restrict our considerations to the \emph{defocusing} case $\epsilon=-1$.  

\begin{example}
	\label{ex:degenerate}
Let $n=1$ and $\tilde{\gamma}= \pm 2 \mathrm{i} \, |C|$, hence
\be
	\gamma = \mathrm{i} \, (\pm 2 \, |C| - \beta)\, .\label{gamma}
\ee
Then we have 
\bez
	\tilde{\eta}_1 = c_0 + c_1 \, \rho \, , \qquad
	\tilde{\eta}_2 = - \frac{1}{C^\ast} \big( c_1 + \frac{1}{2} \tilde{\gamma} \, (c_0 + c_1 \, \rho) \big)   \, ,
\eez
with complex constants $c_0,c_1$, and
\be
	\rho= t - \mathrm{i} \frac{ \alpha }{\gamma} \, x \, .\label{rho}
\ee
The constraint obtained from the Lyapunov equation is 
\be
	|c_1|^2=\pm 2\,|C|\,\mathrm{Im}(c_0c_1^\ast)\, .\label{constraint}
\ee
Solving the differential equations for $\Omega$, we get the polynomial expression
\bez
	\Omega = - \frac{|c_1|^2}{3} \rho^3 - \mathrm{Re}(c_0 c_1^\ast) \, \rho^2 - |c_0|^2 \, \rho + \frac{2\mathrm{i}\alpha \, |c_1|^2 x}{\gamma^2 \, \tilde{\gamma}} + c \, ,
\eez
where $c$ is a real constant. We obtain the quasi-rational solution
\bez
	f = f_0 \, \big( 1 - \frac{\tilde{\eta}_1^\ast \, \tilde{\eta}_2}{C \, \Omega} \big) \, .
\eez
If $c_1 \neq 0$, we have $\Omega \sim -\frac{1}{3} |c_1|^2 \, t^3 \to \mp \infty$ as $t \to \pm \infty$. By continuity, $\Omega$ has a zero and the solution has singularities.
\hfill $\Box$
\end{example}

\begin{example}
Let $n=2$ and 
\bez
	\Gamma=\left(\begin{array}{cc}   \gamma & 0 \\ 1 &  \gamma \end{array}\right) \, ,
\eez
where $\gamma$ is given by (\ref{gamma}). Then we have
\bez
	R^2=\left(\begin{array}{cc}  0 & 0 \\ \pm  \mathrm{i} \, |C| & 0 \end{array}\right) \, .
\eez
(\ref{linsys_plane_wave}) now takes the form  	
\bez
	\tilde{\eta}_{11tt}=0\, ,\quad \tilde{\eta}_{11x}=-\mathrm{i}\alpha\gamma^{-1}\tilde{\eta}_{11t}\, ,\quad \tilde{\eta}_{12tt}=\pm\mathrm{i}|C|\,\tilde{\eta}_{11}\, ,\quad \tilde{\eta}_{12x}=-\mathrm{i}\alpha \gamma^{-1}(\tilde{\eta}_{12t}-\gamma^{-1}\tilde{\eta}_{11t})\, ,
\eez
so that 
\bez
	\tilde{\eta}_{11}=c_0+c_1\rho\, ,\qquad \tilde{\eta}_{12}=\pm\mathrm{i}|C|\,\big(\frac{1}{6}c_1\rho^3+\frac{1}{2}c_0\rho^2+c_2\rho+c_3\big)+\frac{\mathrm{i}c_1\alpha x}{\gamma^2}\, ,
\eez
with complex constants $c_0, c_1, c_2, c_3$ and $\rho$ given by (\ref{rho}). Using (\ref{teta2}), we obtain
\bez
	\tilde{\eta}_{21}=-\frac{1}{C^\ast}\big(c_1+\frac{1}{2}\tilde{\eta}_{11}(\gamma+\mathrm{i}\beta)\big)\, ,\qquad \tilde{\eta}_{22}=-\frac{1}{C^\ast}\big(\tilde{\eta}_{12t}+\frac{1}{2}(\tilde{\eta}_{11}+\tilde{\eta}_{12}\,(\gamma+\mathrm{i}\beta))\big)\, .
\eez
The Lyapunov equation requires 
\be
	&& |\tilde\eta_{11}|^2 -  |\tilde{\eta}_{21}|^2 = 0 \, , \label{3rd__constr1} \\
	&& \Omega_{11} = \tilde\eta_{11} \, \tilde\eta_{12}^\ast -\tilde\eta_{21} \, \tilde\eta_{22}^\ast 
	= \tilde{\eta}_{11}^\ast  \tilde\eta_{12}-\, \tilde{\eta}_{21}^\ast  \tilde{\eta}_{22} \, , \label{3rd__Om11_and_constr2} \\
	&& \Omega_{12} + \Omega_{21} = |\tilde{\eta}_{12}|^2- |\tilde{\eta}_{22}|^2 \, .
	\label{3rd__Om12+Om21}
\ee
(\ref{3rd__constr1}) and (\ref{3rd__Om11_and_constr2})
yield (\ref{constraint}) and 
\bez
	2|C|^2\big(\mathrm{Im}(c_0c_2^\ast)-\mathrm{Im}(c_1c_3^\ast)\big)\pm |C|\big(|c_0|^2-2\mathrm{Re}(c_1c_2^\ast)\big)-\mathrm{Im}(c_0c_1^\ast)=0\, ,
\eez  
respectively.  
The first equality in (\ref{3rd__Om11_and_constr2}) now leads to
\bez
\Omega_{11} &=& -\frac{1}{3} |c_1|^2 \rho^3 - \mathrm{Re}(c_0 c_1^\ast) \rho^2 - \frac{1}{\tilde{\gamma}^2} \Big(  \tilde{\gamma}\, \big(2c_0^\ast c_1+ \tilde{\gamma} \, |c_0|^2 \big) -2\,\big(|c_1|^2+\tilde{\gamma}\,  \mathrm{Re}(c_0 c_1^\ast) \big)\Big) \, \rho \\
&&+\frac{2\mathrm{i}\alpha |c_1|^2x}{\gamma^2\,\tilde{\gamma}} +  \frac{1}{\tilde{\gamma}^2} \Big( \tilde{\gamma} \, \big( |c_0|^2 - 2 c_1 c_2^\ast - \tilde{\gamma}     \, (c_0 c_2^\ast - c_1 c_3^\ast) \big) +2c_0^\ast c_1 \Big) \, .
\eez
The remaining components of $\Omega$ are determined by
\bez
	\Omega_{21t}&=&-\frac{1}{2}\big(\tilde{\eta}_{11}^\ast\tilde\eta_{12}+\tilde\eta_{21}^\ast\tilde{\eta}_{22}\big)\, ,\\
	\Omega_{21x}&=&\frac{1}{\gamma}\Big((\frac{1}{2}\mathrm{i}\alpha\tilde{\eta}_{12}-\tilde{\eta}_{12x})\,\tilde{\eta}_{11}^\ast+(\frac{1}{2}\mathrm{i}\alpha\tilde{\eta}_{22}+\tilde{\eta}_{22x})\,\tilde{\eta}_{21}^\ast \Big)\, ,\\
	\Omega_{22t}&=&-\frac{1}{2}\big(|\tilde{\eta}_{12}|^2+|\tilde\eta_{22}|^2\big)\, ,\\
	\Omega_{22x}&=&\frac{1}{\gamma}\Big(\Omega_{21x}-\mathrm{i}\alpha \,\Omega_{22t}-\big(\tilde{\eta}_{12}^\ast\tilde{\eta}_{12x}-\tilde{\eta}_{22}^\ast\tilde{\eta}_{22x}\big)\Big)\, ,
\eez 
and hermiticity of $\Omega$. Solving this system, and using (\ref{3rd_Om12+Om21}), we get
\bez
\Omega_{21}&=&-\frac{1}{60}\tilde{\gamma}\,|c_1|^2\rho^5-\frac{\mathrm{1}}{48}\big(2|c_1|^2+\tilde{\gamma}\,(c_0^\ast c_1+3c_0c_1^\ast)\big)\,\rho^4-\frac{1}{12}\big(2\mathrm{Re}(c_0c_1^\ast)+\tilde{\gamma}\,(|c_0|^2+2c_1^\ast c_2)\big)\,\rho^3\\
&&-\frac{1}{4\tilde{\gamma}^2}\Big(\tilde{\gamma}^3(c_0^\ast c_2+c_1^\ast c_3)+\tilde{\gamma}^2|c_0|^2-2\big(\mathrm{i} \tilde{\gamma}\,\mathrm{Im}(c_0c_1^\ast)+|c_1|^2\big)\Big)\,\rho^2\\
&&-\frac{1}{2\tilde{\gamma}^2}\Big( \tilde{\gamma}^3c_0^\ast c_3+\tilde{\gamma}^2(c_0^\ast c_2-c_1^\ast c_3)+\tilde{\gamma}\,(|c_0|^2-2c_1^\ast c_2)-2 c_0c_1^\ast \Big)\,\rho\\
&&-\frac{\mathrm{i}\alpha}{\gamma^3\tilde{\gamma}}\Big(\gamma\tilde{\gamma}\,(|c_0|^2-c_1^\ast c_2)+\tilde{\gamma}\,(c_0^\ast c_1-2c_0 c_1^\ast)+\mathrm{i}\beta c_0c_1^\ast \Big)\,x \\
&&-\frac{\mathrm{i}\alpha}{2\gamma^2\tilde{\gamma}}\Big(\tilde{\gamma}\,(|c_1|^2\rho+ 2\,c_0^\ast c_1)-2|c_1|^2\Big)\,x\,\rho+z_1\, ,\\
\Omega_{22}&=&\frac{1}{1008}\tilde{\gamma}^2\,|c_1|^2\rho^7+\frac{1}{144}\tilde{\gamma}^2\mathrm{Re}(c_0c_1^\ast)\rho^6+\frac{1}{240}\Big(\tilde{\gamma}^2\big(3|c_0|^2+4\mathrm{Re}(c_1c_2^\ast)\big)-2\big( \mathrm{i}\tilde{\gamma}\,\mathrm{Im}(c_0c_1^\ast)+|c_1|^2\big)\Big)\,\rho^5\\
&&-\frac{1}{48\gamma^2}\Big(\gamma^2\mathrm{Re}\big(2c_0c_1^\ast-\tilde{\gamma}^2(3c_0c_2^\ast+c_1c_3^\ast)\big)-2\mathrm{i}\tilde{\gamma}\big(\gamma^2\mathrm{Im}(c_1c_2^\ast)+|c_1|^2\alpha x\big)\Big)\,\rho^4\\
&&+\frac{\mathrm{i}}{12\gamma^2\tilde{\gamma}^2}\Big(\tilde{\gamma}^3\mathrm{Re}\big(c_0(2c_1^\ast\alpha x-\mathrm{i}\gamma^2\tilde{\gamma} c_3^\ast )\big)+\gamma^2\tilde{\gamma}\,\mathrm{Im}\big(\tilde{\gamma}^2(c_0c_2^\ast+c_1c_3^\ast)+2c_0c_1^\ast\big)-\tilde{c}_1\Big)\,\rho^3\\
&&+\frac{1}{4\gamma^2\tilde{\gamma}^2}\Big(\tilde{c}_2+\mathrm{i}\tilde{\gamma} \,\mathrm{Im}\big(\gamma^2(\tilde{\gamma}^2c_0c_3^\ast-2c_1c_2^\ast)+2\mathrm{i}\tilde{\gamma}c_0c_1^\ast\alpha x\big)+2\mathrm{i}\tilde{\gamma}\,|c_1|^2\alpha x\Big)\rho^2\\
&&+\frac{1}{4\gamma^4\tilde{\gamma}^2}\Big(\tilde{c}_3-2\mathrm{i}\gamma^2\tilde{\gamma}\,\mathrm{Im}\big(2\gamma^2c_0c_2^\ast-\tilde{\gamma}\,(\gamma^2\tilde{\gamma}\,c_2c_3^\ast-2\mathrm{i}c_1c_2^\ast \alpha x)\big)\Big)\,\rho\\
&&+\frac{\alpha x}{2\tilde{\gamma}^2\gamma^4}\Big(\tilde{c}_4+2\mathrm{i}\gamma\,\mathrm{Re}\big(2c_0c_1^\ast(\gamma+2\mathrm{i}\beta)-\gamma\tilde{\gamma}^2\,(2c_0c_2^\ast-c_1c_3^\ast)\big)\Big)+{c}\, ,
\eez
where
\bez
\tilde{c}_1&=&\mathrm{i}\gamma^2\big(\tilde{\gamma}^4|c_2|^2-\tilde{\gamma}^2|c_0|^2+2|c_1|^2\big)\, ,\\
\tilde{c}_2&=&\mathrm{Re}\big(\gamma^2(\tilde{\gamma}^4c_2c_3^\ast-\tilde{\gamma}^2(c_0c_2^\ast-c_1c_3^\ast)+2c_0c_1^\ast\big)+2\mathrm{i}\tilde{\gamma}^3c_1c_2^\ast\alpha x\big)\, ,\\
\tilde{c}_3&=&\mathrm{Re}\big(\gamma^4(\tilde{\gamma}^4|c_3|^2+2\tilde{\gamma}^2(c_0c_3^\ast-|c_2|^2)+2|c_0|^2)-4\tilde{\gamma}^2|c_1|^2\alpha^2x^2+4\mathrm{i}\gamma^2\tilde{\gamma}\alpha x(\tilde{\gamma}^2c_1c_3^\ast+c_0c_1^\ast)\big)\, ,\\
\tilde{c}_4&=&\mathrm{Re}\big(\mathrm{i}\gamma^2\tilde{\gamma}^3(2c_0c_3^\ast-|c_2|^2) - 4\gamma\tilde{\gamma} c_1c_2^\ast \beta+\mathrm{i}\gamma\tilde{\gamma}\,|c_0|^2\,(\gamma-2\mathrm{i}\beta)-2\tilde{\gamma}^2c_0c_1^\ast \alpha x+ 4\beta|c_1|^2\big)\, ,
\eez
and $z_1$ is a complex constant, $c$ a real constant. 
(\ref{3rd__Om12+Om21}) fixes the real part of $z_1$, so that
\bez
z_1=\frac{1}{2\tilde{\gamma}^2}\Big(\mathrm{i}\tilde{\gamma}^3\mathrm{Im}(c_2c_3^\ast)-\tilde{\gamma}^2(|c_2|^2-\mathrm{Re}(c_0c_3^\ast))-2\mathrm{i}\tilde{\gamma}\,\mathrm{Im}(c_0c_2^\ast)+|c_0|^2\Big) +\mathrm{i}\tilde{c}\, ,
\eez
with an arbitrary real constant $\tilde{c}$.
The solution of the Laypunov equation is 
\bez
	\Omega=\left(\begin{array}{cc}   \kappa^{-1}K_{11} & -\kappa^{-2}K_{11}+\kappa^{-1}K_{12} \\ -\kappa^{-2}K_{11}+\kappa^{-1}K_{21} &  2\kappa^{-3}K_{11}-\kappa^{-2}\,(K_{12}+K_{21})+\kappa^{-1}K_{22} \end{array}\right)\, ,
\eez
where $\kappa=2\mathrm{Re}(\gamma)$ and $K$ is given by (\ref{K_n=2Jordan}). More explicitly, 
\bez
	K=\left(\begin{array}{cc}   |\tilde{\eta}_{11}|^2-|\tilde{\eta}_{21}|^2&\tilde{\eta}_{11}\tilde{\eta}_{12}^\ast-\tilde{\eta}_{21}\tilde{\eta}_{22}^\ast \\ \tilde{\eta}_{12}\tilde{\eta}_{11}^\ast-\tilde{\eta}_{22}\tilde{\eta}_{21}^\ast & |\tilde{\eta}_{12}|^2-|\tilde{\eta}_{22}|^2 \end{array}\right)\, .
\eez
Inserting the expressions for $\tilde{\eta}_1$, $\tilde{\eta}_2$ and $\Omega$ in
\bez 
	f=f_0\,\Big(1-\frac{1}{C\,\mathrm{det}(\Omega)}\big(\tilde{\eta}_{11}^\ast(\Omega_{22}\tilde\eta_{21}-\Omega_{12}\tilde{\eta}_{22})+\tilde{\eta}_{12}^\ast\,(\Omega_{11} \tilde{\eta}_{22}-\Omega_{12}^\ast\tilde{\eta}_{21})\big)\Big)\, ,
\eez
determines a quasi-rational solution of (\ref{CCD}).
If $c_1 \neq 0$, we have $\det(\Omega) \sim |C|^2|c_1|^4 \rho^{10}/4725 \to + \infty$ as $\rho \to \pm\infty$.   
If $\alpha \neq 0$, 
$\mathrm{det}(\Omega)$ is approximately a linear polynomial in $x$ as $x \to \pm \infty$ 
on the line $t = \mathrm{i} \, \alpha x/\gamma$ (where $\rho = 0$). Therefore, there must exist cases where $\mathrm{det}(\Omega)<0$.  By continuity,  $\det(\Omega)$ has a zero and $f$ has singularities.
\hfill $\Box$
\end{example}

\section{A vectorial Darboux transformation for a noncommutative version of AKNS(-1)}
\label{sec:ncAKNS(-1)}
Section 4.2 in \cite{MH23} allows to generalize the vectorial Darboux transformation to noncommutative versions of (\ref{AKNS(-1)}). 	 
Using the bidifferential calculus specified there and introducing
\bez
    \Phi = \phi - \frac{1}{2} J x \, ,
\eez
the ``abstract" equation 
\be
   \bd \d \phi = \d \phi \wedge \d \phi \, , \label{bidiff_phi_eq}
\ee   
which admits a binary Darboux transformation, 
takes the form (\ref{genAKNS(-1)}) \cite{DMH10AKNS,DKMH11acta,MH23}. We choose $\phi(x,t)$ as an $m \times m$ matrix and $J$ as a constant $m \times m$ matrix over a (possibly noncommutative) unital associative algebra $\mathcal{A}$ with multiplicative identity element $\boldsymbol{1}$. 

Let now $m=2$ and $J = \mathrm{diag}(\boldsymbol{1},-\boldsymbol{1})$. 
Decomposing $\phi$ as follows,
\be
  \phi = \left( \begin{array}{cc} p & f \\
 	u & -\tilde{p} \end{array} \right) \, , \label{phi_decomp}
\ee
with entries\footnote{More generally, we can take $\phi$ to be an $m \times m$ matrix over $\mathcal{A}$, where $p$ and $\tilde{p}$ 
are, respectively, $m_1 \times m_1$ and $m_2 \times m_2$ matrices over $\mathcal{A}$, with $m = m_1+m_2$. Then, for example, we can choose $m_2=1$, so that $f$ is a column vector. If $\mathcal{A}$ is the algebra of complex functions (of independent variables $x$ and $t$), this leads to a rather complicated vector version of (\ref{AKNS(-1)}). We will meet (reduced forms of) a simpler one in this section. \label{foot_ncgCD} }  
in $\mathcal{A}$, (\ref{genAKNS(-1)}) results in the system of equations (cf. \cite{MH23,Ma25})
\be
  f_{xt} = - a \, f - f \, \tilde{a}  \, , \qquad
  u_{xt} = - \tilde{a} \, u - u \, a \, ,  \qquad
  a_t = (f u)_x \, , \qquad  \tilde{a}_t = (u f)_x \, , \label{ncAKNS(-1)}
\ee 
where we introduced
\bez
  a =  p_x - \frac{1}{2} \boldsymbol{1}  \, , \qquad 
  \tilde{a} = \tilde{p}_x - \frac{1}{2} \boldsymbol{1} \, .
\eez 
This is obviously a noncommutative version of (\ref{AKNS(-1)}).\footnote{The system, which results via $u = \epsilon \, f$ from (\ref{ncAKNS(-1)}),  
appeared in Section~5.1 of \cite{DMH10AKNS} and in \cite{DKMH11acta} (matrix SIT equations). It has also been  considered later in \cite{Mush+Hass14,Sarf+Sale18,Popo+Sakh20}.}
(\ref{ncAKNS(-1)}) also results from (\ref{genAKNS(-1)}) by using the decomposition (\ref{Phi_decomp}) of $\Phi$.\footnote{It should be noticed, however, that (\ref{Phi_decomp}) and (\ref{phi_decomp}) are only compatible if $J$ is diagonal (over $\mathcal{A}$).}
The following recalls from Section~4.2 in \cite{MH23} a vectorial binary Darboux transformation for 
the system (\ref{ncAKNS(-1)}).\footnote{Further generalizations are obtained according to footnote~\ref{foot_ncgCD}.}

\begin{theorem}
\label{thm:ncAKNS(-1)}
Let $\mathcal{A}$ be an associative algebra and $\Delta,\Gamma$ 
constant invertible $n \times n$ matrices over $\mathcal{A}$.
Let $f,u,a,\tilde{a} \in \mathcal{A}$ constitute a solution of 
(\ref{ncAKNS(-1)}) and $n$-component row, respectively column vectors (over $\mathcal{A}$), $\theta_i$ and $\eta_i$, $i=1,2$, solve the coupled linear ODE system
\bez
	&& \theta_{1x} \Delta = - a \, \theta_1 - f_x \, \theta_2 \, , \qquad
	\theta_{2x} \Delta = - u_x \, \theta_1 + \tilde{a} \, \theta_2 \, ,  \\
	&& \theta_{1t} = \frac{1}{2} \theta_1 \, \Delta + f \, \theta_2 \, , \qquad
	\theta_{2t} = - u \, \theta_1 - \frac{1}{2} \theta_2 \, \Delta \, , \\
	&&  \Gamma \, \eta_{1x} = \eta_1 \, a + \eta_2 \, u_x \, , \qquad
	\Gamma \, \eta_{2x} = \eta_1 \, f_x - \eta_2 \, \tilde{a} \, , \\
	&& \eta_{1t} = -\frac{1}{2} \Gamma \, \eta_1 + \eta_2 \, u \, , \qquad
	\eta_{2t} = - \eta_1 \, f + \frac{1}{2} \Gamma \, \eta_2 \, .       
\eez
Furthermore, let $\Omega$ be an $n \times n$ 
matrix over $\mathcal{A}$, solving the Sylvester equation
\bez
	\Gamma \Omega - \Omega \Delta 
	= \eta_1 \theta_1 + \eta_2 \theta_2
\eez
and 
\bez
	\Omega_x \Delta = - \eta_{1x} \theta_1 - \eta_{2x}  \theta_2 \, , \qquad
	\Omega_t = - \frac{1}{2} ( \eta_1 \theta_1 - \eta_2 \theta_2 ) \, .
\eez
Then, wherever $\Omega$ is invertible, 
\bez
	f' = f - \theta_1 \Omega^{-1} \eta_2 \, , \qquad
	u' = u - \theta_2 \Omega^{-1} \eta_1  \, , \qquad
	a' = a - (\theta_1 \Omega^{-1} \eta_1)_x \, , \qquad
	\tilde{a}' = \tilde{a} + (\theta_2 \Omega^{-1} \eta_2)_x \, ,
\eez
determines a new solution of (\ref{ncAKNS(-1)}). 
\hfill $\Box$
\end{theorem}

\begin{remark}
If matrices over $\mathcal{A}$ admit a trace operation, then we have
\be
	\mathrm{Tr}(\theta_1 \Omega^{-1} \eta_1 + \theta_2 \Omega^{-1} \eta_2)
	=  \mathrm{Tr}\big( ( \eta_1 \theta_1 + \eta_2 \theta_2 ) \, \Omega^{-1} \big)
	=  \mathrm{Tr}\big( (\Gamma \Omega - \Omega \Delta) \, \Omega^{-1} \big)
	=  \mathrm{Tr}(\Gamma) -  \mathrm{Tr}(\Delta)  \, , \label{trace_identity}
\ee
using the Sylvester equation in the preceding theorem (also see \cite{MH23}). If $\mathrm{Tr}(a) = \mathrm{Tr}(\tilde{a})$, this implies $\mathrm{Tr}(a') = \mathrm{Tr}(\tilde{a}')$, since $\Gamma$ and $\Delta$ are constant matrices. 
If $\mathcal{A}$ is the algebra of smooth functions on (an open subset of) $\mathbb{R}^2$, these relations  
become $a = \tilde{a}$ and $a' = \tilde{a}'$. 
\hfill $\Box$
\end{remark}

\paragraph{Hermitian conjugation reduction.} 
Let $^\dagger$ be an anti-involution on matrices over $\mathcal{A}$. The reduction conditions
\be
u = \epsilon \, f^\dagger \, , \qquad a^\dagger = a \, , \qquad \tilde{a}^\dagger = \tilde{a} \, ,  \label{nc_red}
\ee     
reduce (\ref{ncAKNS(-1)}) to
\be
f_{xt} = - a \, f - f \, \tilde{a}  \, , \qquad
a_t = \epsilon \, (f f^\dagger)_x \, , \qquad  
\tilde{a}_t = \epsilon \, (f^\dagger f)_x \, ,  \label{ncAKNS(-1)_red}
\ee
which may be regarded as a noncommutative version of the CCD equations. Supplemented by 
\be
\theta_1 = \eta_1^\dagger \, , \qquad 
\theta_2 = \epsilon \, \eta_2^\dagger \, \qquad 
\Delta = - \Gamma^\dagger \, , \qquad    \label{CCD_red}
\ee
(\ref{nc_red}) reduces Theorem~\ref{thm:ncAKNS(-1)} to the following result.

\begin{corollary}
\label{cor:ncAKNS(-1)_red}	
Let $\mathcal{A}$ be an associative algebra and $\Gamma$ a 
constant invertible $n \times n$ matrix over $\mathcal{A}$.
Let $f,a,\tilde{a} \in \mathcal{A}$ constitute a solution of 
(\ref{ncAKNS(-1)_red}) and $n$-component column vectors (over $\mathcal{A}$), $\eta_i$, $i=1,2$, solve the coupled 
linear ODE system
\bez
	&&  \Gamma \, \eta_{1x} = \eta_1 \, a + \eta_2 \, u_x \, , \qquad
	\Gamma \, \eta_{2x} = \eta_1 \, f_x - \eta_2 \, \tilde{a} \, , \\
	&& \eta_{1t} = -\frac{1}{2} \Gamma \, \eta_1 + \eta_2 \, u \, , \qquad
	\eta_{2t} = - \eta_1 \, f + \frac{1}{2} \Gamma \, \eta_2 \, .       
\eez
Furthermore, let $\Omega$ be an $n \times n$ 
matrix over $\mathcal{A}$, solving the Sylvester equation
\bez
	\Gamma \Omega - \Omega \Delta 
	= \eta_1 \eta_1^\dagger + \epsilon \, \eta_2 \eta_2^\dagger
\eez
and 
\bez
	\Omega_x \Gamma^\dagger = \eta_{1x} \eta_1^\dagger + \epsilon \,  \eta_{2x}  \eta_2^\dagger \, , \qquad
	\Omega_t = - \frac{1}{2} ( \eta_1 \eta_1^\dagger - \epsilon \, \eta_2 \eta_2^\dagger ) \, ,
\eez
and satisfying $\Omega^\dagger = \Omega$. Then, wherever $\Omega$ is invertible, 
\bez
	f' = f - \eta_1^\dagger \Omega^{-1} \eta_2 \, , \qquad
	a' = a - (\eta_1^\dagger \Omega^{-1} \eta_1)_x \, , \qquad
	\tilde{a}' = \tilde{a} + \epsilon \, (\eta_2^\dagger \Omega^{-1} \eta_2)_x \, ,
\eez
determines a new solution of (\ref{ncAKNS(-1)_red}). 
\hfill $\Box$
\end{corollary}

\subsection{A 2-component vector version of the CCD equations}
Let now $f$ be a $2 \times 2$ matrix of the form
\bez
f = \left( \begin{array}{cc} f_1 & f_2 \\
	-f_2^\ast & f_1^\ast \end{array} \right) \, ,
\eez
with complex functions $f_1,f_2$, 
and $u = \epsilon \, f^\dagger$. Then we 
have\footnote{This means that $f/\|f\|$ is a unitary matrix.} 
$f f^\dagger = f^\dagger f = \| f \|^2 \, 1_2$, where 
$\| f \|^2 = |f_1|^2 + |f_2|^2$. Imposing also $\tilde{a} = a$, the system (\ref{ncAKNS(-1)_red}) takes the form
\be
f_{\mu,xt} + 2 a \, f_{\mu} = 0  \qquad \mu=1,2 \, , \qquad
a_t = \epsilon \, (\|f\|^2)_x \, ,      \label{vCCD}
\ee
where $a$ is now taken to be a real scalar (since the matrix $a$ is a real scalar times the identity matrix).  This is the 2-component vector version of (\ref{CCD}) explored in \cite{Yu+Lao16,XYZ16,Sarf+Sale18,SFZ22}.

The set of matrices (of functions) of the form of $f$ above is a unital associative algebra $\mathcal{A}$ over $\mathbb{R}$. 
In fact, $f$ has values in a familiar representation of the algebra $\mathbb{H}$ of quaternions by complex $2 \times 2$ 
matrices. The map $(f_1,f_2) \mapsto f$, at fixed $(x,t)$, is a fundamental bijection and linear isometry $\mathbb{C}^2 \rightarrow \mathbb{H}$.  
The algebra $\mathcal{A}$ inherits the Hermitian transpose $^\dagger$ as an anti-involution, which extends to matrices over $\mathcal{A}$. 
Corollary~\ref{cor:ncAKNS(-1)_red} leads to the following result. 

\begin{corollary}
\label{cor:vCCD_vDT}
Let $\Gamma$ be a constant invertible $n \times n$ matrix over the algebra $\mathcal{A}$, defined above, and $(f_1,f_2,a)$ a solution of	(\ref{vCCD}). 
Let $n$-component column vectors (over $\mathcal{A}$), $\eta_1$ and $\eta_2$, solve the coupled linear ODE system
\be
	&& \Gamma  \eta_{1x} - a \,  \eta_1  = \epsilon \, \eta_2 \, f_x^\dagger \, , \qquad
	\Gamma  \eta_{2x} + a \, \eta_2 = \eta_1 f_x  \, , \nonumber \\
	&& \eta_{1t} + \frac{1}{2} \Gamma \eta_1 = \epsilon \, \eta_2 f^\dagger 
	\, , \qquad \;
	\eta_{2t} - \frac{1}{2} \Gamma \eta_2 = - \eta_1 f 
	\, . \label{vCCD_linsys}
\ee
Furthermore, let $\Omega$ be an $n \times n$ matrix over $\mathcal{A}$, solving the Lyapunov equation
\bez
	\Gamma \Omega + \Omega \Gamma^\dagger
	= \eta_1 \, \eta_1^\dagger 
	+ \epsilon \, \eta_2 \, \eta_2^\dagger
\eez
and 
\bez
	\Omega_x \Gamma^\dagger = \eta_{1x} \, \eta_1^\dagger + \epsilon \, \eta_{2x} \, \eta_2^\dagger \, , \qquad
	\Omega_t = - \frac{1}{2} ( \eta_1 \, \eta_1^\dagger - \epsilon \, \eta_2 \, \eta_2^\dagger ) \, .
\eez
If, moreover, $\Omega^\dagger = \Omega$, then  
\bez
	\left( \begin{array}{cc} f'_1 & f'_2 \\
		-{f'_2}^\ast & {f'_1}^\ast \end{array} \right)
	=  \left( \begin{array}{cc} f_1 & f_2 \\
		-f_2^\ast & f_1^\ast \end{array} \right)
	- \eta_1^\dagger \, \Omega^{-1} \eta_2 \, ,
\eez
together with
\bez
	a' = a - \frac{1}{2} \mathrm{Tr}( \eta_1^\dagger \Omega^{-1} \eta_1 )_x \, , 
\eez
determines a new solution $(f'_1,f'_2,a')$ of (\ref{vCCD}), wherever $\Omega$ is invertible. 
\end{corollary}
\begin{proof}
We have to show that $\tilde{a} = a$ is a consistent reduction of the vectorial Darboux transformation 
in Corollary~\ref{cor:ncAKNS(-1)_red}, i.e., that $a = \tilde{a}$ implies $a' = \tilde{a}'$. The latter is equivalent to 
$ (\eta_1^\dagger \Omega^{-1} \eta_1)_x = - \epsilon \, (\eta_2^\dagger \Omega^{-1} \eta_2)_x$. 
First we note that $\eta_1^\dagger \Omega^{-1} \eta_1$ and $ \eta_2^\dagger \Omega^{-1} \eta_2$ are Hermitian 
elements of $\mathcal{A}$. As a consequence, they are real functions times the identity matrix $1_2$. (\ref{trace_identity}) now 
leads to $\tilde{a}' = a'$. We obtain the scalar corresponding to $\eta_1^\dagger \Omega^{-1} \eta_1$ by taking 
half of its trace.
\end{proof}

Writing the matrices over $\mathcal{A}$, appearing in Corollary~\ref{cor:vCCD_vDT}, in the form
\bez
&&  \Gamma = \big( \Gamma^{ij} \big) \, , \quad 
\Gamma^{ij} = \left( \begin{array}{cc} \gamma^{ij}_1 & \gamma^{ij}_2 \\ - \gamma^{ij \ast}_2 & \gamma^{ij \ast}_1 \end{array} \right) \, , \quad
\eta_\mu = \left( \begin{array}{c} \eta^1_\mu \\ \vdots \\ \eta^n_\mu \end{array}  \right)  \, , \quad  
\eta^i_\mu = \left( \begin{array}{cc} \eta^i_{\mu 1} & \eta^i_{\mu 2} \\ 
	- \eta^{i \ast}_{\mu 2} & \eta^{i \ast}_{\mu 1} \end{array} \right) \, , \\
&& \Omega = \big( \Omega^{ij} \big) \, , \quad 
\Omega^{ij} =  \left( \begin{array}{cc} \Omega^{ij}_1 & \Omega^{ij}_2 \\ - \Omega^{ij \ast}_2 & \Omega^{ij \ast}_1 \end{array} \right) \, ,
\eez
where $i,j=1,\ldots,n$ and $\mu = 1,2$, and introducing new matrices
\bez
\Gamma_\mu = \big( \gamma^{ij}_\mu \big) \, , \qquad
\eta_{\mu \nu} = \left( \begin{array}{c} \eta^1_{\mu \nu} \\ \vdots 
	\\ \eta^n_{\mu \nu} \end{array} \right)  \, , \qquad
\Omega_\mu = \big( \Omega^{ij}_\mu \big) \, ,
\eez
where $\mu,\nu = 1,2$, 	
the linear system (\ref{vCCD_linsys}) is equivalent to
\bez
&&  \Gamma_1 \, \eta_{11x} - \Gamma_2 \, \eta_{12x}^\ast - a \, \eta_{11} 
- \epsilon \, ( f_{1x}^\ast \, \eta_{21}  + f_{2x}^\ast \, \eta_{22}  ) = 0 \, , \\
&&  \Gamma_1 \, \eta_{12x} + \Gamma_2 \, \eta_{11x}^\ast - a \, \eta_{12} 
+ \epsilon \, ( f_{2x} \, \eta_{21} - f_{1x} \, \eta_{22} ) = 0 \, , \\  
&&  \Gamma_1 \, \eta_{21x} - \Gamma_2 \, \eta_{22x}^\ast + a \, \eta_{21} 
- f_{1x} \, \eta_{11} + f_{2x}^\ast \, \eta_{12} = 0 \, , \\
&&  \Gamma_1 \, \eta_{22x} + \Gamma_2 \, \eta_{21x}^\ast + a \, \eta_{22} 
- f_{2x} \, \eta_{11} - f_{1x}^\ast \, \eta_{12} = 0 \, , 
\eez
and 
\bez
&& \eta_{11t} + \frac{1}{2} ( \Gamma_1 \eta_{11} - \Gamma_2 \eta_{12}^\ast ) 
- \epsilon \, ( f_1^\ast \, \eta_{21} + f_2^\ast \, \eta_{22} ) = 0 \, , \\
&& \eta_{12t} + \frac{1}{2} ( \Gamma_1 \eta_{12} + \Gamma_2 \eta_{11}^\ast ) 
- \epsilon \, ( f_1 \, \eta_{22} - f_2 \, \eta_{21} ) = 0 \, , \\
&& \eta_{21t} - \frac{1}{2} ( \Gamma_1 \eta_{21} - \Gamma_2 \eta_{22}^\ast ) 
+ f_1 \, \eta_{11} - f_2^\ast \, \eta_{12} = 0 \, , \\ 
&& \eta_{22t} - \frac{1}{2} ( \Gamma_1 \eta_{22} + \Gamma_2 \eta_{21}^\ast ) 
+ f_2 \, \eta_{11} + f_1^\ast \, \eta_{12} = 0 \, ,
\eez
and the Lyapunov equation becomes
\bez
&&   \Gamma_1 \Omega_1 + \Omega_1 \Gamma_1^\dagger - \Gamma_2 \Omega_2^\ast 
+ \Omega_2 \Gamma_2^\dagger
= \eta_{11} \eta_{11}^\dagger + \eta_{12} \eta_{12}^\dagger   
+ \epsilon \, ( \eta_{21} \eta_{21}^\dagger + \eta_{22} \eta_{22}^\dagger ) \, , \\
&&   \Gamma_1 \Omega_2 + \Omega_2 \Gamma_1^T + \Gamma_2 \Omega_1^\ast 
- \Omega_1 \Gamma_2^T
= -\eta_{11} \eta_{12}^T + \eta_{12} \eta_{11}^T   
+ \epsilon \, ( - \eta_{21} \eta_{22}^T + \eta_{22} \eta_{21}^T ) \, .   
\eez
The hermiticity condition for $\Omega$ translates to $\Omega_1 = \Omega_1^\dagger$ 
and $\Omega_2 = - \Omega_2^T$. Using this, the last two equations can be replaced by
\bez
&&   \Gamma_1 \Omega_1 + \Omega_1 \Gamma_1^\dagger + \Gamma_2 \Omega_2^\dagger 
+ \Omega_2 \Gamma_2^\dagger
= \eta_{11} \eta_{11}^\dagger + \eta_{12} \eta_{12}^\dagger   
+ \epsilon \, ( \eta_{21} \eta_{21}^\dagger + \eta_{22} \eta_{22}^\dagger ) \, , \\
&&   \Gamma_1 \Omega_2 + \Omega_2 \Gamma_1^T + \Gamma_2 \Omega_1^T 
- \Omega_1 \Gamma_2^T
= -\eta_{11} \eta_{12}^T + \eta_{12} \eta_{11}^T   
+ \epsilon \, ( - \eta_{21} \eta_{22}^T + \eta_{22} \eta_{21}^T ) \, .   
\eez
Without restriction of generality, $\Gamma$ may be assumed to be (upper or lower) triangular (over $\mathcal{A}$) \cite{Lee49}. Consequently, the complex $n \times n$ matrices $\Gamma_1$ and $\Gamma_2$ can both be taken to be triangular.  

If $\Gamma_2 =0$, the linear system takes the form
\bez
&& \left( \begin{array}{c} \eta_{11} \\ \eta_{12} \\ \eta_{21} \\ \eta_{22} \end{array}  \right)_x 
= \left( \begin{array}{cccc} a & 0 & \epsilon \, f_{1x}^\ast & \epsilon \, f_{2x}^\ast \\
	0 & a & - \epsilon \, f_{2x} & \epsilon \, f_{1x} \\
	f_{1x} & - f_{2x}^\ast & -a & 0 \\
	f_{2x} & f_{1x}^\ast & 0 & -a \end{array} \right) \otimes \Gamma_1^{-1} \, 
\left( \begin{array}{c} \eta_{11} \\ \eta_{12} \\ \eta_{21} \\ \eta_{22} \end{array}  \right)	\, , \\
&& \left( \begin{array}{c} \eta_{11} \\ \eta_{12} \\ \eta_{21} \\ \eta_{22} \end{array}  \right)_t 
= \left( \begin{array}{cccc} - \frac{1}{2} \Gamma_1 & 0 & \epsilon \, f_1^\ast \, 1_n & \epsilon \, f_2^\ast \, 1_n \\
	0 & - \frac{1}{2} \Gamma_1 & - \epsilon \, f_2 \, 1_n & \epsilon \, f_1 \, 1_n \\
	-f_1 \, 1_n & f_2^\ast \, 1_n & \frac{1}{2} \Gamma_1 & 0 \\
	-f_2 \, 1_n & -f_1^\ast \, 1_n & 0 & \frac{1}{2} \Gamma_1 \end{array} \right) \left( \begin{array}{c} \eta_{11} \\ \eta_{12} \\ \eta_{21} \\ \eta_{22} \end{array}  \right)	\, .
\eez

\begin{remark}
The first and third equation of the linear system (\ref{vCCD_linsys}) can be rewritten as 
\bez
	\eta_2 = \frac{\epsilon}{\|f_x\|^2} (\Gamma \eta_{1x} - a \, \eta_1) \, f_x 
	= \frac{\epsilon}{\|f\|^2} (\eta_{1t} + \frac{1}{2} \Gamma \eta_1) \, f \, ,    
\eez
wherever $\|f\|$ and $\|f_x\|$ are different from zero. Using this in the remaining equations in (\ref{vCCD_linsys}), they become second-order ODEs for $\eta_1$.
\hfill $\Box$
\end{remark}

\begin{remark}
\label{rem:vCCD_superposition}
The following superposition property holds. Let $(\Gamma^{(i)},\eta^{(i)}_1,\eta^{(i)}_2,\Omega^{(i)})$,
$i=1,2$, be data that determine solutions $f_1^{(i)},f_2^{(i)},a^{(i)}$ of 
(\ref{vCCD}), with the same seed solution. Let
\bez
	\Gamma = \left( \begin{array}{cc} \Gamma^{(1)} & 0 \\
		0 & \Gamma^{(2)} \end{array} \right) \, , \quad
	\eta_1 = \left(\begin{array}{c} \eta^{(1)}_1 \\ \eta^{(2)}_1
	\end{array} \right) \, , \quad
	\eta_2 = \left(\begin{array}{c} \eta^{(1)}_2 \\ \eta^{(2)}_2
	\end{array} \right) \, , \quad	
	\Omega = \left( \begin{array}{cc} \Omega^{(1)} & \Omega^{(12)} \\
		\Omega^{(21)} & \Omega^{(2)} \end{array} \right) \, .
\eez
Then the linear system in Corollary~\ref{cor:vCCD_vDT} is solved and it only remains to determine the matrices $\Omega^{(12)}$ and $\Omega^{(21)}$ in order to obtain a new solution of (\ref{CCD}), a nonlinear superposition of the above two solutions. The Lyapunov equation (\ref{Lyap}) reduces to the two Sylvester equations (over quaternions) 
\bez
	&&  \Gamma^{(1)} \Omega^{(12)} + \Omega^{(12)} \Gamma^{(2)\dagger}
	= \eta^{(1)}_1 \, \eta^{(2)\dagger}_1
	+ \epsilon \, \eta^{(1)}_2 \, \eta^{(2)\dagger}_2 \, , 
	\\
	&& \Gamma^{(2)} \Omega^{(21)} + \Omega^{(21)} \Gamma^{(1)\dagger}
	= \eta^{(2)}_1 \, \eta^{(1)\dagger}_1
	+ \epsilon \, \eta^{(2)}_2 \, \eta^{(1)\dagger}_2 \, .
\eez
If the right spectra (see, e.g., \cite{Bolo16}) of $\Gamma^{(1)}$ and $-\Gamma^{(2)\dagger}$ are disjoint, these equations have unique solutions $\Omega^{(12)}$ and $\Omega^{(21)}$. Otherwise additional equations have to be solved.	
\hfill $\Box$
\end{remark}

\begin{remark}
Using split-quaternions instead of quaternions, we obtain in the same way a vectorial Darboux transformation for  
(\ref{vCCD}) with $\|f\|^2$ replaced by an indefinite quadratic form. Such an equation has been explored in \cite{SFZ22}.
\hfill $\Box$
\end{remark}

\begin{remark}
Let $\mathcal{A}$ be the noncommutative algebra of biquaternion-valued functions
\bez
	f = f_1 \, \boldsymbol{1} + f_2 \, \boldsymbol{i} 
	+ f_3 \, \boldsymbol{j} + f_4 \, \boldsymbol{k} \, ,
\eez
with complex functions $f_\mu$, $\mu=1,\ldots,4$, on $\mathbb{R}^2$, using the standard basis elements of $\mathcal{A}$. The usual quaterionic conjugation is combined with complex conjugation,   
\bez
	f^\dagger = f_1^\ast \, \boldsymbol{1} - f_2^\ast \, \boldsymbol{i} 
	- f_3^\ast \, \boldsymbol{j} - f_4^\ast \, \boldsymbol{k} \, .
\eez
We extend $^\dagger$ with transposition to matrices over $\mathcal{A}$. Note that $f f^\dagger = f^\dagger f = \|f\|^2 \boldsymbol{1}$, where $\|f\|^2 = \sum_{\mu=1}^4 f_\mu^2$. 
Now one obtains from Corollary~\ref{cor:ncAKNS(-1)_red} 
a vectorial Darboux transformation for the four-component version of (\ref{vCCD}), analogous to Corollary~\ref{cor:vCCD_vDT}. 
A version with an indefinite quadratic form is treated by using split-biquaternions.
\hfill $\Box$
\end{remark}

\begin{remark}
In \cite{Mush+Hass14,Sarf+Sale18}, a Darboux transformation has been obtained for a noncommutative version of (\ref{vCCD}), but only applied there to generate solutions from trivial seed.
In \cite{XYZ16}, Hirota's bilinear method has been used to obtain 
such soliton solutions of (\ref{vCCD}). 	
Also in \cite{SFZ22} a Darboux transformation has been derived, moreover applied to the case of a plane wave seed. 
\hfill $\Box$
\end{remark}

\subsubsection{The case of trivial seed}
For $f=0$ and $a=-1/2$, the linear system (\ref{vCCD_linsys}) decouples and has the general solution
\bez
\eta_1 = e^{-\Psi} \, A \, , 
\qquad
\eta_2 = e^{\Psi} \, B \, , \qquad
\Psi = \frac{1}{2}(\Gamma^{-1} x + \Gamma t) \, ,
\eez
where $A,B$ are constant $n$-component column vectors having entries $A_i$, respectively $B_i$, in $\mathcal{A}$. 

We restrict our considerations to the case where $\Gamma$ is diagonal over $\mathcal{A}$, i.e.,
\bez
\Gamma = \mathrm{diag}(\Gamma_1,\ldots,\Gamma_n) \, ,
\qquad \quad \Gamma_i \in \mathcal{A} \, , \quad
i=1,\ldots,n \, .
\eez
Then $\Psi = \mathrm{diag}(\Psi_1,\ldots,\Psi_n)$,  
with $\Psi_i = \frac{1}{2}(\Gamma_i^{-1} x + \Gamma_i t)$, and the Lyapunov equation  decomposes into a
sequence of $2 \times 2$ matrix Sylvester equations,
\bez
\Gamma_i \, \Omega_{ij} + \Omega_{ij} \, \Gamma_j^\dagger &=& (\eta_1 \eta_1^\dagger 
+ \epsilon \, \eta_2 \eta_2^\dagger)_{ij} \\
&=& e^{-\Psi_i} \, A_i A_j^\dagger \, e^{-\Psi_j^\dagger} + \epsilon \, 
e^{\Psi_i} \, B_i B_j^\dagger \, e^{\Psi_j^\dagger}
\qquad i,j=1,\ldots,n \, .
\eez

\begin{example}
Let $n=1$. Then $\Gamma \in \mathcal{A}$. Restricting it to be diagonal\footnote{In the general (non-diagonal) case, the solution of the Lyapunov equation is easily obtained, but the expressions for its components are already quite lengthy.}, so that $\Gamma = \mathrm{diag}(\gamma,\gamma^\ast)$,  
writing 
\bez
	A = \left( \begin{array}{cc} a_1 & a_2 \\
		-a_2^\ast & a_1^\ast \end{array} \right) \, , \qquad
	B = \left( \begin{array}{cc} b_1 & b_2 \\
		-b_2^\ast & b_1^\ast \end{array} \right) \, ,
\eez
with $a_1,a_2,b_1,b_2 \in \mathbb{C}$, and
assuming $\mathrm{Re}(\gamma) \neq 0$, we obtain
\bez
	\Omega &=& \frac{1}{2 \mathrm{Re}(\gamma)}
	\big( e^{-\Psi} \, A A^\dagger \, e^{-\Psi^\dagger} + \epsilon \, 
	e^{\Psi} \, B B^\dagger \, e^{\Psi^\dagger} 
	\big) 
	= \frac{1}{2 \mathrm{Re}(\gamma)}
	\big( \|A\|^2 e^{-\Psi} (e^{-\Psi})^\dagger 
	+ \epsilon \, \|B\|^2 \, e^{\Psi} (e^{\Psi})^\dagger \big) \\
	&=& \omega \, 
	\left( \begin{array}{cc} 1 & 0 \\
		0 & 1 \end{array} \right)  \, ,
\eez 
where
\bez
	\omega = \frac{1}{2 \mathrm{Re}(\gamma)} \big(
	\|A\|^2 \, e^{-\mathrm{Re}(\gamma^{-1} x + \gamma t)} + \epsilon \, \|B\|^2 \,  e^{\mathrm{Re}(\gamma^{-1} x + \gamma t)} \big) \, .
\eez
From 
	\bez
	\left( \begin{array}{cc} f'_1 & f'_2 \\
		-{f'_2}^\ast & {f'_1}^\ast \end{array} \right)
	= - \frac{1}{\omega} A^\dagger (e^{-\Psi})^\dagger e^\Psi B 
	= - \frac{1}{\omega} 
	\, A^\dagger \, 
	\left( \begin{array}{cc} e^{\mathrm{i} \, \vartheta} & 0 \\
		0 & e^{- \mathrm{i} \, \vartheta} \end{array} \right) \, B \, , 
\eez
where
\bez
	\vartheta = \mathrm{Im}(\gamma^{-1} x + \gamma t) \, ,
\eez
we can now read off 
\bez
	f_1' = - \frac{1}{\omega} \, \big( a_1^\ast b_1 \, e^{\mathrm{i} \vartheta} 
	+ a_2 b_2^\ast \, e^{-\mathrm{i} \vartheta} \big) \, , 
	\qquad
	f_2' = - \frac{1}{\omega} \, \big( a_1^\ast b_2 \, e^{\mathrm{i} \vartheta} 
	- a_2 b_1^\ast \, e^{-\mathrm{i} \vartheta} 
	\big) \, ,
\eez
and we obtain 
\bez
	a' = - \frac{1}{2} - \Big( \frac{\|A\|^2}{\|A\|^2 + \epsilon \, \|B\|^2 \, e^{2 \,  \mathrm{Re}(\gamma^{-1} x + \gamma t)} } \Big)_x \, .
\eez
Now $(f_1',f_2',a')$ constitutes a new solution of (\ref{vCCD}). 
Remark~\ref{rem:vCCD_superposition} can be used to ``superpose" 
two (or more) such solutions to obtain a 2- (or multiple) soliton solution of (\ref{vCCD}).
\hfill $\Box$
\end{example}

\subsubsection{The case of a plane wave seed}
A plane wave solution of (\ref{vCCD}) is given by 
\bez
f_\mu = A_\mu \, e^{\mathrm{i} \, (\alpha_\mu x - \beta_\mu t)} \, , \qquad
a = -\frac{1}{2} \alpha_\mu \beta_\mu \, , \qquad \mu=1,2 \, ,
\eez 
with complex constants $A_\mu$ and real constants $\alpha_\mu, \beta_\mu$.  
Introducing 
\bez
\tilde{\eta}_{11} = \eta_{11} \, , \quad \tilde{\eta}_{12} = \eta_{12} \, e^{-\mathrm{i} \, ( (\alpha_1+\alpha_2) \, x - (\beta_1+\beta_2) \, t) } \, , \quad \tilde{\eta}_{21} = \eta_{21} \, e^{-\mathrm{i} \, (\alpha_1 x -\beta_1t)} \, , \quad \tilde{\eta}_{22} = \eta_{22} \, e^{-\mathrm{i}\,(\alpha_2 x -\beta_2 t)} \, ,
\eez
the linear system, as given after Corollary~\ref{cor:vCCD_vDT} with $\Gamma_2=0$, is converted into 
\bez
\tilde{\eta}_x = \boldsymbol{X} \, \tilde{\eta}  \, , \qquad \tilde{\eta}_t = \boldsymbol{Y} \, \tilde{\eta} \, ,  
\eez
with $\tilde{\eta} = (\tilde{\eta}_{11},\tilde{\eta}_{12},\tilde{\eta}_{21},\tilde{\eta}_{22})^T$, and constant $4n \times 4n$ matrices 
\bez
\boldsymbol{X} &=& \left( \begin{array}{cccc} a \,  \Gamma_1^{-1} & 0 & -\epsilon \, \mathrm{i} \, \alpha_1 \, A_1^\ast \, \Gamma_1^{-1} & -\epsilon \, \mathrm{i} \, \alpha_2 \, A_2^\ast \, \Gamma_1^{-1} \\
	0 & a \, \Gamma_1^{-1} - \mathrm{i} \, (\alpha_1+\alpha_2) \, 1_n & -\epsilon \, \mathrm{i} \, \alpha_2 A_2 \Gamma_1^{-1} & \epsilon \, \mathrm{i} \, \alpha_1 A_1 \Gamma_1^{-1} \\
	\mathrm{i} \, \alpha_1  A_1 \Gamma_1^{-1} & \mathrm{i} \, \alpha_2 A_2^\ast \Gamma_1^{-1} & -a \, \Gamma_1^{-1} - \mathrm{i} \, \alpha_1 1_n & 0 \\
	\mathrm{i} \, \alpha_2  A_2 \Gamma_1^{-1} & -\mathrm{i} \, \alpha_1 A_1^\ast  \Gamma_1^{-1} & 0 & -a \, \Gamma_1^{-1} - \mathrm{i} \, \alpha_2 1_n
\end{array} \right) \, , \\
\boldsymbol{Y} &=& \left( \begin{array}{cccc} 
	-\frac{1}{2} \Gamma_1 & 0 & \epsilon \, A_1^\ast 1_n & \epsilon \, A_2^\ast 1_n \\
	0 & -\frac{1}{2} \Gamma_1 + \mathrm{i} \,  (\beta_1+\beta_2) 1_n & -\epsilon \, A_2 1_n & \epsilon \, A_1 1_n \\
	-A_1 1_n & A_2^\ast 1_n & \frac{1}{2} \Gamma_1 + \mathrm{i} \, \beta_1 1_n & 0 \\
	-A_2 1_n & -A_1^\ast  1_n & 0 & \frac{1}{2} \Gamma_1 + \mathrm{i} \, \beta_2 1_n
\end{array} \right) \, .
\eez
Since the last two matrices commute, the general solution of the linear system is given by
\bez
\tilde{\eta} = e^{\boldsymbol{X} x + \boldsymbol{Y} t} \tilde{\eta}_0 \, ,
\eez
with a constant $4n$-vector $\tilde{\eta}_0$. In order to work
out the exponential, we need the eigenvalues of $\boldsymbol{X}$. For $n=1$, the characteristic polynomial of $\boldsymbol{X}$ is of fourth  order. In the following example, we restrict the plane wave background, resulting in a case, where the characteristic polynomial factorizes (cf. \cite{SFZ22}) such that its zeros are easily obtained explicitly.

\begin{example}
Let $n=1$ and  	
$\alpha := \alpha_1 = \alpha_2$, $\beta := \beta_1 = \beta_2$, so that $f_1$ and $f_2$ only differ in their amplitudes. These  restrictions were also imposed in \cite{SFZ22}, which has been so far the only one dealing with a Darboux transformation for (\ref{vCCD}) with a plane wave seed.     
We write $\Gamma_1 = \gamma$.  The characteristic polynomial of $\boldsymbol{X}$ then takes the form
\bez
	\mathrm{det}(\boldsymbol{X}-\mathrm{i} \, \lambda \, 1_4) &=& \frac{1}{\gamma^4} \big( \gamma^2 \lambda^2 + 3 \gamma^2 \alpha \lambda + \alpha^2 \, (\epsilon \, |A_1|^2 + \epsilon \, |A_2|^2 + 2 \gamma^2) +a^2 -\mathrm{i} \, a \, \alpha \gamma \big) \\
	&& \times \big( \gamma^2 \lambda^2 + \gamma^2 \alpha \lambda + \epsilon \, \alpha^2 \, (|A_1|^2+|A_2|^2) + a^2 + \mathrm{i} \, a \, \alpha \gamma \big) \, .
\eez
The four eigenvalues of $\boldsymbol{X}$ are therefore 
\bez
	\lambda_{1,\pm} &=& -\frac{1}{2\gamma} \big( \gamma \alpha \pm \sqrt{\alpha^2\,(\gamma^2-4\epsilon\,(|A_1|^2+|A_2|^2))-4a \, (a+\mathrm{i}\,\alpha\gamma)} \, \big) \, , \\
	\lambda_{2,\pm} &=& -\frac{1}{2\gamma} \big( 3\gamma \alpha \pm \sqrt{\alpha^2\,(\gamma^2-4\epsilon\,(|A_1|^2+|A_2|^2))-4a\,(a-\mathrm{i}\,\alpha\gamma)} \, \big) \, .
\eez
Assuming $\lambda_{\mu,+} \neq \lambda_{\mu,-}$, corresponding eigenvectors of $\boldsymbol{X}$ are given by
\bez
	\mathbf{v}_{1,\pm} &=& ( 1,0,\frac{\alpha A_1}{\gamma\,(\alpha+\lambda_{1,\pm})-\mathrm{i}\,a},\frac{\alpha A_2}{\gamma\,(\alpha+\lambda_{1,\pm})-\mathrm{i}\,a})^T \, , \\
	\mathbf{v}_{2,\pm} &=& (0,1,\frac{\alpha A_2^\ast}{\gamma\,(\alpha+\lambda_{2,\pm})-\mathrm{i}\,a},-\frac{\alpha A_1^\ast}{\gamma\,(\alpha+\lambda_{2,\pm})-\mathrm{i}\,a})^T \, .
\eez
We obtain
\bez
	\tilde{\eta}_{11}&=&c_1\,e^{\theta_{1,-}}+c_2\,e^{\theta_{1,+}}\, ,\qquad \tilde{\eta}_{12}=c_3\,e^{\theta_{2,-}}+c_4\,e^{\theta_{2,+}}\, , \\
	\tilde{\eta}_{21}&=&\frac{c_1\alpha A_1\,e^{\theta_{1,-}}}{\gamma\,(\alpha+\lambda_{1,-})-\mathrm{i}\,a}+\frac{c_2\alpha A_1\,e^{\theta_{1,+}}}{\gamma\,(\alpha+\lambda_{1,+})-\mathrm{i}\,a}+\frac{c_3\alpha A_2^\ast\,e^{\theta_{2,-}}}{\gamma\,(\alpha+\lambda_{2,-})-\mathrm{i}\,a}+\frac{c_4\alpha A_2^\ast\,e^{\theta_{2,+}}}{\gamma\,(\alpha+\lambda_{2,+})-\mathrm{i}\,a}\, , \\
	\tilde{\eta}_{22}&=&\frac{c_1\alpha A_2\,e^{\theta_{1,-}}}{\gamma\,(\alpha+\lambda_{1,-})-\mathrm{i}\,a}+\frac{c_2\alpha A_2\,e^{\theta_{1,+}}}{\gamma\,(\alpha+\lambda_{1,+})-\mathrm{i}\,a}-\frac{c_3\alpha A_1^\ast\,e^{\theta_{2,-}}}{\gamma\,(\alpha+\lambda_{2,-})-\mathrm{i}\,a}-\frac{c_4\alpha A_1^\ast\,e^{\theta_{2,+}}}{\gamma\,(\alpha+\lambda_{2,+})-\mathrm{i}\,a}\, ,
\eez
with $c_1,c_2,c_3,c_4 \in \mathbb{C}$ and 
\bez
	\theta_{1,\pm} = \mathrm{i} \, \big( \lambda_{1,\pm}x+(\frac{1}{2}\mathrm{i} \, \gamma+\frac{\mathrm{i} \, \gamma \lambda_{1,\pm}-a}{\alpha})\,t \big) \, , \qquad
	\theta_{2,\pm} = \mathrm{i} \, \big( \lambda_{2,\pm}x-(\frac{3}{2}\mathrm{i} \, \gamma+\frac{\mathrm{i} \, \gamma\lambda_{2,\pm}+3a}{\alpha}) \, t \big) \, .
\eez
Assuming $\mathrm{Re}(\gamma) \neq 0$, we get
\bez
	\Omega = \Omega_1 \, \left( \begin{array}{cc}1 &0\\
		0 & 1 \end{array} \right) \, , \qquad
	\Omega_1 = \frac{1}{2\mathrm{Re}(\gamma)} \big( |\tilde\eta_{11}|^2+|\tilde{\eta}_{12}|^2+\epsilon\,(|\tilde{\eta}_{21}|^2+|\tilde{\eta}_{22}|^2) \big) \, .
\eez
From 
\bez
	\left( \begin{array}{cc} f'_1 & f'_2 \\
		-{f'_2}^\ast & {f'_1}^\ast \end{array} \right)
	=  \left( \begin{array}{cc} f_1 & f_2 \\
		-f_2^\ast & f_1^\ast \end{array} \right)
	-\frac{1}{\Omega_1}
	\left( \begin{array}{cc}
		e^{\mathrm{i}\,(\alpha x-\beta t)} & 0 \\ 0 & e^{-\mathrm{i}\,(\alpha x-\beta t)} \end{array} \right)  
	\left( \begin{array}{cc}	
		\tilde{\eta}_{11}^\ast\tilde{\eta}_{21}+\tilde{\eta}_{12}\tilde{\eta}_{22}^\ast & \tilde{\eta}_{11}^\ast\tilde{\eta}_{22}-\tilde{\eta}_{12}\tilde{\eta}_{21}^\ast \\
		\tilde{\eta}_{12}^\ast\tilde{\eta}_{21}-\tilde{\eta}_{11}\tilde{\eta}_{22}^\ast & \tilde{\eta}_{12}^\ast\tilde{\eta}_{22}+\tilde{\eta}_{11}\tilde{\eta}_{21}^\ast \end{array} \right) 
\eez
we read off 
\bez
	f_1' = f_1- \frac{1}{\Omega_1} \, \big( \tilde{\eta}_{11}^\ast\tilde{\eta}_{21}+\tilde{\eta}_{12}\tilde{\eta}_{22}^\ast \big)\,e^{\mathrm{i}\,(\alpha x-\beta t)} \, , 
	\qquad
	f_2' = f_2- \frac{1}{\Omega_1} \, \big( \tilde{\eta}_{11}^\ast\tilde{\eta}_{22}-\tilde{\eta}_{12}\tilde{\eta}_{21}^\ast
	\big) \,e^{\mathrm{i}\,(\alpha x-\beta t)} ,
\eez
and we obtain 
\bez
	a' = - \frac{1}{2} \alpha \beta - \frac{1}{\Omega_1} \Big( \big|c_1 e^{\theta_{1,-}}+c_2 e^{\theta_{1,+}} \big|^2 + \big|c_3 e^{\theta_{2,-}}+c_4 e^{\theta_{2,+}} \big|^2 \Big)_x \, .
\eez
According to Corollary~\ref{cor:vCCD_vDT}, $(f_1',f_2',a')$ constitutes a new solution of (\ref{vCCD}). 
\hfill $\Box$ 
\end{example}

\begin{example}
Let $n=1$ and $\alpha_1 \neq \alpha_2$. Again, we write $\Gamma_1=\gamma$. The characteristic polynomial of $\boldsymbol{X}$ reads
\bez
	\mathrm{det}(\boldsymbol{X}-\mathrm{i}\lambda 1_4) &=& \frac{1}{\gamma^4}\Big(\gamma^4\lambda^4+2\gamma^4(\alpha_1+\alpha_2)\lambda^3+\big(2\epsilon\gamma^2(\alpha_1^2|A_1|^2+\alpha_2^2|A_2|^2)+\gamma^4(\alpha_1^2+3\alpha_1\alpha_2+\alpha_2^2) \notag \\
	&& +2a^2\gamma^2\big)\,\lambda^2+\gamma^2\big(2\epsilon\,(\alpha_1+\alpha_2)(\alpha_1^2|A_1|^2+\alpha_2^2|A_2|^2)+\alpha_1\alpha_2\gamma^2(\alpha_1+\alpha_2)\notag\\
	&& +2\mathrm{i}a\alpha_1\alpha_2\gamma+2a^2(\alpha_1+\alpha_2)\big)\,\lambda+(\alpha_1^2|A_1|^2+\alpha_2^2|A_2|^2)^2\notag\\
	&& +\epsilon\,\big(\alpha_1\alpha_2\gamma^2(\alpha_1+\alpha_2)\,(\alpha_1|A_1|^2+\alpha_2|A_2|^2)+2a^2(\alpha_1^2|A_1|^2+\alpha_2^2|A_2|^2)\big)\notag\\
	&& +a^2\gamma^2(\alpha_1^2+\alpha_1\alpha_2+\alpha_2^2)+\mathrm{i}a\alpha_1\alpha_2\gamma^3(\alpha_1+\alpha_2)+a^4\Big) \, , 
\eez
which has four roots $\lambda_1,\ldots,\lambda_4$. If these are mutually different, the  solution of the linear system is given by
\bez
	\tilde{\eta}_{11} &=& \sum_{\mu=1}^4c_\mu e^{\theta_\mu}\, , \quad 
	\tilde{\eta}_{12} = \sum_{\mu=1}^4C_{1\mu}c_\mu e^{\theta_\mu} \, , \quad \tilde{\eta}_{21} = \sum_{\mu=1}^4C_{2\mu}c_\mu e^{\theta_\mu} \, , \quad 
	\tilde{\eta}_{22} = \sum_{\mu=1}^4 C_{3\mu}c_\mu e^{\theta_\mu} \, ,
\eez
where $c_\mu$, $\mu=1,\ldots,4$, are complex constants,
\bez
	C_{1\mu} &=& -\frac{\alpha_1A_1}{\alpha_2A_2^\ast} \, \frac{\gamma^2\lambda_\mu\,(\lambda_{\mu}+\alpha_1)+\epsilon\,(\alpha_1^2|A_1|^2+\alpha_2^2|A_2|^2)+a^2+\mathrm{i}\,a\,\alpha_1\gamma}{\gamma^2(\lambda_\mu+\alpha_1)\,(\lambda_\mu+\alpha_1+\alpha_2)-\mathrm{i}\,a\,\alpha_2\gamma+\epsilon\,(\alpha_1^2|A_1|^2+\alpha_2^2|A_2|^2)+a^2} \, , \\
	C_{2\mu} &=& \frac{\gamma\alpha_1 A_1 \, (\alpha_1+\alpha_2)}{\gamma^2(\lambda_\mu+\alpha_1)\,(\lambda_\mu+\alpha_1+\alpha_2)
		-\mathrm{i} \, a\,\alpha_2\gamma+\epsilon\,(\alpha_1^2|A_1|^2+\alpha_2^2|A_2|^2)+a^2} \, , \\
	C_{3\mu} &=& \frac{\gamma\alpha_2 A_2\,(\alpha_1+\alpha_2)}{\gamma^2(\lambda_\mu+\alpha_2)\,(\lambda_\mu+\alpha_1+\alpha_2)
		-\mathrm{i}\,a\,\alpha_1\gamma+\epsilon\,(\alpha_1^2|A_1|^2+\alpha_2^2|A_2|^2)+a^2} \, ,
\eez
and 
\bez
	\theta_\mu = \mathrm{i} \, \big( \lambda_\mu x + \mathrm{i} \, (\frac{1}{2}\gamma -\epsilon \, (A_1^\ast C_{2\mu}+A_2^\ast C_{3\mu}))\,t \big) \, .
\eez
Assuming $\mathrm{Re}(\gamma) \neq 0$, we get
\bez
	\Omega = \omega \, \left( \begin{array}{cc}1 &0\\
		0 & 1 \end{array} \right) \, , \qquad
	\omega = \frac{1}{2\mathrm{Re}(\gamma)} \big( |\tilde\eta_{11}|^2+|\tilde{\eta}_{12}|^2+\epsilon\,(|\tilde{\eta}_{21}|^2+|\tilde{\eta}_{22}|^2) \big) \, .
\eez
From 
\bez
	\left( \begin{array}{cc} f'_1 & f'_2 \\
		-{f'_2}^\ast & {f'_1}^\ast \end{array} \right)
	=  \left( \begin{array}{cc} f_1 & f_2 \\
		-f_2^\ast & f_1^\ast \end{array} \right)
	-\frac{1}{\omega}L\, \left( \begin{array}{cc} \tilde{\eta}_{11}^\ast\tilde{\eta}_{21}+\tilde{\eta}_{12}\tilde{\eta}_{22}^\ast & \tilde{\eta}_{11}^\ast\tilde{\eta}_{22}-\tilde{\eta}_{12}\tilde{\eta}_{21}^\ast\\
		\tilde{\eta}_{12}^\ast\tilde{\eta}_{21}-\tilde{\eta}_{11}\tilde{\eta}_{22}^\ast & \tilde{\eta}_{12}^\ast\tilde{\eta}_{22}+\tilde{\eta}_{11}\tilde{\eta}_{21}^\ast \end{array} \right)\,R \, ,
\eez
where $L=\mathrm{diag}(e^{\mathrm{i}\,(\alpha_1x-\beta_1t)},e^{-\mathrm{i}\,(\alpha_2x-\beta_2t)})$ and $R=\mathrm{diag}(1,e^{-\mathrm{i}\,((\alpha_1-\alpha_2)\,x-(\beta_1-\beta_2)\,t)})$, we read off
\bez
	f_1' = f_1- \frac{1}{\omega} \, \big( \tilde{\eta}_{11}^\ast\tilde{\eta}_{21}+\tilde{\eta}_{12}\tilde{\eta}_{22}^\ast \big)\,e^{\mathrm{i}\,(\alpha_1 x-\beta_1 t)} \, , 
	\qquad
	f_2' = f_2- \frac{1}{\omega} \, \big( \tilde{\eta}_{11}^\ast\tilde{\eta}_{22}-\tilde{\eta}_{12}\tilde{\eta}_{21}^\ast
	\big) \,e^{\mathrm{i}\,(\alpha_2 x-\beta_2 t)} ,
\eez
and we obtain 
\bez
	a' = a - \frac{1}{\omega} \Big( \big|\sum_{\mu=1}^4c_{\mu} e^{\theta_\mu} \big|^2 + \big|\sum_{\mu=1}^4C_{1\mu}c_{\mu}e^{\theta_{\mu}} \big|^2 \Big)_x \, .
\eez
By Corollary~\ref{cor:vCCD_vDT}, $(f_1',f_2',a')$ solves (\ref{vCCD}). 
\hfill $\Box$ 
\end{example}

According to Remark~\ref{rem:vCCD_superposition}, we can superpose two (and more) solutions of the kind obtained in the preceding examples. A more comprehensive elaboration of solutions of (\ref{vCCD}), obtained via Corollary~\ref{cor:vCCD_vDT} 
with the general plane wave background is beyond the scope of this work. 
But the stage for it is set in this section.

\subsection{2-component vector version of the Konno-Oono system}
In this case we choose $f$ of the form
\bez
f = f_1 \, \left( \begin{array}{cc} 1 & 0 \\
	0 & 1 \end{array} \right) + f_2 \, \left( \begin{array}{cc} 0 & 1 \\
	-1 & 0 \end{array} \right) \, ,  
\eez
with either real or complex functions $f_1,f_2$.
The set of such matrices forms a commutative associative algebra, which inherits the anti-involution $^T$. With real functions, this is a familiar matrix representation of 
the algebra of complex functions. With complex functions,   it represents bicomplex number valued functions. We set 
$u = \epsilon \, f^T$ and note that 
$f f^T = (f_1^2 + f_2^2) \, 1_2$. Now Corollary~\ref{cor:ncAKNS(-1)_red}
leads to a vectorial Darboux transformation for 
the 2-component vector version of (\ref{KO}), 
\be
f_{\mu,xt} + 2 a \, f_\mu = 0
\qquad \mu=1,2 \, , \qquad  
a_t = \epsilon \, (f_1^2+f_2^2)_x \, . \label{vKO}
\ee
It is simply obtained from Corollary~\ref{cor:vCCD_vDT} by replacing 
$^\dagger$ by $^T$, dropping all appearances of a complex 
conjugation. (\ref{vKO}) appeared in \cite{Konno+Kaku00} (see (14) therein) and was shown to be equivalent to a special case of equations derived from the local induction hierarchy.

\begin{remark}
Choosing $\mathcal{A}$ as the algebra of quaternion- or biquaternion-valued functions on $\mathbb{R}^2$, with the 
usual quaternionic conjugation, one obtains a vectorial 
Darboux transformation for the four-component version of 
(\ref{vKO}). 
\hfill $\Box$
\end{remark}

\begin{remark}
Let $\mathcal{A}$ be the real Clifford algebra with generators $\boldsymbol{e}_i$, $i=1,\ldots,m$, and relations 
$\boldsymbol{e}_i \boldsymbol{e}_j + \boldsymbol{e}_j \boldsymbol{e}_i = 2 \eta_{ij} \, \boldsymbol{1}$, where 
$\eta = (\eta_{ij})$ is an invertible symmetric real matrix\footnote{Without restriction of generality, we may assume that $\eta$ is diagonal with diagonal entries $\pm 1$.}
and $\boldsymbol{1}$ is the identity element. Then
\bez
	f = \sum_{i=1}^m f_i \, \boldsymbol{e}_i \, ,
\eez
has the property $f^2 = \langle f , f \rangle \, \boldsymbol{1}$ with $\langle f , f \rangle = \sum_{i,j=1}^m \eta_{ij} f_i f_j$. Now (\ref{ncAKNS(-1)}), with the reduction condition $u = \epsilon \, f$, implies
\bez
	f_{i,xt} + (a+\tilde{a}) \, f_i = 0
	\qquad i=1,\ldots,m \, , \qquad  
	a_t = \tilde{a}_t = \epsilon \, \langle f , f \rangle_x \, ,
\eez
which generalizes (\ref{vKO}) to an $m$-component vector version of (\ref{KO}). 
Using the transposition anti-involution of a real Clifford 
algebra, which leaves the generators invariant, we can achieve a corresponding reduction of the vectorial binary 
Darboux transformation in Theorem~\ref{thm:ncAKNS(-1)}. However, here it remains to arrange that the resulting $f' \in \mathcal{A}$ is a linear combination of the generators only. In this respect, the choice for $\mathcal{A}$ as the algebra of (split-) quaternions or  biquaternions is distinguished.
\hfill $\Box$
\end{remark}

\subsection{Miura equation and ncKN(-1)}
\label{subsec:relations}
In bidifferential calculus, the Miura equation 
\be
\d \phi = (\bd g) \, g^{-1}   \label{Miura}
\ee
has besides (\ref{bidiff_phi_eq}) also   
\be
\d ( (\bd g) \, g^{-1}) = 0    \label{bidiff_g_eq}
\ee
as integrability condition. 
We choose again the bidifferential calculus underlying the previous sections 
(also see \cite{MH23}). Recalling results from \cite{DKMH11acta,MH+Ye26}, the Miura equation becomes the ``Miura system"
\be
\phi_x = \frac{1}{2} \, [J,g] \, g^{-1} \, , \qquad g_t g^{-1} = \frac{1}{2} \, [J,\phi] 
\, ,   \label{Miura_sys}
\ee
and (\ref{bidiff_g_eq}) takes the form
\be
(g_t g^{-1})_x = \frac{1}{4} [g J g^{-1},J] \, .  \label{g_eq}
\ee
In the case $\mathcal{A} = C^\infty(\mathbb{R}^2)$, (\ref{g_eq}) has been 
considered in \cite{MH+Ye25FL}. This equation in particular admits a reduction to the sine-Gordon equation, also see \cite{DMH10AKNS} for a noncommutative generalization. We will take a closer look at it, without reference to the Miura transformation, in  Section~\ref{subsec:g_eq=ncKN(-1)}. 

Now we choose $\phi$ and $g$ as $2 \times 2$ matrices over a unital associative algebra $\mathcal{A}$, and $J = 2 \mathcal{P}$, with the projection $\mathcal{P}$ (or,  
equivalently,   $J=\mathrm{diag}(\boldsymbol{1},-\boldsymbol{1})$). 
Decomposing $\phi$ as in (\ref{phi_decomp}) and $g$ accordingly,
\bez
g = \left( \begin{array}{cc} g_{11} & g_{12} \\
	g_{21} & g_{22} \end{array} \right) \, , 
\eez
assuming invertibility of $g_{22}$ and also of its Schur complement\footnote{In 
the setting of a general associative algebra, this should rather be called a 
quasideterminant \cite{GGRW05}.},
\be
 S = g_{11} - g_{12} \, g_{22}^{-1} g_{21}  \, ,
     \label{Schur_compl_of_g22}
\ee
we have
\bez
g^{-1} = \left( \begin{array}{cc} S^{-1} & - S^{-1} g_{12} \, g_{22}^{-1} \\
	- g_{22}^{-1} g_{21} S^{-1} & g_{22}^{-1} \big( \boldsymbol{1} 
	+ g_{21} S^{-1} g_{12} \, g_{22}^{-1} \big) 
\end{array} \right) \, ,       
\eez
and the Miura system (\ref{Miura_sys}) takes the form
\be
&&  \left( \begin{array}{cc} g_{11} & g_{12} \\
	g_{21} & g_{22} \end{array} \right)_t 
= \left( \begin{array}{cc} f \, g_{21} & f \, g_{22} \\
	- u \, g_{11} & - u \, g_{12} \end{array} \right)\, , \label{Miura_sys1}   \\
&& \left( \begin{array}{cc} p & f \\
	u & -\tilde{p} \end{array} \right)_x 
= \left( \begin{array}{cc} - g_{12} \, g_{22}^{-1} \, g_{21} S^{-1} & 
	g_{12} \, g_{22}^{-1} \big( \boldsymbol{1} + g_{21} S^{-1} g_{12} \, g_{22}^{-1} \big)  \\
	- g_{21} S^{-1} & g_{21} S^{-1} g_{12} \,  g_{22}^{-1} \end{array} \right)  \, .	 
\label{Miura_sys2} 	
\ee

\begin{proposition}
\label{prop:Miura}
Introducing
\be
	\tilde{v} = g_{12} \, g_{22}^{-1} \, , 
    \label{tildev}
\ee
the Miura system (\ref{Miura_sys2}) implies
\be
	&& u_{xt} = u - u \tilde{v} u_x - u_x \tilde{v} \, u \, , \quad
	\tilde{v}_{xt} = \tilde{v} + \tilde{v} u \tilde{v}_x + \tilde{v}_x u \, \tilde{v} \, , \quad
	f_{xt} = f - f \, u_x \tilde{v} - \tilde{v} u_x f \, , \nonumber \\
	&& p_x = \tilde{v} u_x \, , \quad  \tilde{p}_x = u_x  \tilde{v} \, , \quad
	p_{xt} = (f u)_x \, , \quad \tilde{p}_{xt} = (u f)_x  \, .
	\label{FL_from_Miura}
\ee
Furthermore, the following relations hold,
\be
	f = \tilde{v}_t - \tilde{v} u \tilde{v} \, , \qquad
	f_x = \tilde{v} - \tilde{v} u_x \tilde{v} \, , \qquad
	u_x = - g_{21} S^{-1} \, .    \label{Miura_rels}
\ee
\end{proposition}
\begin{proof}
This is easily verified. For the first two equations, also see Proposition~2.3 in \cite{MH+Ye26} (where $v = \mathrm{i} \, \tilde{v}$ is used instead of $\tilde{v}$). We note that $S_t = \tilde{v} u S$. 	
\end{proof}

The first two equations in (\ref{FL_from_Miura}) constitute a noncommutative version of the first flow of the negative Kaup-Newell hierarchy, abbreviated as ncKN(-1) in the following. Also see \cite{MH+Ye26} and references cited there. Using the last four equations in (\ref{FL_from_Miura}), the first and the third reproduce the noncommutative version (\ref{ncAKNS(-1)}) of the generalized coupled (integrable) dispersionless equations.\footnote{The latter is a consequence of the general fact that (\ref{bidiff_phi_eq}) follows from (\ref{Miura}).} 

We recall a result in \cite{MH+Ye26} (Lemma~2.4 therein).

\begin{lemma}
\label{lem:cmFL_sol}	
Let $(u,\tilde{v})$ be a solution of the ncKN(-1) system (given by the first two equations in (\ref{FL_from_Miura})). Then 
\bez
	&&  g_{11} = (\boldsymbol{1} - \tilde{v} \, u_x) \, S  \, ,
	\qquad  g_{22t} = - u \, \tilde{v} \, g_{22}  \, ,  \qquad
	g_{12} =  \tilde{v} \, g_{22}  \, , \qquad
	g_{21} = - u_x S \, ,  \\
	&&  f =  \tilde{v}_t - \tilde{v} \, u \, \tilde{v}  \, , \qquad
	p =  \int \tilde{v} \, u_x \, dx \, , \qquad
	\tilde{p} = \int u_x \tilde{v} \, dx  \, ,
\eez
where $S$ is now determined as an invertible solution of 
$S_t = \tilde{v} \, u \, S$, determines a solution of the Miura system, (\ref{Miura_sys1}) and  (\ref{Miura_sys2}). 
\hfill $\Box$
\end{lemma}

The following expresses a concrete example of what is commonly known as a Miura transformation, analogous to the familiar original relation between the modified KdV and KdV equations. In the scalar case, this has been 
noted in \cite{Ye+Zhang23,MH+Ye25FL}.

\begin{proposition}
Any solution $(u,\tilde{v})$ of the ncKN(-1) system determines via 
$$ (u,\tilde{v}) \mapsto (u,f)  
   \quad \mbox{where} \quad 
	f = \tilde{v}_t - \tilde{v} \, u \, \tilde{v} 
$$ 
a solution of the ncAKNS(-1) system (\ref{ncAKNS(-1)}).
\end{proposition}
\begin{proof}
This follows directly from Lemma~\ref{lem:cmFL_sol}.
\end{proof}

Since the Miura equation (\ref{Miura}) admits a binary Darboux transformation (cf. \cite{MH+Ye26}), it follows that there is a vectorial binary Darboux transformation for the ncKN(-1) system, 
which simultaneously generates solutions of the noncommutative version (\ref{ncAKNS(-1)}) of the generalized coupled (integrable) dispersionless equations. In fact, 
Theorem~3.1 in \cite{MH+Ye26}, evaluated with the bidifferential calculus underlying the present work (see Section~2 of \cite{MH+Ye26}), leads to the following result, generalizing Theorem~3.2 in \cite{MH+Ye26}.\footnote{Again, this can be further generalized as mentioned in footnote~\ref{foot_ncgCD}. }

\begin{theorem}
\label{thm:general_bDT}
Let $\Delta$ and $\Gamma$ be invertible $n \times n$ matrices with constant entries in $\mathcal{A}$. Let $(u,\tilde{v})$ be a solution of the ncKN(-1) system on an open set $\mathcal{U} \subset \mathbb{R}^2$, so that $u$ together  with $f,p,\tilde{p},g_{11},g_{12},g_{21},g_{22}$, determined by Lemma~\ref{lem:cmFL_sol}, solve the Miura system (\ref{Miura_sys}). 
Furthermore, let $\theta_1,\theta_2$  be $n$-component row vectors over 
$\mathcal{A}$, solving the linear system
\bez
	&&   \theta_{1x} \, \Delta + (\tilde{v} u_x - \frac{1}{2} \boldsymbol{1}) \, \theta_1 + (\tilde{v} - \tilde{v} u_x \tilde{v}) \, \theta_2 = 0 \, , \qquad
	\theta_{2x} \, \Delta - ( u_x \tilde{v} - \frac{1}{2} \boldsymbol{1}) \, \theta_2 + u_x \, \theta_1 = 0 \, , \nonumber \\
	&&  \theta_{1t} - \frac{1}{2} \theta_1 \Delta - (\tilde{v}_t - \tilde{v} \, u \, \tilde{v}) \, \theta_2 = 0 \, , \qquad
	\theta_{2t} + \frac{1}{2} \theta_2 \Delta + u \, \theta_1 = 0 \, , 
\eez
and $\eta_1, \eta_2$ $n$-component column vectors over 
$\mathcal{A}$, solving the adjoint linear system
\bez
	&&  \Gamma \, \eta_{1x} - \eta_1 \, ( \tilde{v} u_x - \frac{1}{2} \boldsymbol{1} ) - \eta_2 \, u_x = 0 \, , \qquad 
	\Gamma \, \eta_{2x} + \eta_2 \, ( u_x \tilde{v} - \frac{1}{2} \boldsymbol{1} ) - \eta_1 (\tilde{v} - \tilde{v} u_x \tilde{v}) = 0 \, ,   \nonumber \\
	&& \eta_{1t} + \frac{1}{2} \Gamma \, \eta_1 - \eta_2 \, u = 0 \, , \qquad
	\eta_{2t} - \frac{1}{2} \Gamma \, \eta_2 + \eta_1 (\tilde{v}_t - \tilde{v} \, u \, \tilde{v}) = 0 \, .
\eez
Moreover, let $\Omega$ be an $n \times n$ matrix solution of the Sylvester equation 
\bez
	\Gamma \, \Omega - \Omega \, \Delta = \eta_1 \, \theta_1 + \eta_2 \, \theta_2  \, , 
\eez
and the linear differential equations
\bez
	\Omega_x \Delta = - \eta_{1x} \, \theta_1 - \eta_{2x} \, \theta_2 \, , \qquad   
	\Omega_t = - \frac{1}{2} (\eta_1 \theta_1 - \eta_2 \theta_2) \, . 
\eez
Then, in any open subset of $\mathcal{U}$ where $\Omega$ is invertible,
\bez
	&&  f' = f - \theta_1 \, \Omega^{-1} \eta_2 \, , \\
	&&  u' = u - \theta_2 \, \Omega^{-1} \eta_1 \, , \\
	&&  p' = p - \theta_1 \, \Omega^{-1} \eta_1 + c_1 \, , \\
	&&  \tilde{p}' = \tilde{p} + \theta_2 \, \Omega^{-1} \eta_2 + c_2 \, , \\
	&&  g_{11}' = g_{11} - \theta_1 \, \Omega^{-1} \Gamma^{-1} \eta_1 \, g_{11}
	- \theta_1 \, \Omega^{-1} \Gamma^{-1} \eta_2 \, g_{21} \, , \\
	&&  g_{12}' = g_{12} - \theta_1 \, \Omega^{-1} \Gamma^{-1} \eta_1 \, g_{12}
	- \theta_1 \, \Omega^{-1} \Gamma^{-1} \eta_2 \, g_{22} \, , \\     
	&&  g_{21}' = g_{21} - \theta_2 \, \Omega^{-1} \Gamma^{-1} \eta_1 \, g_{11}
	- \theta_2 \, \Omega^{-1} \Gamma^{-1} \eta_2 \, g_{21} \, , \\
	&& g_{22}' = g_{22} - \theta_2 \, \Omega^{-1} \Gamma^{-1} \eta_1 \, g_{12}
	- \theta_2 \, \Omega^{-1} \Gamma^{-1} \eta_2 \, g_{22} \, , 
\eez
with constants $c_1,c_2 \in \mathcal{A}$, also 
solve the Miura system (\ref{Miura_sys}).
\hfill $\Box$
\end{theorem} 

We note that, by use of Proposition~\ref{prop:Miura}, Theorem~\ref{thm:ncAKNS(-1)} 
can be recovered from Theorem~\ref{thm:general_bDT}.

\subsubsection{Equation (\ref{g_eq}) with the standard choice of $J$ is equivalent to ncKN(-1)} 
\label{subsec:g_eq=ncKN(-1)}
Decomposition of (\ref{g_eq}) with $J = \mathrm{diag}(\boldsymbol{1},-\boldsymbol{1})$, or equivalently
$J = 2 \mathcal{P}$, yields
\be
&& ( g_{11t} - \tilde{v}_t \, g_{21} - \tilde{v} \, w \, g_{21} ) \, S^{-1} = C_1  \, , \nonumber \\
&& ( g_{21t} - w \, g_{21} ) \, S^{-1} \, \tilde{v}  - w = C_2 \, , \nonumber \\
&& \big( ( g_{21t} - w \, g_{21} ) S^{-1} \big)_x = g_{21} \, S^{-1} \, ,  \nonumber \\
&& \big( \tilde{v}_t + \tilde{v} \, w - C_1 \, \tilde{v} \big)_x
= \frac{1}{2} \big( \boldsymbol{1} + g_{11} S^{-1}  + \tilde{v} \, g_{21} S^{-1} \big) \, \tilde{v} \, , \label{KN(-1)}
\ee
where $C_i$, $i=1,2$, are arbitrary elements of $\mathcal{A}$, depending on $t$ only, 
$S$ and $\tilde{v}$ are defined in (\ref{Schur_compl_of_g22}), respectively (\ref{tildev}), and we introduced
\bez
   w = g_{22t} \, g_{22}^{-1} \, .
\eez
Introducing moreover new dependent 
variables $r,s,u$ via\footnote{We note that the equation defining $u$ coincides with the last relation in (\ref{Miura_rels}). The Miura system thus identifies $u$ with the corresponding component of $\phi$.} 
\bez
r = g_{11} S^{-1} \, , \qquad  s = S_t S^{-1} \, , \qquad u_x = - g_{21} S^{-1} \, ,
\eez
the above system becomes
\bez
&& r_t + r \, s + ( \tilde{v}_t + \tilde{v} \, w ) \, u_x = C_1 \, , \\
&& w = ( C_3 - u ) \, \tilde{v} - C_2 \, , \\  
&& u_{xt} + u_x \, s - w \, u_x = u - C_3 \, , \\
&& \big( \tilde{v}_t + \tilde{v} \, w - C_1 \, \tilde{v} \big)_x
= \frac{1}{2} \big( \boldsymbol{1} + r - \tilde{v} \, u_x \big) \, \tilde{v}  \, ,   
\eez 
where also $C_3 \in \mathcal{A}$ only depends on $t$. Obviously, by a redefinition of $u$ (respectively, an obvious symmetry of the above system), $C_3$ can be absorbed.
Using the second equation to eliminate $w$, and also $r$ by noting that the definition of $S$ and its invertibility implies
\bez
r = \boldsymbol{1} - \tilde{v} \, u_x \, , 
\eez
we obtain
\bez
&& -\tilde{v} \, u_{xt} + (\boldsymbol{1} - \tilde{v} \, u_x ) \, s -  \tilde{v} \, \big( u \, \tilde{v} + C_2 \big) \, u_x = C_1 \, , \\ 
&& u_{xt} + u_x \, s + \big( u \, \tilde{v} + C_2 \big) \, u_x = u \, , \\
&& \big( \tilde{v}_t - \tilde{v} \, \big( u \, \tilde{v} + C_2 \big) - C_1 \, \tilde{v} \big)_x
= ( \boldsymbol{1} - \tilde{v} \, u_x ) \, \tilde{v}  \, .  
\eez 
Using the second equation, solved for $u_{xt}$, in the first, turns the latter into 
\bez
s = C_1 + \tilde{v} \, u  \, .
\eez
Elimination of $s$ in the remaining equations, leads to a system for 
the two variables $\tilde{v}$ and $u$,
\be
&& u_{xt} - u + u_x \, C_1 + C_2 \, u_x + u_x \, \tilde{v} \, u 
+ u \, \tilde{v} \, u_x = 0 \, , \nonumber \\
&& \tilde{v}_{xt} - \tilde{v} - C_1 \, \tilde{v}_x - \tilde{v}_x \, C_2 
- \tilde{v}_x \, u \, \tilde{v} - \tilde{v} \, u \, \tilde{v}_x 
= 0 \, .  
\label{dual_ncAKNS(-1)}
\ee
If $\mathcal{A}$ is a complex matrix algebra, then the ``constants of integration" $C_1$ and $C_2$ are eliminated via $u \mapsto 
e^{-C_2 t} u \, e^{-C_1 t}$ and $\tilde{v} \mapsto e^{C_1 t} \tilde{v} \, e^{C_2 t}$, and the system becomes the noncommutative generalization ncKN(-1) of the first flow of the negative Kaup-Newell hierarchy. It admits a vectorial binary Darboux transformation according to Theorem~3.2 in \cite{MH+Ye26}, respectively our Theorem~\ref{thm:general_bDT}.

\begin{remark}
Replacing $\tilde{v}$ by $-\mathrm{i} \, v$ in (\ref{dual_ncAKNS(-1)}),
and imposing the reduction condition $v = \epsilon \, u^\ddagger$, 
with $\epsilon \in \{\pm 1\}$ and any 
involution or anti-involution $^\ddagger$ that reduces to complex conjugation on scalars, the system (\ref{dual_ncAKNS(-1)}) (now with $C_1=C_2=0$), becomes the single equation
\bez
	u_{xt} - u - \mathrm{i} \, \epsilon \, \big( u_x \, u^\ddagger \, u + u \, u^\ddagger \, u_x \big) = 0 \, . 
\eez
This is a noncommutative version of the Fokas-Lenells equation,  
see \cite{MH+Ye26} and references cited there. 
\hfill $\Box$
\end{remark}

\section{Extension to hierarchies}
\label{sec:AKNS_hier}
Let $\mathcal{A}_0$ be a unital associative algebra, where the elements depend on 
independent variables $\boldsymbol{t} = (t_1,t_2,\ldots)$ and $\boldsymbol{\bar{t}} = (\bar{t}_1,\bar{t}_2,\ldots)$. Let $\mathbb{E}_\nu$, with a parameter $\nu$, be the Miwa shift operator defined by (see, e.g., \cite{DMH06func,DMH10AKNS,Veks12})
\bez
 && \mathbb{E}_\nu F =: F_{[\nu]} \mathbb{E}_\nu \, , \qquad
    \mathbb{E}_\nu^{-1} F =: F_{-[\nu]} \mathbb{E}_\nu^{-1} \, , \\
 && F_{\pm [\nu]}(t_1,t_2,t_3,\ldots,\boldsymbol{\bar{t}}) 
    := F(t_1 \pm \nu, t_2 \pm \nu^2/2, t_3 \pm \nu^3/3,\ldots,\boldsymbol{\bar{t}}) \, ,
\eez
and correspondingly $\mathbb{E}_{\bar{\mu}}$ the Miwa shift operator with shifts in $\boldsymbol{\bar{t}}$ instead of $\boldsymbol{t}$. 
Let $\mathcal{A} = \mathcal{A}_0[\mathbb{E}_\nu,\mathbb{E}_{\bar{\mu}}]$. 
On $m \times m$ matrices over $\mathcal{A}$, we set (cf. \cite{DMH10AKNS})
\be
   \d F = \frac{1}{2} [J \mathbb{E}_\nu , F] \, \xi + \mu^{-1} [\mathbb{E}_{\bar{\mu}} , F] \, \bar{\xi}  \, , \qquad
   \bd F = \nu^{-1} [ \mathbb{E}_\nu , F] \, \xi + \frac{1}{2} [J \mathbb{E}_{\bar{\mu}} , F] \, \bar{\xi} \, , 
   \label{bidiff_mixed_hier}
\ee
where $\xi, \bar{\xi}$ is a basis of $\bigwedge^1(\mathbb{C}^2)$ and $J$ a constant $m \times m$ matrix over $\mathcal{A}_0$, so that $\mathbb{E}_\nu J = J \mathbb{E}_\nu$
and $\mathbb{E}_{\bar{\mu}} J = J \mathbb{E}_{\bar{\mu}}$. 
$\d$ and $\bd$ extend to graded derivations of degree one 
on $\mathrm{Mat}(m,m,\mathcal{A}) \otimes \bigwedge(\mathbb{C}^2)$. They satisfy the conditions for a bidifferential calculus.\footnote{If 
$\d F = [\mathbb{A}_1 , F] \, \xi_1 + [ \mathbb{A}_2 , F] \, \xi_2$ 
and $\bd F = [\mathbb{B}_1 , F] \, \xi_1 + [ \mathbb{B}_2 , F] \, \xi_2$, with operators $\mathbb{A}_i, \mathbb{B}_i$, then we have $\d^2 = 0$ 
($\bd^2 =0$) if and only if $[\mathbb{A}_1,\mathbb{A}_2]=0$ ($[\mathbb{B}_1,\mathbb{B}_2]=0$), and $\d \bd = - \bd \d$ holds 
if and only if $[\mathbb{A}_1,\mathbb{B}_2] = [\mathbb{A}_2,\mathbb{B}_1]$ (also see \cite{DMH00a}). If $F$ has values in an associative 
algebra $\mathcal{A}_0$, then the coefficients of $\d F$ and $\bd F$ with respect to $\xi_1$ and $\xi_2$ have values in $\mathcal{A}_0[\mathbb{A}_1,\mathbb{A}_2,\mathbb{B}_1,\mathbb{B}_2]$. But if, for example, $[\mathbb{A}_1,\mathcal{A}_0] \subset \mathcal{A}_0$, a corresponding  extension of $\mathcal{A}_0$ by $\mathbb{A}_1$ is not necessary. The main task is to find choices of the operators such that (\ref{bidiff_phi_eq}) or (\ref{bidiff_g_eq}) becomes equivalent to an equation that does not involve operators explicitly.}	
We shall assume that $J$ is not in the center 
of $\mathrm{Mat}(m,m,\mathcal{A}_0)$.
With the bidifferential calculus defined above and 
$\phi \in \mathrm{Mat}(m,m,\mathcal{A}_0)$, (\ref{bidiff_phi_eq}) is equivalent to\footnote{This equation is invariant under $\Phi \mapsto \Phi + \tilde{J}$, with any constant $m \times m$ matrix $\tilde{J}$ that commutes with $J$. }
\be
\lefteqn{ \mu^{-1} (\Phi - \Phi_{-[\bar{\mu}]})_{-[\nu]} \,  
	\Big( \nu^{-1} \boldsymbol{1}_m - \frac{1}{2} ( J \Phi - \Phi_{-[\nu]} J) \Big) } \hspace{2.cm} && \nonumber \\
&=& \Big( \nu^{-1} \boldsymbol{1}_m - \frac{1}{2} (J \Phi - \Phi_{-[\nu]} J) \Big)_{-[\bar{\mu}]} \, 
 \mu^{-1} (\Phi - \Phi_{-[\bar{\mu}]}) \, ,
   \label{AKNS_mixed_hier}
\ee
where we introduced
\be
     \Phi = \phi - \frac{1}{2} J \, \bar{t}_1 \, . 
       \label{Phi_from_phi}
\ee
By expansion in powers of $\mu$ and $\nu$, (\ref{AKNS_mixed_hier}) generates an infinite set of integrable systems, which we call the ``mixed generalized AKNS hierarchy" 
(cf. \cite{DMH10AKNS}). 
In the limit $\mu \to 0$, respectively $\nu \to 0$, it yields
\be
  \nu^{-1} (\Phi - \Phi_{-[\nu]})_{\bar{t}_1} 
&=& - \frac{1}{2} \, \Phi_{\bar{t}_1,-[\nu]} \, (J \Phi - \Phi_{-[\nu]} J) 
+ \frac{1}{2} \, (J \Phi - \Phi_{-[\nu]} J) \, \Phi_{\bar{t}_1} \, ,   \label{AKNS_mixed_hier_mu_to_0} \\
\mu^{-1} (\Phi - \Phi_{-[\bar{\mu}]})_{t_1} 
&=& - \frac{1}{2} \mu^{-1} (\Phi - \Phi_{-[\bar{\mu}]}) \, [J, \Phi]
+ \frac{1}{2} [J , \Phi ]_{-[\bar{\mu}]} \, \mu^{-1} (\Phi - \Phi_{-[\bar{\mu}]}) \, . 
   \label{AKNS_mixed_hier_nu_to_0}
\ee
We will refer to (\ref{AKNS_mixed_hier_mu_to_0}) and (\ref{AKNS_mixed_hier_nu_to_0}) as the first, respectively second, branch of the mixed generalized AKNS hierarchy (\ref{AKNS_mixed_hier}).
Taking $\nu \to 0$, respectively $\mu \to 0$, of both branches, 
we obtain
\be
 \Phi_{t_1 \bar{t}_1} = \frac{1}{2} \, \big[ [ J, \Phi ] , \Phi_{\bar{t}_1} \big] \, ,    \label{00-flow}
\ee
which is (\ref{genAKNS(-1)}), if we set $t=t_1$ and $x=\bar{t}_1$. 

The two branches (\ref{AKNS_mixed_hier_mu_to_0}) and (\ref{AKNS_mixed_hier_nu_to_0}) are two different extensions
of the (generalized) ncAKNS(-1) system to an infinite sequence of integrable equations. We will show in following subsections that they form ``conditional hierarchies" and that the second branch generalizes the known negative AKNS flows (Section~\ref{subsec:AKNS(-2)}).

Next we present a vectorial binary Darboux transformation 
for the whole mixed generalized AKNS hierarchy.

\begin{theorem}
	\label{thm:hier}
Let $\mathcal{A}_0$ be an associative algebra, $J$ an $m \times m$ matrix and 
$\Delta, \Gamma$ invertible $n \times n$ matrices with constant entries in $\mathcal{A}_0$. Let $\boldsymbol{A} = A \, \mathbb{E}_\nu \, \xi + \bar{A} \, \mathbb{E}_{\bar{\mu}} \, \bar{\xi}$, with $m \times m$ matrices $A,\bar{A}$ over $\mathcal{A}_0$, be a solution of 
\be
    \d \boldsymbol{A} = 0 \, , \qquad \bd \boldsymbol{A} = \boldsymbol{A} \wedge \boldsymbol{A} \, .  \label{bidiff_A-eqs}
\ee
Furthermore, let $\theta$ be an $m \times n$ matrix over 
$\mathcal{A}_0$, solving the linear system
\be
 \frac{1}{\mu} (\theta - \theta_{-[\bar{\mu}]}) \, \Delta  
  = ( \frac{1}{2} J- \bar{A}_{-[\bar{\mu}]} ) \, \theta 
   \, , \qquad
  \frac{1}{\nu} ( \theta - \theta_{-[\nu]}) = \frac{1}{2} J \theta \Delta
  + A_{-[\nu]} \, \theta \, ,   \label{hier_linsys}
\ee
and $\eta$ an $n \times m$ matrix over 
$\mathcal{A}_0$, solving the adjoint linear system
\be
  \Gamma \, \frac{1}{\mu} ( \eta_{[\bar{\mu}]} - \eta) = \eta \, (\bar{A} - \frac{1}{2} J) \, , \qquad
  \frac{1}{\nu} (\eta_{[\nu]} - \eta ) 
  = - \eta \, A - \frac{1}{2} \Gamma \eta J \, .
  \label{hier_adjlinsys}
\ee
Moreover, let $\Omega$ be an $n \times n$ matrix solution of the Sylvester equation 
\be
   \Gamma \, \Omega - \Omega \, \Delta = \eta \, \theta  \, , 
   \label{hier_Sylv}
\ee
and the compatible linear differential equations
\be
  \frac{1}{\mu} ( \Omega_{[\bar{\mu}]} - \Omega) \, \Delta +  \frac{1}{\mu} ( \eta_{[\bar{\mu}]} - \eta ) \, \theta_{[\bar{\mu}]} = 0 \, , \qquad   
  \frac{1}{\nu} ( \Omega_{[\nu]} - \Omega ) + \frac{1}{2} \eta J \theta_{[\nu]} = 0 \, .   \label{hier_Omega_diff}
\ee
Then, wherever $\Omega$ is invertible, $\boldsymbol{A}' = A' \, \mathbb{E}_\nu \, \xi+ \bar{A}' \, \mathbb{E}_{\bar{\mu}} \, \bar{\xi}$ with
\bez
   A' = A - \frac{1}{2} \Big( J \big( \theta \Omega^{-1} \eta \big)_{[\nu]} - \theta \Omega^{-1} \eta J \Big)  \, , \qquad
   \bar{A}' = \bar{A} - \frac{1}{\mu} \Big(  \big( \theta \Omega^{-1}  \eta \big)_{[\bar{\mu}]} - \theta \Omega^{-1} \eta \Big)  \, , 
\eez
also solves (\ref{bidiff_A-eqs}).
\end{theorem}
\begin{proof} We extend the bidifferential calculus to $m \times n$ matrices $F$ by setting
\bez
   \d F = \frac{1}{2} ( J \mathbb{E}_\nu F - F J_n \mathbb{E}_\nu ) \, \xi + \mu^{-1} [\mathbb{E}_{\bar{\mu}} , F] \, \bar{\xi}  \, , \qquad
   \bd F = \nu^{-1} [ \mathbb{E}_\nu , F] \, \xi + \frac{1}{2} (J \mathbb{E}_{\bar{\mu}} F - F J_n \mathbb{E}_{\bar{\mu}}) \, \bar{\xi} \, , 
\eez	
where $J_n$ is a constant $n \times n$ matrix over $\mathcal{A}_0$. In the same way we define $\d$ and $\bd$ on $n \times m$ and $n \times n$ matrices.
Constancy of $\Delta$ and $\Gamma$ implies that they commute with 
$\mathbb{E}_{\bar{\mu}}$ and $\mathbb{E}_\nu$. 
In Theorem~4.1 in \cite{MH23}, which has its origin in \cite{DMH13SIGMA}, 
we set
\bez
    \lambda = \frac{1}{2} J_n \Delta \mathbb{E}_\nu \, \xi 
             - \frac{1}{2} J_n \mathbb{E}_{\bar{\mu}} \, \bar{\xi} \, , \qquad
    \kappa = - \frac{1}{2} \Gamma J_n \mathbb{E}_\nu \, \xi 
             + \frac{1}{2} J_n \mathbb{E}_{\bar{\mu}} \, \bar{\xi} \, .
\eez
Equations (2.1) in Theorem~4.1 in \cite{MH23} are then satisfied.	
The evaluation of the remaining equations in the latter theorem is then straightforward. In particular, we obtain
\bez
   \d (\theta \Omega^{-1} \eta) 
  = \frac{1}{2} \Big( J \theta_{[\nu]} \Omega^{-1}_{[\nu]} \eta_{[\nu]}
  - \theta \Omega^{-1} \eta J \Big) \, \mathbb{E}_\nu \, \xi
  + \mu^{-1} \Big( \theta_{[\bar{\mu}]} \Omega^{-1}_{[\bar{\mu}]} \eta_{[\bar{\mu}]} - \theta \Omega^{-1} \eta \Big) \, \mathbb{E}_{\bar{\mu}} \, \bar{\xi} \, .
\eez
\end{proof}

\begin{corollary}
	\label{cor:phi-hier}
Let $\mathcal{A}_0$ be an associative algebra, $J$ an $m \times m$ matrix and  
$\Delta, \Gamma$ invertible $n \times n$ matrices with constant entries in $\mathcal{A}_0$. Let $\Phi$ be an $m \times m$ matrix solution of  (\ref{AKNS_mixed_hier}) and $\theta,\eta$ be $m \times n$, respectively $n \times m$ matrices over $\mathcal{A}_0$, solving the linear and adjoint linear systems (\ref{hier_linsys}) and (\ref{hier_adjlinsys}), now with 
\be  
    A = \frac{1}{2} ( J \Phi_{[\nu]} - \Phi J )  \, , \qquad
    \bar{A} = \frac{1}{\mu} ( \Phi_{[\bar{\mu}]} - \Phi ) + \frac{1}{2} J \, .        \label{phi-hier_A,barA}
\ee 
Furthermore, let $\Omega$ be a solution of (\ref{hier_Sylv}) and (\ref{hier_Omega_diff}). Then, wherever $\Omega$ is invertible,  
\bez
    \Phi' = \Phi - \theta \Omega^{-1} \eta 
\eez 
is a new solution of (\ref{AKNS_mixed_hier}).
\end{corollary} 
\begin{proof}
This is obtained from Theorem~\ref{thm:hier} via the reduction $\boldsymbol{A} = \d \phi \,$ of (\ref{bidiff_A-eqs}), so that (\ref{phi-hier_A,barA}) holds. 
\end{proof}

\begin{remark}
Choosing $J = \mathrm{diag}(\boldsymbol{1}_{m_1},-\boldsymbol{1}_{m_2})$, where $m=m_1+m_2$, 
or $J = 2 \, \mathrm{diag}(\boldsymbol{1}_{m_1}, 0)$, we are dealing with hierarchies extending (\ref{ncAKNS(-1)}).
Other choices for $J$ lead to different integrable hierarchies, in general, 
a terrain that still has to be explored. 
\hfill $\Box$
\end{remark}

In Appendix~\ref{app:Lax_pairs} we derive the first few Lax pairs from 
the linear system (\ref{hier_linsys}). 
In following subsections we take a look at higher flows, obtained from (\ref{AKNS_mixed_hier_mu_to_0}) and (\ref{AKNS_mixed_hier_nu_to_0}), and address their compatibility. This will lead us to a bigger hierarchy in Section~\ref{subsec:bidiff_big_hier}.

\subsection{The first branch of the mixed generalized AKNS hierarchy}
\label{subsec:1stbranch}
From (\ref{AKNS_mixed_hier_mu_to_0}) to order $\nu^1$ (or from (\ref{AKNS_mixed_hier}) 
to order $\mu^0 \nu^1$), we obtain
\bez
 (\Phi_{t_2} - \Phi_{t_1 t_1})_{\bar{t}_1} = 
 \Phi_{t_1 \bar{t}_1} \, [J,\Phi] + [\Phi_{t_1} J , \Phi_{\bar{t}_1}] - \frac{1}{2} [J^2 , \Phi_{t_1}] \, .  
\eez
Using (\ref{00-flow}), this can be converted 
into	
\be
 \Phi_{t_2 \bar{t}_1} = \big[ M^{(2)} , \, \Phi_{\bar{t}_1} \big] 
 \, ,  \label{01-flow}
\ee
where 
\bez
 M^{(2)} = L^2 + \frac{1}{2} \{J,\Phi_{t_1}\} \, , \qquad
 L = \frac{1}{2} [J,\Phi] \, , 
\eez
and $\{ \, , \, \}$ denotes the anti-commutator. 
The compatibility condition $(\Phi_{t_1\bar{t}_1})_{t_2} = (\Phi_{t_2 \bar{t}_1})_{t_1}$ for the two flows (\ref{00-flow}) and (\ref{01-flow}) results in the equation 
\bez
\Big[ \,  L_{t_2}-M^{(2)}_{t_1}+[L,M^{(2)}] \, , \, \Phi_{\bar{t}_1} \, \Big] = 0 
\eez
(using the Jacobi identity), 
which is \emph{not} a consequence of equations generated by (\ref{AKNS_mixed_hier}). In particular, this means that (\ref{AKNS_mixed_hier}) does not generate a hierarchy in the usual sense (where all the members are mutually compatible). But from Corollary~\ref{cor:phi-hier} we know that (\ref{00-flow}) 
and (\ref{01-flow}) admit a huge set of common solutions. Therefore, there must be a way in which 
these equations are indeed compatible. 
In fact, the last equation is satisfied if the 
zero curvature condition 
$L_{t_2}-M^{(2)}_{t_1}+[L,M^{(2)}] = 0$ holds, 
which is\footnote{With the choice $J = 2 \, \mathrm{diag}(\boldsymbol{1},0)$, the decomposition (\ref{phi_decomp}) leads to the familiar (noncommutative) NLS system \cite{DMH10AKNS}, also see Appendix~\ref{app:ncAKNS_eqs}.} 
\be
  [J,\Phi_{t_2}] = \{ J,\Phi \}_{t_1t_1} + J \Phi_{t_1} \, [J,\Phi] - [J,\Phi] \, \Phi_{t_1} J \, .  \label{ncAKNS(+1)}
\ee
This is the first equation (order $\mu^0 \nu^1$, or $\mu^1 \nu^0$) of the generalized AKNS hierarchy, generated by
\be
    \lefteqn{\big( \nu^{-1} \boldsymbol{1}_m - \frac{1}{2} ( J \Phi - \Phi_{-[\nu]} J) \big)_{-[\mu]}
  	\big( \mu^{-1} \boldsymbol{1}_m - \frac{1}{2} ( J \Phi - \Phi_{-[\mu]} J ) \big)
  }\hspace*{2cm}
  &&  \nonumber \\
  &=& \big( \mu^{-1} \boldsymbol{1}_m - \frac{1}{2} ( J \Phi - \Phi_{-[\mu]} J ) \big)_{-[\nu]}
  \big( \nu^{-1} \boldsymbol{1}_m - \frac{1}{2} ( J \Phi - \Phi_{-[\nu]} J ) \big)  \, ,  \label{AKNS_hier}
\ee
also see Appendix~\ref{app:ncAKNS_eqs}.  

The structure of the first equations of the first branch of the mixed generalized AKNS hierarchy, displayed by (\ref{00-flow}) and (\ref{01-flow}), extends to the whole branch. This follows from the next proposition. We note that, in terms of 
\be
  K = K(\nu) = \boldsymbol{1}_m - \nu \, L - \frac{\nu}{2} (\Phi - \Phi_{-[\nu]}) J   \label{K}
\ee
(\ref{AKNS_mixed_hier_mu_to_0}) can be concisely expressed as 
\be
  \Phi_{\bar{t}_1,-[\nu]} = K \Phi_{\bar{t}_1} K^{-1}
   \, ,    \label{mixedAKNS_first_branch_Phi,K}
\ee 
where the inverse of $K$ exists as a formal power series in $\nu$. 

\begin{proposition}
	\label{prop:1stbranch_M}
The first branch (\ref{AKNS_mixed_hier_mu_to_0}) of the mixed generalized AKNS hierarchy contains the equations
\be
\Phi_{t_k\bar{t}_1} = \big[ M^{(k)} \, , \, \Phi_{\bar{t}_1} \big] 
  \, , \qquad k = 1,2,\ldots \, ,
   \label{1stbranch_M_eqs}
\ee
where 
\be
 \sum_{k=0}^\infty M^{(k+1)} \, \nu^k
 = - \Big(\frac{dK}{d\nu} K^{-1} \Big)_{[\nu]} \, .
    \label{K->Ms}
\ee
\end{proposition}
\begin{proof}
Via differentiation of (\ref{mixedAKNS_first_branch_Phi,K}) with respect to the parameter $\nu$, we obtain 
\bez
    \frac{d}{d\nu} \Phi_{\bar{t}_1,-[\nu]} 
  =  \frac{dK}{d\nu} \Phi_{\bar{t}_1} K^{-1} 
     - K  \Phi_{\bar{t}_1} K^{-1} \frac{dK}{d\nu} K^{-1} 
  = \frac{dK}{d\nu} K^{-1} \Phi_{\bar{t}_1,-[\nu]}
    - \Phi_{\bar{t}_1,-[\nu]} \frac{dK}{d\nu} K^{-1} \, ,  
\eez
and thus
\bez
\Big( \big( \frac{d}{d\nu} \Phi_{-[\nu]} \big)_{[\nu]}
\Big)_{\bar{t}_1} = \Big[ \Big(\frac{dK}{d\nu} K^{-1} \Big)_{[\nu]} \, , \, 
\Phi_{\bar{t}_1} \Big]  \, .
\eez
Using the definition of the Miwa shift, we have
\bez
   \frac{d}{d\nu} \Phi_{-[\nu]}
  = - \sum_{k =0}^\infty (\Phi_{t_{k+1}})_{-[\nu]} \, \nu^k \, ,
\eez
and thus
\bez
\Big( \sum_{k =0}^\infty \Phi_{t_{k+1}} \, \nu^k \Big)_{\bar{t}_1} = \Big[ - \Big(\frac{dK}{d\nu} K^{-1} \Big)_{[\nu]} \, , \, 
\Phi_{\bar{t}_1} \Big] \, . 
\eez
\end{proof}

\begin{proposition}
	\label{prop:1stbranch_compat}
The compatibility conditions of the flows (\ref{1stbranch_M_eqs}) are 
\bez 
  \Big[ M^{(k)}_{t_l} - M^{(l)}_{t_k} + [M^{(k)},M^{(l)} ] \, , \,   \Phi_{\bar{t}_1} \,\Big] = 0, \qquad 
  k,l = 1,2,\ldots, \quad k < l \, ,
\eez
where $M^{(1)} = L$. 
\end{proposition}
\begin{proof}
The compatibility condition of the $k$-th and $l$-th flow is	
\bez
 0 &=& \big( \Phi_{t_k \bar{t}_1} \big)_{t_l} 
  -  \big( \Phi_{t_l \bar{t}_1} \big)_{t_k}  
  = \big[ M^{(k)}_{t_l} - M^{(l)}_{t_k} , \Phi_{\bar{t}_1} \big] 
  + \big[ M^{(k)} , \Phi_{t_l \bar{t}_1} \big] 
  - \big[ M^{(l)} , \Phi_{t_k \bar{t}_1} \big]  \\
  &=& \big[ M^{(k)}_{t_l} - M^{(l)}_{t_k} , \Phi_{\bar{t}_1} \big] 
  + \big[ M^{(k)} , [M^{(l)} , \Phi_{\bar{t}_1} ]  \big] 
  - \big[ M^{(l)} , [M^{(k)} , \Phi_{\bar{t}_1} ] \big] \\
  &=& \big[ M^{(k)}_{t_l} - M^{(l)}_{t_k} , \Phi_{\bar{t}_1} \big] 
  + \big[ [M^{(k)} , M^{(l)}] , \Phi_{\bar{t}_1} \big] \, ,
\eez	
by an application of the Jacobi identity.
\end{proof}

The equations in Proposition~\ref{prop:1stbranch_compat} are satisfied if 
$M^{(k)}_{t_l} - M^{(l)}_{t_k} + [M^{(k)},M^{(l)}] = 0$, 
which are equations of the generalized 
AKNS hierarchy, see Proposition~\ref{prop:AKNS_zero_curv}. 
The next two equations obtained from Proposition~\ref{prop:1stbranch_M} are
\be
 \Phi_{t_3\bar{t}_1} &=& \big[ M^{(3)} \, , \Phi_{\bar{t}_1} \big] 
  \, ,      \label{02-flow}  \\
 \Phi_{t_4\bar{t}_1} &=& \big[ M^{(4)} \, , \Phi_{\bar{t}_1} \big] \, ,
     \label{03-flow}
\ee
where 
\be
 M^{(3)} &=& L^3 + (L^2)_{t_1} + \frac{1}{2} (L_{t_2} + L_{t_1t_1}) + \frac{1}{2} L \Phi_{t_1} J + \Phi_{t_1} J L + \frac{1}{4} (3 \Phi_{t_2} + \Phi_{t_1t_1}) J \, , \label{M^{(3)}} \\
 M^{(4)} &=& L^4 + (L^3)_{t_1} + \frac{1}{2} (L^2)_{t_2} + \frac{1}{2} (L^2)_{t_1t_1} 
 + \frac{1}{3} L_{t_3} +  \frac{1}{2} L_{t_1 t_2} 
 +  \frac{1}{6} L_{t_1t_1t_1} \nonumber \\
 && + ( \frac{2}{3} \Phi_{t_3}  + \frac{1}{4} \Phi_{t_1t_2} + \frac{1}{12} \Phi_{t_1t_1t_1} ) J
 + \frac{1}{2} L \Phi_{t_1} J L
 + \Phi_{t_1} J L^2
 + \frac{1}{2} (L_{t_1} + L^2) \Phi_{t_1} J \nonumber \\
 && + \frac{1}{4} L ( \Phi_{t_2} + \Phi_{t_1t_1} ) J
 + ( \frac{3}{4} \Phi_{t_2} +  \frac{1}{4} \Phi_{t_1t_1} ) J L 
 + \Phi_{t_1} J ( L_{t_1} + \frac{1}{2} \Phi_{t_1} J ) \, .
  \nonumber
 \ee

\begin{remark}
Whereas (\ref{01-flow}) is three-dimensional, the system (\ref{02-flow}) is four-dimensional, (\ref{03-flow}) is five-dimensional, and there seems to be no way to reduce the dimensionality by use of other hierarchy equations. Proceeding to higher orders, the dimensionality increases.	\hfill $\Box$
\end{remark}

\begin{proposition}
If the first mixed flow equation (\ref{00-flow}) holds, then the flows (\ref{1stbranch_M_eqs}) of the first branch of the mixed generalized AKNS hierarchy and 
the generalized AKNS flows (\ref{AKNS-hier_L,M_series}) satisfy the  compatibility condition $(L_{t_k})_{\bar{t}_1}=(L_{\bar{t}_1})_{t_k}$. 
\end{proposition}
\begin{proof}
(\ref{1stbranch_M_eqs}) implies
\bez
	(L_{\bar{t}_1})_{t_k} &=& \frac{1}{2}\,\big[\,J,\,[M^{(k)},\,\Phi_{\bar{t}_1}] \, \big] \, .
\eez 
Using (\ref{AKNS-hier_L,M_series}), we get
\bez
	(L_{t_k})_{\bar{t}_1}-(L_{\bar{t}_1})_{t_k}&=&M^{(k)}_{t_1\bar{t}_1}-[L_{\bar{t}_1},M^{(k)}]-[L,M^{(k)}_{\bar{t}_1}]-\frac{1}{2}\big[J,\,[M^{(k)},\Phi_{\bar{t}_1} \,] \, \big] \\
	&=& M^{(k)}_{t_1\bar{t}_1}-[L,M^{(k)}_{\bar{t}_1}]-\frac{1}{2}\big[\,[\,J,\,M^{(k)}\,],\,\Phi_{\bar{t}_1} \, \big] \, ,
\eez
with an application of the Jacobi identity in the last step. In order to show that the last expression is equal to zero, we will compute $M^{(k)}_{t_1\bar{t}_1}$ via (\ref{K->Ms}). From the definition of $K$, we have
\bez
  K_{\bar{t}_1} = \frac{\nu}{2} \, \big( \Phi_{\bar{t}_1,-[\nu]} \, J - J \, \Phi_{\bar{t}_1} \big) \, . 
\eez
Since
\bez
  \frac{d}{d\nu} \Phi_{\bar{t}_1,-[\nu]} 
  = \Big[ \frac{dK}{d\nu} K^{-1} , \Phi_{\bar{t}_1,-[\nu]} \Big] 
\eez
(cf. the last equations in the proof of Proposition~\ref{prop:1stbranch_M}), we obtain
\bez
   \big( \frac{dK}{d\nu} K^{-1} \big)_{\bar{t}_1}
  &=& \frac{dK_{\bar{t}_1}}{d\nu} K^{-1}
      - \frac{dK}{d\nu} K^{-1} K_{\bar{t}_1} K^{-1} \\
  &=& \frac{1}{2} \big( \Phi_{\bar{t}_1,-[\nu]} J
    - J \Phi_{\bar{t}_1} \big) K^{-1} 
    + \frac{\nu}{2} \Big( \Big[ \frac{dK}{d\nu} K^{-1} , \Phi_{\bar{t}_1,-[\nu]} \Big] \, J 
    - \frac{dK}{d\nu} K^{-1} \big( \Phi_{\bar{t}_1,-[\nu]} \, J - J \, \Phi_{\bar{t}_1} \big) \Big) K^{-1} \\
  &=& \frac{1}{2} \big( \Phi_{\bar{t}_1,-[\nu]} J K^{-1} - J K^{-1} \Phi_{\bar{t}_1,-[\nu]} \big) 
  + \frac{\nu}{2} \Big( -\Phi_{\bar{t}_1,-[\nu]} \frac{dK}{d\nu} K^{-1} J K^{-1} + \frac{dK}{d\nu} K^{-1} J K^{-1} \Phi_{\bar{t}_1,-[\nu]} \Big)  \\
  &=& \frac{1}{2} \Big[ X \, , \, \Phi_{\bar{t}_1,-[\nu]} \Big] \, ,
\eez
applying (\ref{mixedAKNS_first_branch_Phi,K}) twice in the penultimate step and introducing
\bez 
   X = \big( \nu \, \frac{dK}{d\nu} K^{-1} - \boldsymbol{1}_m \big) J K^{-1} \, .
\eez
Using 
\bez
   \big( \frac{dK}{d\nu} K^{-1} )_{t_1} 
   = \frac{d}{\d\nu} L_{-[\nu]} + \big[ L_{-[\nu]} , \frac{dK}{d\nu} K^{-1} \big] 
\eez
(which is a special case of a formula in the proof of 
Proposition~\ref{prop:AKNS_zero_curv}), and (\ref{K_t1}), we find
\bez
 X_{t_1}-[L_{-[\nu]},X] 
 = \nu \, \frac{dK}{d\nu} K^{-1} (J L - L_{-[\nu]} J) K^{-1} + \big( \nu \, \frac{d}{d\nu} L_{-[\nu]} J
 - J L + L_{-[\nu]} J \big) K^{-1} \, .
\eez
With the help of 
\bez
[ J , K ] = \nu \, (L_{-[\nu]} J - J L) \, ,
\eez
which is a consequence of the definition of $K$, 
and its derivative w.r. to $\nu$, this becomes
\bez
   X_{t_1}-[L_{-[\nu]},X] 
= - \frac{dK}{d\nu} K^{-1} [J,K] \, K^{-1} + \big[
  J , \frac{dK}{d\nu} \big] K^{-1} 
 = \big[\, J , \frac{d K}{d\nu} \,K^{-1} \big] \, .
\eez
Using the above intermediate results and the Jacobi identity, we arrive at
\bez
	\Big( \frac{dK}{d\nu} K^{-1} \Big)_{\bar{t}_1t_1} - \Big[ L_{-[\nu]} , \big(\frac{dK}{d\nu} K^{-1} \big)_{\bar{t}_1} \Big] 
	= \frac{1}{2} \, \Big[ \,\big[ \,J,\frac{dK}{d\nu} K^{-1}\, \big] \, , \Phi_{\bar{t}_1,-[\nu]}\, \Big] 
	+ \frac{1}{2} \, \big[ X , \big( \Phi_{\bar{t}_1 t_1} - [L,\Phi_{\bar{t}_1}] \big)_{-[\nu]} \big] \, .
\eez
Assuming that (\ref{00-flow}) holds, so that the last term drops out, applying a Miwa shift by $[\nu]$ and using (\ref{K->Ms}), it follows that
\bez
 M^{(k)}_{t_1\bar{t}_1} - \Big[ L\, , M^{(k)}_{\bar{t}_1} \Big] 
 = \frac{1}{2} \Big[\, \big[ J\,,\, M^{(k)} \big] \, , \, \Phi_{\bar{t}_1} \, \Big] \qquad 
 k=1,2,\ldots \, .
\eez
This implies $(L_{t_k})_{\bar{t}_1}=(L_{\bar{t}_1})_{t_k}$.	
\end{proof}

In particular, the first flow (\ref{00-flow}) of the first mixed hierarchy branch commutes with all generalized AKNS flows (\ref{AKNS-hier_L,M_series}). Any other flow of the first mixed hierarchy branch is only conditionally compatible, the condition being satisfied if also (\ref{00-flow}) holds.

\subsubsection{... in the commutative algebra setting}
\label{subsec:first_mixed_branch}
We recall AKNS(-1) in the commutative setting with $m=2$,  
$J = 2 \, \mathrm{diag}(1,0)$, and (\ref{phi_decomp}) with $\tilde{p}=p$ :
\be
f_{t_1 \bar{t}_1} = (1 - 2 \, p_{\bar{t}_1}) \, f  \, , \qquad
u_{t_1 \bar{t}_1} = (1 - 2 \, p_{\bar{t}_1}) \, u  \, , \qquad 
(p_{t_1} - f u)_{\bar{t}_1} = 0 \, . \label{AKNS(-1)_recalled}
\ee
Correspondingly, the second flow (\ref{01-flow}) of the first branch of the mixed generalized AKNS hierarchy results in 
\be
f_{t_2\bar{t}_1} = f_{t_1} - 2 \, \{f,p\}_{\mathrm{PB}} \, , \qquad 
u_{t_2\bar{t}_1} = - u_{t_1} + 2 \, \{u,p\}_{\mathrm{PB}} \, , \qquad
p_{t_2\bar{t}_1} = \{f,u\}_{\mathrm{PB}} \, , 
\label{PB-system}
\ee
with the Poisson bracket $\{f,u\}_{\mathrm{PB}} = f_{t_1} u_{\bar{t}_1} - f_{\bar{t}_1} u_{t_1}$. 
We obtain
\bez
&& (f_{t_1\bar{t}_1})_{t_2} - (f_{t_2\bar{t}_1})_{t_1} = (1-2 p_{\bar{t}_1}) \, (f_{t_2} - f_{t_1t_1} - 2 p_{t_1} f) 
- 2 f_{\bar{t}_1} \, (p_{t_1} - f u)_{t_1} \, , \\
&& (u_{t_1\bar{t}_1})_{t_2} - (u_{t_2\bar{t}_1})_{t_1} = (1-2 p_{\bar{t}_1}) \, (u_{t_2} + u_{t_1t_1} + 2 p_{t_1} u) 
+ 2 (p_{t_1} - f u)_{t_1} u_{\bar{t}_1} \, , \\
&& (p_{t_1\bar{t}_1})_{t_2} - (p_{t_2\bar{t}_1})_{t_1} =
(f_{t_2} - f_{t_1t_1} - 2 p_{t_1} f) \, u_{\bar{t}_1} 
+ f_{\bar{t}_1} (u_{t_2} + u_{t_1t_1} + 2 p_{t_1} u) \, .
\eez 
The compatibility conditions for the two flows are thus satisfied if and only if the AKNS system resulting from the hierarchy equation (\ref{genAKNS_mu->0}) holds, which is the NLS system (\ref{NLS}). 

\begin{remark}
From (\ref{ls_bt1}) and (\ref{ls_t2}) we obtain the linear system
\be
	&&\theta_{1\bar{t}_1}\Delta=(1-p_{\bar{t}_1})\,\theta_1-f_{\bar{t}_1}\theta_2\, , \hspace{3.2cm} 
	\theta_{2\bar{t}_1}\Delta = -u_{\bar{t}_1}\theta_1+p_{\bar{t}_1}\theta_2\, ,
	\nonumber \\
	&&\theta_{1t_2}=\theta_1\Delta^2+f\theta_2\Delta+(2p_{t_1}-fu)\,\theta_1+f_{t_1}\theta_2\, ,\qquad 
	\theta_{2t_2}=-u\theta_1\Delta+u_{t_1}\theta_1-uf\theta_2 \, .
	\label{ls_mixed_flows}
\ee
The compatibility conditions are
\bez
	0 = (\theta_{1t_2\bar{t}_1}-\theta_{1\bar{t}_1t_2})\,\Delta &=& 2 \,\big(p_{t_1 \bar{t}_1} - (f u)_{\bar{t}_1}\big)\,\theta_1\Delta+\big(f_{t_1 \bar{t}_1} - f + 2 \, p_{\bar{t}_1} f \big)\,\theta_2\Delta\\
	&&+\big(p_{t_2\bar{t}_1} - \{f,u\}_{\mathrm{PB}}\big)\,\theta_1+\big(f_{t_2\bar{t}_1} - f_{t_1} + 2 \, \{f,p\}_{\mathrm{PB}}\big)\,\theta_2\, ,\\
	0 = (\theta_{2t_2\bar{t}_1}-\theta_{2\bar{t}_1t_2})\,\Delta &=& \big(u_{t_1 \bar{t}_1} - u + 2 \, p_{\bar{t}_1} u\big) \,\theta_1\Delta+\big(u_{t_2\bar{t}_1} +u_{t_1} - 2 \, \{u,p\}_{\mathrm{PB}} \big)\,\theta_1 \\
	&&-\big(p_{t_2\bar{t}_1}- \{f,u\}_{\mathrm{PB}} \big)\,\theta_2 \, ,
\eez
which has to hold for all $\Delta$. It follows  that (\ref{ls_mixed_flows}) is a Lax pair simultaneously for both systems, (\ref{AKNS(-1)_recalled}) and (\ref{PB-system}). 
\hfill $\Box$
\end{remark}

\begin{remark}
The first two equations of the system (\ref{PB-system}) are a consequence of the first two equations of the NLS system (\ref{NLS}) and the first two equations of the AKNS(-1) system (\ref{AKNS(-1)_recalled}). The third of (\ref{PB-system}) 
follows from $p_{t_2} =f_{t_1} u - f u_{t_1}$ (see (\ref{AKNS_p_t1,p_t2})), and use of the first two equations 
of (\ref{AKNS(-1)_recalled}).
\hfill $\Box$ 
\end{remark}

The third flow (\ref{02-flow}) of the first mixed hierarchy branch becomes
\bez
f_{t_3\bar{t}_1} &=& (1-2 p_{\bar{t}_1})\,(f_{t_1t_1}+3p_{t_1}f-f^2u)+\frac{1}{2}f_{\bar{t}_1}\big(3\,(p_{t_2}+p_{t_1t_1})-2uf_{t_1}-4fu_{t_1}\big)\, , \\
u_{t_3\bar{t}_1} &=& -\frac{1}{2}(1-2 p_{\bar{t}_1})\,(3u_{t_2}+u_{t_1t_1}+2fu^2)-\frac{1}{2}u_{\bar{t}_1}\,\big(3\,(p_{t_2}+p_{t_1t_1})-2uf_{t_1}-4fu_{t_1}\big)\, , \\
p_{t_3\bar{t}_1} &=& u_{\bar{t}_1}\,(f_{t_1t_1}+3p_{t_1}f-f^2u)-\frac{1}{2}f_{\bar{t}_1}\,(3u_{t_2}+u_{t_1t_1}+2fu^2) \, .  
\eez
This can be shown to be a consequence of the first two flows 
(\ref{NLS}) and (\ref{AKNS+2}) of the positive AKNS hierarchy, (\ref{AKNS(-1)_recalled}), (\ref{AKNS_p_t1,p_t2}) and (\ref{AKNS_p_t3}).  

A corresponding statement also holds for the system obtained 
from the fourth flow (\ref{03-flow}). Hence, most likely,  
the whole first mixed hierarchy branch beyond AKNS(-1) is a consequence of AKNS(-1) and the positive AKNS hierarchy.

\subsection{The second branch of the mixed generalized AKNS hierarchy}
\label{subsec:2ndbranch}
The next result provides us with a more explicit form of the equations of the second branch of the mixed generalized AKNS hierarchy.

\begin{proposition}
\label{prop:2nd_mixed_branch_Phi_eqs}
(\ref{AKNS_mixed_hier_nu_to_0}) implies 
(\ref{00-flow}) and
\be  
  \Phi_{t_1 \bar{t}_{k+1}} - \frac{1}{2} \big[ [J,\Phi] , \Phi_{\bar{t}_{k+1}} \big]  &=&
  - \frac{1}{2} \sum_{i=0}^{k-1} \big[ J , \Phi_{\bar{t}_{i+1}} \, \boldsymbol{s}_{k-i}(\bar{\partial}) \Phi \big]
 \qquad k=1,2, \ldots \, ,
 \label{2nd_mixed_branch_Phi}
\ee	
with elementary Schur polynomials defined by\footnote{Here 
$\partial_{\bar{t}_k}$ denotes the partial derivative with respect to $\bar{t}_k$.}	
\be
\sum_{j=0}^\infty \mu^j  \boldsymbol{s}_j(\bar{\partial}) =
\exp\Big( \sum_{k=1}^\infty \frac{\mu^k}{k} \partial_{\bar{t}_k} \Big)  \, , \qquad
\bar{\partial} = (\partial_{\bar{t}_1}, \frac{1}{2} \partial_{\bar{t}_2}, \frac{1}{3} \partial_{\bar{t}_3}, \ldots) \, . \label{Schur_pol}
\ee
\end{proposition}
\begin{proof} In terms of $\Phi$, (\ref{AKNS_mixed_hier_nu_to_0}) 
reads
\bez
   (\Phi - \Phi_{-[\bar{\mu}]})_{t_1} 
   = L_{-[\bar{\mu}]} \, (\Phi - \Phi_{-[\bar{\mu}]})
   - (\Phi - \Phi_{-[\bar{\mu}]})  \, L  \, . 
\eez
By differentiation with respect to the parameter $\mu$ and 
use of
\be
 \frac{d}{d\mu} \Phi_{-[\bar{\mu}]}
 = - \sum_{k=0}^\infty (\Phi_{\bar{t}_{k+1}})_{-[\bar{\mu}]} \, \mu^k \, ,  \label{deriv_of_neg_Miwa_shift}
\ee
we obtain, after a Miwa shift by $[\bar{\mu}]$, 
\bez
  \sum_{k=0}^\infty \Phi_{t_1 \bar{t}_{k+1}} \, \mu^k 
 = - \sum_{i=0}^\infty \Big( 
 L_{\bar{t}_{i+1}} \, \Phi_{[\bar{\mu}]} 
 + \Phi_{\bar{t}_{i+1}} \, L_{[\bar{\mu}]}
 - (L \, \Phi)_{\bar{t}_{i+1}}
  \Big) \, \mu^i \, . 
\eez
Using 
\be
   \Phi_{[\bar{\mu}]} = \sum_{j=0}^\infty \mu^j \boldsymbol{s}_j(\bar{\partial}) \, \Phi \, ,  
   \label{Miwa->Schur_pols}
\ee
we find
\be
	\Phi_{t_1 \bar{t}_{k+1}} &=& (L\Phi)_{\bar{t}_{k+1}} - \sum_{i=0}^{k} \big( \Phi_{\bar{t}_{i+1}} \, \boldsymbol{s}_{k-i}(\bar{\partial}) L + L_{\bar{t}_{i+1}} \, \boldsymbol{s}_{k-i}(\bar{\partial}) \Phi \big) \nonumber \\ 
	&=& (L \Phi)_{\bar{t}_{k+1}} - \frac{1}{2}\,\sum_{i=0}^{k}\,[J,\Phi_{\bar{t}_{i+1}} \boldsymbol{s}_{k-i}(\bar{\partial}) \Phi] \, .  \label{2ndbranch_prelim_kth_eq}
\ee 
For $k=0$, this is (\ref{00-flow}). For $k>0$, we obtain
\bez
\Phi_{t_1 \bar{t}_{k+1}} = [ L , \Phi_{\bar{t}_{k+1}} ]  
- \frac{1}{2} \sum_{i=0}^{k-1} \big[ J , \Phi_{\bar{t}_{i+1}} \, \boldsymbol{s}_{k-i}(\bar{\partial}) \Phi \big] \, ,
\eez
which is (\ref{2nd_mixed_branch_Phi}).
\end{proof}

For $k=1,2$, (\ref{2nd_mixed_branch_Phi}) reads
\be
    \Phi_{t_1 \bar{t}_2} - \frac{1}{2} [ \, [J,\Phi] , \Phi_{\bar{t}_2} ] 
 &=& - \frac{1}{2} [ J , (\Phi_{\bar{t}_1})^2 ] \, , 
  \label{10-flow}  \\
  \Phi_{t_1 \bar{t}_3} - \frac{1}{2} [ \, [J,\Phi] , \Phi_{\bar{t}_3} ] 
  &=& - \frac{1}{2} \big[J , \frac{1}{2} \Phi_{\bar{t}_1} ( \Phi_{\bar{t}_2} + \Phi_{\bar{t}_1\bar{t}_1} ) + \Phi_{\bar{t}_2} \Phi_{\bar{t}_1} \big]   \, .    \label{20-flow}
\ee
In Section~\ref{subsec:AKNS(-2)} we show that, in the appropriate setting, (\ref{10-flow}) and (\ref{20-flow}) reproduce the first two higher flows of the negative AKNS hierarchy  \cite{Kamc+Pavl02,JZZ09}. 

\begin{remark}
(\ref{00-flow}) is two-dimensional, (\ref{10-flow}) is three-dimensional and (\ref{20-flow}) four-dimensional, and there appears to be no way to reduce the dimensionality by use of other hierarchy equations. Proceeding higher in the sequence of hierarchy equations (\ref{2nd_mixed_branch_Phi}), the dimensionality increases. 
\hfill $\Box$
\end{remark}

The compatibility condition $(\Phi_{t_1 \bar{t}_1})_{\bar{t}_2} = (\Phi_{t_1 \bar{t}_2})_{\bar{t}_1}$ leads to 
\bez
  \Big[ J , [\Phi_{\bar{t}_1} \, , \, \Phi_{\bar{t}_2}] - (\Phi_{\bar{t}_1}{}^2)_{\bar{t}_1} \Big] = 0 \, .
\eez
This is satisfied as a consequence of\footnote{See \cite{DMH10AKNS} for a relation with the generalized Heisenberg magnet equation.}
\be
  [ \Phi_{\bar{t}_1} , \Phi_{\bar{t}_2} ] -    (\Phi_{\bar{t}_1}{}^2)_{\bar{t}_1} = 0 \, ,  \label{nlncKP1}
\ee
which does not result from the second branch of the mixed hierarchy. Instead, it is the first equation (order $\nu^1 \mu^0$, or $\nu^0 \mu^1$) obtained from the generating equation
\be
 (\Phi - \Phi_{-[\bar{\nu}]} )_{-[\bar{\mu}]} \,  (\Phi - \Phi_{-[\bar{\mu}]} )
 =  (\Phi - \Phi_{-[\bar{\mu}]} )_{-[\bar{\nu}]} \, (\Phi - \Phi_{-[\bar{\nu}]} )  \label{nonlin_part_of_ncKP_hier}
\ee
of the nonlinear part of the potential ncKP hierarchy (see \cite{DMH06func,DMH10AKNS}, for example). 

\begin{proposition}
The nonlinear part of the potential ncKP hierarchy, generated by (\ref{nonlin_part_of_ncKP_hier}), implies
\be
    \sum_{i=0}^k (\Phi_{\bar{t}_{i+1}} \, \boldsymbol{s}_{k-i} \Phi)_{\bar{t}_{l+1}} 
  =  \sum_{i=0}^l (\Phi_{\bar{t}_{i+1}} \, \boldsymbol{s}_{l-i} \Phi)_{\bar{t}_{k+1}}  \qquad k,l = 0,1,2, \ldots \, ,
  \label{nonl_part_of_ncKP_eqs}
\ee
where the redundancy can be reduced by restriction to $k<l$.
\end{proposition}
\begin{proof}
Differentiation of (\ref{nonlin_part_of_ncKP_hier}) with respect to the parameter $\nu$ and use of (\ref{deriv_of_neg_Miwa_shift}) leads to
\bez
  \sum_{k=0}^\infty \Big( - \big( (\Phi - \Phi_{-[\bar{\mu}]}) \, \Phi \big)_{\bar{t}_{k+1}} + \Phi_{\bar{t}_{k+1}} \Phi_{[\bar{\nu}]} - (\Phi_{\bar{t}_{k+1}} \Phi_{[\bar{\nu}]})_{-[\bar{\mu}]} \Big) \, \nu^k = 0 \, .
\eez	
By differentiation with respect to the parameter $\mu$, using (\ref{deriv_of_neg_Miwa_shift}) again, we arrive at
\bez
  \sum_{k,l=0}^\infty \Big( - \big( \Phi_{\bar{t}_{l+1}} \Phi_{[\bar{\mu}]} \big)_{\bar{t}_{k+1}} 
  +\big( \Phi_{\bar{t}_{k+1}} \Phi_{[\bar{\nu}]} \big)_{\bar{t}_{l+1}} \Big) \, \mu^l \nu^k = 0 \, .
\eez
With the help of (\ref{Miwa->Schur_pols}) and resummations, we find
\bez
   \sum_{k,l=0}^\infty \Big( \sum_{i=0}^k \big( \Phi_{\bar{t}_{i+1}} \boldsymbol{s}_{k-i} \Phi)_{\bar{t}_{l+1}}
   - \sum_{i=0}^l \big( \Phi_{\bar{t}_{i+1}} \boldsymbol{s}_{l-i} \Phi)_{\bar{t}_{k+1}} \Big) \, \mu^l \nu^k = 0 \, ,
\eez
from which we read off the claimed equations.
\end{proof}

For $k=0$ and $l=1$, (\ref{nonl_part_of_ncKP_eqs}) reproduces 
(\ref{nlncKP1}).

\begin{proposition}
\label{prop:compat_cond_of_second_branch_eqs}
The flows (\ref{00-flow}), (\ref{2nd_mixed_branch_Phi}) of the second branch of the mixed generalized AKNS hierarchy satisfy
\bez
(\Phi_{t_1 \bar{t}_{k+1}})_{\bar{t}_{l+1}} 
- (\Phi_{t_1 \bar{t}_{l+1}})_{\bar{t}_{k+1}}
= - \frac{1}{2} \Big[ J \, , \, \sum_{i=0}^k (\Phi_{\bar{t}_{i+1}} \boldsymbol{s}_{k-i} \Phi)_{\bar{t}_{l+1}} - \sum_{i=0}^l  (\Phi_{\bar{t}_{i+1}} \boldsymbol{s}_{l-i} \Phi)_{\bar{t}_{k+1}} \Big] \qquad k,l = 0,1,2, \ldots \, .
\eez
\end{proposition}
\begin{proof}
This follows immediately by using the flows in the form  (\ref{2ndbranch_prelim_kth_eq}).  
\end{proof}

Proposition~\ref{prop:compat_cond_of_second_branch_eqs} 
shows that the flows of the second branch of the mixed generalized AKNS hierarchy are only conditionally compatible. The compatibility condition is fulfilled if $\Phi$ 
solves the equations of the nonlinear part of the potential ncKP hierarchy, generated by (\ref{nonlin_part_of_ncKP_hier}).

\begin{proposition}
Any common solution $\Phi$ of the second branch (\ref{AKNS_mixed_hier_nu_to_0}) of the mixed generalized AKNS hierarchy and the generalized AKNS flows generated by (\ref{genAKNS_mu->0}) has to satisfy the compatibility condition 
\bez
 0 = K_{t_1} - K_{t_1,-[\bar{\mu}]} - \big( K - K_{-[\bar{\mu}]}\big)_{t_1} 
  = \frac{1}{2}
	\big[\,J\, ,\,(\Phi - \Phi_{-[\bar{\mu}]})_{-[\nu]}\,K(\nu)-K(\nu)_{-[\bar{\mu}]}\,(\Phi - \Phi_{-[\bar{\mu}]})\,\big] \, ,
\eez
which holds if $\Phi$ solves the generating equations (\ref{AKNS_mixed_hier}) for the whole mixed hierarchy.
\end{proposition}
\begin{proof}
Using (\ref{genAKNS_mu->0}) in the form (\ref{K_t1}), we calculate
\bez
  K_{t_1} - K_{t_1,-[\bar{\mu}]} 
  &=& L_{-[\nu]} K - K \, L - (L_{-[\nu]} K)_{-[\bar{\mu}]}  
  + (K \, L)_{-[\bar{\mu}]} \\
  &=& L_{-[\bar{\mu}]-[\nu]} \, (K - K_{-[\bar{\mu}]}) - (K - K_{-[\bar{\mu}]}) \, L  \\ 
  && + \big( L - L_{-[\bar{\mu}]} \big)_{-[\nu]} \, K - K_{-[\bar{\mu}]} \, (L - L_{-[\bar{\mu}]}) \\ 
  &=& L_{-[\bar{\mu}]-[\nu]} \, (K - K_{-[\bar{\mu}]}) - (K - K_{-[\bar{\mu}]}) \, L   \\ 
  && + \frac{1}{2} \big[ J, (\Phi-\Phi_{-[\bar{\mu}]})_{-[\nu]}  K - K_{-[\bar{\mu}]} (\Phi-\Phi_{-[\bar{\mu}]}) \big] \\
  && - \frac{1}{2} \big( (\Phi-\Phi_{-[\bar{\mu}]})_{-[\nu]} \, [J,K] 
  - [J,K]_{-[\bar{\mu}]} \, (\Phi-\Phi_{-[\bar{\mu}]}) \big) 
  \, .
\eez
On the other hand, using the definition of $K$ and 
(\ref{AKNS_mixed_hier_nu_to_0}), we get
\bez
    \big( K - K_{-[\bar{\mu}]}\big)_{t_1} 
	&=& \Big( - \nu \, (L - L_{-[\bar{\mu}]}) - \frac{\nu}{2} \big( \Phi - \Phi_{-[\bar{\mu}]} - (\Phi - \Phi_{-[\bar{\mu}]})_{-[\nu]} \big) J \Big)_{t_1} \\
	&=& - \frac{\nu}{2} \, [J,(\Phi - \Phi_{-[\bar{\mu}]})_{t_1}] - \frac{\nu}{2} \big( (\Phi - \Phi_{-[\bar{\mu}]})_{t_1} - (\Phi - \Phi_{-[\bar{\mu}]})_{t_1,-[\nu]} \big) J	\\
	&=& \frac{\nu}{2} \Big( J \,\big( (\Phi-\Phi_{-[\bar{\mu}]})\,L - L_{-[\bar{\mu}]}\,(\Phi-\Phi_{-[\bar{\mu}]})\big) \\
	&& - \big( (\Phi - \Phi_{-[\bar{\mu}]}) \, L - L_{-[\bar{\mu}]} \,(\Phi - \Phi_{-[\bar{\mu}]})  \big)_{-[\nu]} \,J \Big) \\
	&=& L_{-[\nu]-[\bar{\mu}]} \, (K - K_{-[\bar{\mu}]}) 
	- (K - K_{-[\bar{\mu}]}) \, L \\
	&& - \frac{\nu}{2} \Big( (J L - L_{-[\nu]} J )_{-[\bar{\mu}]} (\Phi-\Phi_{-[\bar{\mu}]}) 
	- (\Phi-\Phi_{-[\bar{\mu}]})_{-[\nu]} (J L - L_{-[\nu]} J) \Big)  \, ,
\eez
using the identity
\bez
 K - K_{-[\bar{\mu}]} = 	
- \frac{\nu}{2} \, \big( J \, (\Phi - \Phi_{-[\bar{\mu}]})  - (\Phi - \Phi_{-[\bar{\mu}]})_{-[\nu]} J \big) 
\eez		
reversely in the last step. 
Hence
\bez
  && K_{t_1} - K_{t_1,-[\bar{\mu}]} - \big( K - K_{-[\bar{\mu}]}\big)_{t_1} 
 = \frac{1}{2} \big[ J \, , \, (\Phi-\Phi_{-[\bar{\mu}]})_{-[\nu]}  K - K_{-[\bar{\mu}]} (\Phi-\Phi_{-[\bar{\mu}]}) \big]  \\
 && - \frac{1}{2} \Big( (\Phi-\Phi_{-[\bar{\mu}]})_{-[\nu]} \, \big( [J,K] + \nu \, (J L - L_{-[\nu]} J) \big)  
 - \big( [J,K] + \nu \, (J L - L_{-[\nu]} J) \big)_{-[\bar{\mu}]} \, (\Phi-\Phi_{-[\bar{\mu}]}) \Big) \, ,
\eez
where $[J,K] + \nu \, (J L - L_{-[\nu]} J) = 0$, using the definition of $K$.
\end{proof}

\subsubsection{Recovering higher negative AKNS flows in the commutative algebra setting}
\label{subsec:AKNS(-2)} 
We first retain our noncommutative setting and recall that, using $J = 2 \, \mathrm{diag}(1,0)$ and (\ref{phi_decomp}), the first mixed flow (\ref{00-flow}) reads
\bez
f_{t_1 \bar{t}_1} + a_1 \, f + f \, \tilde{a}_1 = 0 \, , \quad
u_{t_1 \bar{t}_1} + \tilde{a}_1 \, u + u \, a_1 = 0 \, , \quad 
a_{1,t_1} = (f u)_{\bar{t}_1} \, , \quad \tilde{a}_{1,t_1} = (u f)_{\bar{t}_1} \, ,
\eez
where $a_1 = p_{\bar{t}_1} - \frac{1}{2} \boldsymbol{1}$ and $\tilde{a}_1 = \tilde{p}_{\bar{t}_1} - \frac{1}{2} \boldsymbol{1}$. 
Correspondingly, the mixed flow (\ref{10-flow}) becomes the system 
\bez
&& f_{t_1\bar{t}_2} - f_{\bar{t}_1} + a_2 f + f \tilde{a}_2 + a_1 f_{\bar{t}_1} - f_{\bar{t}_1} \tilde{a}_1
= 0 \,  , \qquad
u_{t_1 \bar{t}_2} + u_{\bar{t}_1} + \tilde{a}_2 u + u a_2 + \tilde{a}_1 u_{\bar{t}_1} - u_{\bar{t}_1} a_1 = 0 \,  , \\
&& a_{2,t_1} = (f u )_{\bar{t}_2}  \,  , \qquad
\tilde{a}_{2,t_1} = (u f )_{\bar{t}_2}  \,  , 
\eez
where we introduced $a_2 = p_{\bar{t}_2}$ and $\tilde{a}_2 = \tilde{p}_{\bar{t}_2}$.

In the following, we restrict the underlying algebra to be \emph{commutative}. Proposition~\ref{prop:2nd_mixed_branch_Phi_eqs} implies 
$\mathrm{tr}(\Phi)_{t_1 \bar{t}_k} = 0$, $k=1,2,\ldots$. Therefore we can consistently set $\tilde{p}=p$, so that $\tilde{a}_i = a_i$, $i=1,2$. The first flow 
then reduces to
\be
f_{t_1 \bar{t}_1} + 2 a_1 f =0 \, , \qquad
u_{t_1 \bar{t}_1} + 2 a_1 u =0 \, , \qquad
a_{1,t_1} = (f u)_{\bar{t}_1}  \, ,  \label{commAKNS(-1)}
\ee
and the second to
\be
 f_{t_1 \bar{t}_2}  + 2 a_2 f = f_{\bar{t}_1} 
\, , \qquad
 u_{t_1 \bar{t}_2}  +  2 a_2 u = - u_{\bar{t}_1}
\, , \qquad
a_{2,t_1} = (f u )_{\bar{t}_2} \, .  \label{pre_AKNS(-2)}
\ee
If $\bar{t}_1$ is taken to be imaginary, then the last system 
is a $(2+1)$-dimensional integrable generalization of the NLS system, first found by Zakharov \cite{Zakh80} (also see (4.29) in \cite{Veks12}). 
Multiplying the first equation by $u$ and the second by $f$, subtracting the results and using $a_{1,t_1} = (f u)_{\bar{t}_1}$ from the first negative flow, we get
\be
a_{1,t_1} = f_{t_1 \bar{t}_2} u - f u_{t_1 \bar{t}_2} \, .
\label{a1_t1}
\ee
By differentiating the first two equations of (\ref{pre_AKNS(-2)}) with respect to $t_1$ and using the first two equations of the first negative flow, we can eliminate the derivative with respect to 
$\bar{t}_1$,
\be
(f_{t_1 \bar{t}_2} + 2 a_2 f )_{t_1} = - 2 a_1 f  \, , \qquad
(u_{t_1 \bar{t}_2} + 2 a_2 \, u )_{t_1} =  2 a_1 u \, , \qquad 
a_{2,t_1} = (f u )_{\bar{t}_2} \, . \label{f,u,a2_t1}
\ee
We succeeded to derive a system which only involves two independent variables, $t_1$ and $\bar{t}_2$. (\ref{a1_t1}) and (\ref{f,u,a2_t1}) constitute 
(up to differences in notation) the second negative AKNS flow (13) in \cite{Kamc+Pavl02} (also see \cite{JZZ09}).\footnote{A corresponding reduction of the a priori three-dimensional system to only two dimensions does not work in the noncommutative setting.}

From (\ref{20-flow}) we obtain
\bez
p_{t_1\bar{t}_3}&=&(fu)_{\bar{t}_3}\, ,\\
f_{t_1\bar{t}_3}+2 p_{\bar{t}_3}f&=&(1-\frac{1}{2}p_{\bar{t}_1})f_{\bar{t}_1\bar{t}_1}+\frac{1}{2}(p_{\bar{t}_1\bar{t}_1}-3p_{\bar{t}_2})f_{\bar{t}_1}+\frac{3}{2}p_{\bar{t}_1}f_{\bar{t}_2}\, ,\\
u_{t_1\bar{t}_3}+2 p_{\bar{t}_3}u&=&-\frac{1}{2}(1+p_{\bar{t}_1})u_{\bar{t}_1\bar{t}_1}+\frac{1}{2}(p_{\bar{t}_1\bar{t}_1}-3p_{\bar{t}_2})u_{\bar{t}_1}-\frac{3}{2}(1-p_{\bar{t}_1})u_{\bar{t}_2}\, .
\eez
Introducing $a_3 = p_{\bar{t}_3}$ and
\bez
\hat{a}_1 &=& a_1\,(a_1^2+\frac{3}{4}+f_{\bar{t}_1}u_{\bar{t}_1}) \, , \\ \hat{a}_2 &=& \frac{3}{4}(a_{1,\bar{t}_1}+a_2-f_{\bar{t}_2}u_{\bar{t}_1}+f_{\bar{t}_1}u_{\bar{t}_2})+\frac{1}{4}(f_{\bar{t}_1\bar{t}_1}u_{\bar{t}_1}-f_{\bar{t}_1}u_{\bar{t}_1\bar{t}_1}) \, ,
\eez
and using (\ref{commAKNS(-1)}) and (\ref{pre_AKNS(-2)}) again, we derive the following equations,
\bez
&& a_{3,t_1} = (fu)_{\bar{t}_3} \, , \qquad \hat{a}_{2,t_1} = f_{t_1\bar{t}_3}u-fu_{t_1\bar{t}_3} \, ,  \\
&& \hat{a}_{1,t_1} = u\,(f_{t_1\bar{t}_3}+2a_3f)_{t_1}+f\,(u_{t_1\bar{t}_3}+2a_3u)_{t_1} \, , \\
&& (f_{t_1\bar{t}_3}+2a_3f)_{t_1t_1}+2(\hat{a}_2f)_{t_1}=-2\hat{a}_1f \, ,  \\
&& (u_{t_1\bar{t}_3}+2a_3u)_{t_1t_1}-2(\hat{a}_2u)_{t_1}=-2\hat{a}_1u \, ,
\eez
which constitute, up to differences in notation, the third negative AKNS flow obtained from 
the generating formulas in \cite{Kamc+Pavl02}. 

We thus proved that, in the case $m=2$, with a commutative algebra and the standard choice $J = 2 \, \mathrm{diag}(1,0)$, the first three negative AKNS flows in \cite{Kamc+Pavl02} result from the first three members of the second mixed hierarchy branch (\ref{AKNS_mixed_hier_nu_to_0}). We therefore believe that this relation extends to the whole hierarchies,  but leave a corresponding general proof as an open problem.

\begin{remark}
We recall that, with $J = \mathrm{diag}(2+\epsilon,\epsilon)$, the first negative flow does not depend on the parameter $\epsilon$. 
The change in the second flow simply amounts to a scaling $a_1 \mapsto (1+\epsilon) \, a_1$ in (\ref{a1_t1}) and (\ref{f,u,a2_t1}). \hfill $\Box$
\end{remark}

\begin{remark}
From the first negative flow we can derive a system for the dependent 
variables $f$ and $u$ only, where $a_1$ does not appear. 
Introducing temporarily new dependent variables
\bez
	q = f_{\bar{t}_1} \, , \qquad r = u_{\bar{t}_1} \, ,
\eez
(\ref{commAKNS(-1)}) reads
\bez
	q_{t_1} = -2 a_1 f \, , \qquad  r_{t_1} = - 2 a_1 u \, , \qquad
	a_{1,t_1} = q u + f r \, ,
\eez
from which we obtain
\bez
	f q_{t_1t_1} - f_{t_1} q_{t_1} = - 2 f^2 (qu+fr)  \, , \qquad
	u r_{t_1t_1} - u_{t_1} r_{t_1} = - 2 u^2 (qu+fr)  \, , 
\eez
and thus
\bez
	(f \partial_{t_1}^2 - f_{t_1} \partial_{t_1} + 2 f^2 u) \, f_{\bar{t}_1}
	+ 2 f^3 u_{\bar{t}_1} = 0 \, , \qquad
	(u \, \partial_{t_1}^2 - u_{t_1} \partial_{t_1} + 2 u^2 f) \, u_{\bar{t}_1} 
	+ 2 u^3 f_{\bar{t}_1} = 0 \, .
\eez
In particular, this shows that the equations considered in \cite{Geng+Xue10,Du+Yang14} 
consist of a sum of two equations, where one of them is the first negative flow. For the other they chose an equation derived analogously from a member of the positive AKNS hierarchy.
They call such linear combinations ``mixed flows", which has to be distinguished from what we mean by this. Of course, there is an infinity 
of other combinations of equations derived from members of the AKNS hierarchy extended by negative flows, which may be considered as well. 
\hfill $\Box$	
\end{remark}

\subsection{Further flows of the mixed generalized AKNS hierarchy}
(\ref{AKNS_mixed_hier}) generates more equations than are obtained from (\ref{AKNS_mixed_hier_mu_to_0}) and (\ref{AKNS_mixed_hier_nu_to_0}). 
For example, to order $\mu^1 \nu^1$ we get
\bez    
	&& ( \Phi_{\bar{t}_2} - \Phi_{\bar{t}_1 \bar{t}_1} )_{t_2} - ( \Phi_{\bar{t}_2} - \Phi_{\bar{t}_1 \bar{t}_1} )_{t_1 t_1} - \Phi_{t_1 \bar{t}_1} J^2 
	+ [ \Phi_{\bar{t}_2} - \Phi_{\bar{t}_1 \bar{t}_1} , \Phi_{t_1} J ]   \\
	&& - ( \Phi_{\bar{t}_2} - \Phi_{\bar{t}_1 \bar{t}_1} )_{t_1} \, [J,\Phi] + 2 \Phi_{t_1 \bar{t}_1} J \Phi_{\bar{t}_1} = 0 \, . 
\eez
By use of (\ref{00-flow}), (\ref{01-flow}) and (\ref{10-flow}), 
this can be converted into
\be
	\Phi_{t_2\bar{t}_2}-\big[\frac{1}{2} \lbrace J,\Phi_{t_1} \rbrace + \frac{1}{4}[J,\Phi]^2,\Phi_{\bar{t}_2}\big] + \frac{1}{4} \big[ [J^2,\Phi],(\Phi_{\bar{t}_1})^2 \big] = 0 \, .
	\label{11-flow}
\ee
Using (\ref{phi_decomp}), with entries from a commutative algebra, and 
$J = 2 \, \mathrm{diag}(1,0)$, one finds that the last equation is satisfied as 
a consequence of the first two negative AKNS flows (see Section~\ref{subsec:AKNS(-2)}),
the first two positive AKNS flows, and (\ref{01-flow}) (see Section~\ref{subsec:first_mixed_branch}). This seems to indicate that the whole mixed hierarchy (\ref{AKNS_mixed_hier}) may be restricted to its two branches (\ref{AKNS_mixed_hier_mu_to_0}) and (\ref{AKNS_mixed_hier_nu_to_0}). 
For general $J$, this is not true. But we find 
\bez
	\big[ J \, , \, \mbox{left hand side of (\ref{11-flow})} \, \big] = 0 \, ,
\eez
by use of (\ref{ncAKNS(+1)}) and (\ref{10-flow}). 
It is an open problem, whether such a relation holds 
more generally for the additional equations resulting from (\ref{AKNS_mixed_hier}), as a consequence of the two branches (\ref{AKNS_mixed_hier_mu_to_0}) and (\ref{AKNS_mixed_hier_nu_to_0}) of the mixed hierarchy, 
the generalized AKNS hierarchy (\ref{AKNS_hier}) and the nonlinear part (\ref{nonlin_part_of_ncKP_hier}) of the potential ncKP hierarchy.
\hfill $\Box$

\subsection{Vectorial binary Darboux transformation for the whole extended generalized AKNS hierarchy}
\label{subsec:bidiff_big_hier}
Some results in Sections~\ref{subsec:1stbranch} and 
\ref{subsec:2ndbranch} become more transparent by noting that, beside (\ref{AKNS_mixed_hier}), also (\ref{AKNS_hier}) and (\ref{nonlin_part_of_ncKP_hier}) result, as compatibility conditions, from the respective parts of the linear system (\ref{hier_linsys}), as well as from the adjoint linear system (\ref{hier_adjlinsys}). This is also confirmed in the following.

In \cite{DMH10AKNS}, the following extension of the bidifferential calculus (\ref{bidiff_mixed_hier}) has been obtained, 
\be
\d F &=&  \frac{1}{2} [J \mathbb{E}_{\nu_1},F] \, \xi_1 +  \frac{1}{2} [J \mathbb{E}_{\nu_2},F] \, \xi_2 
+ \mu_1^{-1} [\mathbb{E}_{\bar{\mu}_1} , F] \, \bar{\xi}_1 
+ \mu_2^{-1} [\mathbb{E}_{\bar{\mu}_2} , F] \, \bar{\xi}_2
\, , \nonumber \\
\bd F &=& \nu_1^{-1} [\mathbb{E}_{\nu_1},F] \, \xi_1 + \nu_2^{-1} [\mathbb{E}_{\nu_2} , F] \, \xi_2 
+ \frac{1}{2} [J \mathbb{E}_{\bar{\mu}_1} , F] \, \bar{\xi}_1 
+ \frac{1}{2} [J \mathbb{E}_{\bar{\mu}_2} , F] \, \bar{\xi}_2 \, , 
   \label{big_AKNS_bidiff}
\ee
where $\xi_1,\xi_2,\bar{\xi}_1,\bar{\xi}_2$ are linearly independent 
Grassmann numbers, forming a basis of $\bigwedge^1(\mathbb{C}^4)$. 
(\ref{bidiff_phi_eq}) now results in all three generating equations, (\ref{AKNS_mixed_hier}), (\ref{AKNS_hier}) and (\ref{nonlin_part_of_ncKP_hier}).
We call the two-sided ideal, generated by the equations, obtained by expansion in terms of the parameters $\mu$ and $\nu$, the ``extended generalized AKNS hierarchy". It should be stressed that it is \emph{not} a hierarchy in the strict sense, since not all the flows mutually commute.

\begin{theorem}
	\label{thm:big_hier}
Let $\mathcal{A}_0$ be an associative algebra and  an $m \times m$ matrix  $\Phi$ over $\mathcal{A}_0$
be a solution of the extended generalized AKNS hierarchy, i.e., (\ref{AKNS_mixed_hier}), (\ref{AKNS_hier}) and (\ref{nonlin_part_of_ncKP_hier}).
Furthermore, let $\theta$ be an $m \times n$ matrix over $\mathcal{A}_0$, solving the linear system
\bez
 \frac{1}{\nu} ( \theta - \theta_{-[\nu]}) = \frac{1}{2} J \theta \Delta + \frac{1}{2} ( J \Phi - \Phi_{-[\nu]} J) \, \theta \, , \qquad
 \frac{1}{\mu} (\theta - \theta_{-[\bar{\mu}]}) \, \Delta  
= - \frac{1}{\mu} (\Phi - \Phi_{-[\bar{\mu}]} ) \, \theta  \, ,   
\eez
and $\eta$ an $n \times m$ matrix over $\mathcal{A}_0$, solving the adjoint linear system
\bez
  \frac{1}{\nu} (\eta_{[\nu]} - \eta ) 
  = -  \frac{1}{2} \eta \, ( J \Phi_{[\nu]} - \Phi J) - \frac{1}{2} \Gamma \eta J \, , \qquad
\Gamma \, \frac{1}{\mu} ( \eta_{[\bar{\mu}]} - \eta) = \eta \,  \frac{1}{\mu} (\Phi_{[\bar{\mu}]} - \Phi) \, ,
\eez
where $\Delta, \Gamma$ are invertible $n \times n$ matrices with constant entries in $\mathcal{A}_0$. 
Moreover, let $\Omega$ be an $n \times n$ matrix solution of the Sylvester equation 
\bez
  \Gamma \, \Omega - \Omega \, \Delta = \eta \, \theta  \, , 
\eez
and the compatible linear differential equations
\bez
\frac{1}{\nu} ( \Omega_{[\nu]} - \Omega ) + \frac{1}{2} \eta J \theta_{[\nu]} = 0 \, , \qquad
\frac{1}{\mu} ( \Omega_{[\bar{\mu}]} - \Omega) \, \Delta +  \frac{1}{\mu} ( \eta_{[\bar{\mu}]} - \eta ) \, \theta_{[\bar{\mu}]} = 0  \, .   
\eez
Then, wherever $\Omega$ is invertible, 
\bez
  \Phi' = \Phi - \theta \, \Omega^{-1} \eta 
\eez
also solves the extended generalized AKNS hierarchy.	
\end{theorem}
\begin{proof}
We extend $\d$ and $\bd$ to $m \times n$, $n \times m$ and $n \times n$ matrices, using a constant $n \times n$ matrix $J_n$ over $\mathcal{A}_0$, 
as in the proof of Theorem~\ref{thm:hier}. Setting
\bez
  && \lambda = \frac{1}{2} J_n \Delta \mathbb{E}_{\nu_1} \, \xi_1 
    + \frac{1}{2} J_n \Delta \mathbb{E}_{\nu_2} \, \xi_2 
    - \frac{1}{2} J_n \mathbb{E}_{\bar{\mu_1}} \, \bar{\xi}_1
    - \frac{1}{2} J_n \mathbb{E}_{\bar{\mu_2}} \, \bar{\xi}_2 \, , \\
  && \kappa = - \frac{1}{2} \Gamma J_n \mathbb{E}_{\nu_1} \, \xi_1 
  - \frac{1}{2} \Gamma J_n \mathbb{E}_{\nu_2} \, \xi_2 
  + \frac{1}{2} J_n \mathbb{E}_{\bar{\mu_1}} \, \bar{\xi}_1
  + \frac{1}{2} J_n \mathbb{E}_{\bar{\mu_2}} \, \bar{\xi}_2 \, , 
\eez	
the equations (2.1) in Theorem~4.1 in \cite{MH23} are satisfied. 
The evaluation of the remaining equations in Corollary~4.2 in  \cite{MH23} is then straightforward.
\end{proof}
	
The linear and adjoint 
linear systems in Theorem~\ref{thm:big_hier} coincide with those in Theorem~\ref{thm:hier}. The whole information about the extended hierarchy is 
already contained in the linear system, or the adjoint linear system, underlying the part of this hierarchy dealt with in Theorem~\ref{thm:hier}. 
The Miura equation (\ref{Miura}) is still given by (\ref{Miura_mixed_hier}).

\begin{remark}
Choosing $J = 2 \, \mathrm{diag}(\boldsymbol{1}_{m_1},0_{m_2})$ with $m_1+m_2=m$ 
in (\ref{AKNS_mixed_hier}), results in the corresponding 
expression in Section~5 of \cite{DMH10AKNS}, where a class of exact solutions has already been obtained, which essentially corresponds to the trivial seed case of the vectorial binary Darboux transformation in Theorem~\ref{thm:big_hier}. The latter is a much more general result.   
\hfill $\Box$
\end{remark}

\section{Miura-dual of the extended generalized AKNS hierarchy}
\label{sec:dual_hier}
Equation (\ref{bidiff_g_eq}), with invertible $g \in \mathrm{Mat}(m,m,\mathcal{A}_0)$ and the bidifferential calculus determined by (\ref{bidiff_mixed_hier}), results in the 
following generating equation of mixed flows,
\be
 \frac{1}{4} \big(
 J g_{-[\bar{\mu}]} J g^{-1} - (g_{-[\bar{\mu}]} J g^{-1})_{-[\nu]} J \big)
 &=& \mu^{-1} \nu^{-1} \left( g_{-[\nu]} g^{-1} - ( g_{-[\nu]} g^{-1} )_{-[\bar{\mu}]} \right) \nonumber \\
 &=& - \mu^{-1} \nu^{-1} \left( (g-g_{-[\nu]}) g^{-1} - \big( (g-g_{-[\nu]}) g^{-1} \big)_{-[\bar{\mu}]} \right)
 \, .  \label{g_mixed_hier}
\ee
To orders $\mu^0 \nu^0$, $\mu^0 \nu^1$, and $\mu^1 \nu^0$, we obtain 
\be
 && (g_{t_1} g^{-1})_{\bar{t}_1} - \frac{1}{4} \,[ g J g^{-1} , J ] = 0  \, , \label{g-mixedflow00} \\
 &&  \big( ( g_{t_2} - g_{t_1 t_1} ) \, g^{-1} \big)_{\bar{t}_1} 
 + \frac{1}{2} (g J g^{-1} J)_{t_1} = 0  \, , \label{g-mixedflow10} \\
 && (g_{t_1} g^{-1})_{\bar{t}_2} - (g_{t_1} g^{-1})_{\bar{t}_1 \bar{t_1}} 
 - \frac{1}{2} [J, g_{\bar{t}_1} J g^{-1} ] = 0 \, .  \label{g-mixedflow01} 
\ee
The first equation is (\ref{g_eq}). 
(\ref{g_mixed_hier}) contains the following two main branches of mixed flows, obtained by taking the limit $\mu \to 0$, respectively $\nu \to 0$,
\be
   \nu^{-1} \big( (g - g_{-[\nu]}) g^{-1} \big)_{\bar{t}_1} 
 &=& -\frac{1}{4} \big( J g J g^{-1} - (g J g^{-1})_{-[\nu]} J \big) \, , \label{g-mixed_branch1} \\
  \mu^{-1} \big( g_{t_1} g^{-1} - (g_{t_1} g^{-1})_{-[\bar{\mu}]} \big) 
 &=& \frac{1}{4} \big[ g_{-[\bar{\mu}]} J g^{-1} , J \big] \, . 
  \label{g-mixed_branch2}
\ee
Choosing $J = 2 \, \mathrm{diag}(\boldsymbol{1}_{m_1}, 0)$ or $J = \mathrm{diag}(\boldsymbol{1}_{m_1},-\boldsymbol{1}_{m_2})$, where $m=m_1+m_2$, we are dealing with (conditional) hierarchies extending the ncKN(-1) system in Section~\ref{subsec:g_eq=ncKN(-1)}.

The Miura transformation (\ref{Miura}) takes the form
\be
   \frac{1}{2} ( J \Phi - \Phi_{-[\nu]} J ) = \nu^{-1} (g - g_{-[\nu]}) \, g^{-1} 
     \, , \qquad
  \mu^{-1} ( \Phi - \Phi_{-[\bar{\mu}]} ) = - \frac{1}{2} g_{-[\bar{\mu}]} J \, g^{-1} \, .   \label{Miura_mixed_hier}
\ee
To order $\mu^0 \nu^0$ this is (\ref{Miura_sys}). 

Next we state a vectorial binary Darboux transformation for (\ref{g_mixed_hier}).

\begin{corollary}
	 \label{cor:g-hier}
Let $\mathcal{A}_0$ be an associative algebra, $J$ an $m \times m$ matrix and  
$\Delta, \Gamma$ invertible $n \times n$ matrices with constant entries in $\mathcal{A}_0$. Let $g$ be an invertible $m \times m$ matrix solution of  (\ref{g_mixed_hier}) and $\theta,\eta$ be $m \times n$, respectively $n \times m$ matrices over $\mathcal{A}_0$, solving the linear and adjoint linear systems (\ref{hier_linsys}) and (\ref{hier_adjlinsys}), now with 
\bez 
  A = \frac{1}{\nu} ( g_{[\nu]} - g ) \, g_{[\nu]}^{-1} \, , \qquad
  \bar{A} = \frac{1}{2} ( J - g J g_{[\bar{\mu}]}^{-1} )  \, .
\eez 
Furthermore, let $\Omega$ be a solution of (\ref{hier_Sylv}) and (\ref{hier_Omega_diff}). Then, wherever $\Omega$ is invertible,  
\bez
   g' = g - \theta \Omega^{-1} \Gamma^{-1} \eta \, g 
\eez 
is a new solution of (\ref{g_mixed_hier}).	
\end{corollary} 
\begin{proof}
This is obtained from Theorem~\ref{thm:hier} via the reduction $\boldsymbol{A} = (\bd g) \, g^{-1}$. 	
\end{proof}
\vspace{.2cm}

With the extended bidifferential calculus (\ref{big_AKNS_bidiff}), (\ref{bidiff_g_eq}) is equivalent to (\ref{g_mixed_hier}), supplemented by
\be
&&  \mu^{-1} \big( J g_{-[\mu]} g^{-1} - (g_{-[\mu]} g^{-1})_{-[\nu]} J \big)
= \nu^{-1} \big( J g_{-[\nu]} g^{-1} - (g_{-[\nu]} g^{-1})_{-[\mu]} J  \big)
\, , \label{genKN} \\
&&  \mu^{-1} \big( g_{-[\bar{\nu}]} J g^{-1} - (g_{-[\bar{\nu}]} J g^{-1})_{-[\bar{\mu}]} \big) 
= \nu^{-1} \big( g_{-[\bar{\mu}]} J g^{-1} - (g_{-[\bar{\mu}]} J  g^{-1})_{-[\bar{\nu}]} \big) \, .   \label{opp_genKN}
\ee 
We call the two-sided ideal, generated by the equations, obtained by expansion in terms of the parameters $\mu$ and $\nu$, the ``extended generalized Kaup-Newell hierarchy". It is not a hierarchy in the strict sense, since not all the flows commute. 
Taking the limit $\mu \to 0$ of (\ref{genKN}) 
and $\nu \to 0$ of (\ref{opp_genKN}), we obtain
\be
  \nu^{-1} \big[ J , g_{-[\nu]} g^{-1} \big]
 &=& - J g_{t_1} g^{-1} + (g_{t_1} g^{-1})_{-[\nu]} J
 \, , \label{genKNa} \\
 (g_{-[\bar{\mu}]} J g^{-1})_{\bar{t}_1}
 &=& \mu^{-1} \big( g J g^{-1} - (g J g^{-1})_{-[\bar{\mu}]} \big) \, .
   \label{opp_genKNa}
\ee
To order $\nu^1$, respectively $\mu^1$, this is
\be
    \big[ J , g_{t_2} g^{-1} \big] = - \big[ J , g_{t_1} (g^{-1})_{t_1} \big] + \{ J , (g_{t_1} g^{-1})_{t_1} \}   \, ,  
     \label{genKN1}
\ee
respectively
\be
 (g J g^{-1})_{\bar{t}_2} = \Big( g J (g^{-1})_{\bar{t}_1} - g_{\bar{t}_1} J g^{-1}
 	\Big)_{\bar{t}_1} \, .
    \label{opp_genKN1}
\ee

\begin{proposition}
(\ref{genKNa}) generates the family of equations 
\bez
   [J , g_{t_{k+1}} g^{-1} ] = - \sum_{j=0}^{k-1}  [J , g_{t_{j+1}} \boldsymbol{s}_{k-j}(\partial) (g^{-1}) ]
      + J \boldsymbol{s}_k(\partial) (g_{t_1} g^{-1}) +  (g_{t_1} g^{-1})_{t_k} J  \qquad
      k = 1,2,\ldots \, .
\eez
\end{proposition}
\begin{proof}
Multiplication of (\ref{genKNa}) by $\nu$ and differentiation with respect to $\nu$ lead to
\bez
     \big[ J  ,  \frac{d}{d \nu} g_{-[\nu]} \, g^{-1} \big] =  - J g_{t_1} g^{-1} + (g_{t_1} g^{-1})_{-[\nu]} J 
     + \nu \,  \frac{d}{d \nu} (g_{t_1} g^{-1})_{-[\nu]} \, J \, ,
\eez
and thus
\bez
    \sum_{i=0}^\infty \big[ J , g_{t_{i+1}} g^{-1}_{[\nu]} \big] \, \nu^i
 = J (g_{t_1} g^{-1})_{[\nu]} - g_{t_1} g^{-1} J + \sum_{i=1}^\infty (g_{t_1} g^{-1} )_{t_i} J \, \nu^i \, .
\eez
Expanding the Miura shifts, using (\ref{Schur_pol}), we get
\bez
    \sum_{k=1}^\infty \Big(  \sum_{j=0}^k \big[ J , g_{t_{j+1}}  \boldsymbol{s}_{k-j}(\partial) (g^{-1}) 
    - J \boldsymbol{s}_k(\partial)(g_{t_1} g^{-1}) - (g_{t_1} g^{-1})_{t_k} J \Big) \, \nu^k \, .
\eez
\end{proof}

\begin{proposition}
\label{prop:opp_genKN}
(\ref{opp_genKNa}) generates the family of equations 
\bez
  (g J g^{-1})_{\bar{t}_k} 
 = P^{(k)}_{\bar{t}_1} \qquad k=2,3,\ldots 
  \, ,
\eez
where 
\bez
  P^{(2)} &=& g J (g^{-1})_{\bar{t}_1} - g_{\bar{t}_1} J g^{-1}  \, , \\
  P^{(k+1)} &=& g J \boldsymbol{s}_k(\bar{\partial})(g^{-1}) - g_{\bar{t}_k} J g^{-1} - \sum_{j=1}^{k-1} g_{\bar{t}_j} J \boldsymbol{s}_{k-j} (\bar{\partial})(g^{-1}) \qquad k = 2,3,\ldots \, .
\eez
\end{proposition}
\begin{proof}
This results from (\ref{opp_genKNa}) via multiplication by $\mu$, followed by differentiation with respect to $\mu$, defining 
$P^{(k)}$ by
\bez
   \sum_{k=0}^\infty P^{(k+1)} \, \mu^k 
 &=& g J g^{-1}_{[\bar{\mu}]} - \sum_{k=1}^\infty g_{\bar{t}_k} J g^{-1}_{[\bar{\mu}]} \, \mu^k \\
 &=& g J g^{-1} + \sum_{k=1}^\infty \big( g J \boldsymbol{s}_k(\bar{\partial})(g^{-1}) - g_{\bar{t}_k} J g^{-1} \big) \, \mu^k 
 - \sum_{k=2}^\infty \sum_{j=1}^{k-1} g_{\bar{t}_j} J \boldsymbol{s}_{k-j} (\bar{\partial})(g^{-1}) \, \mu^k  \, ,
\eez
using (\ref{Schur_pol}).
\end{proof}

From Theorem~3.1 in \cite{MH+Ye26}, the following vectorial binary Darboux transformation is obtained. 

\begin{theorem}
\label{thm:dual_big_hier}
Let $\mathcal{A}_0$ be an associative algebra and an invertible $m \times m$ matrix  $g$ over $\mathcal{A}_0$ a solution of (\ref{g_mixed_hier}), (\ref{genKN}) and (\ref{opp_genKN}). Furthermore, let $\theta$ be an $m \times n$ matrix over 
$\mathcal{A}_0$, solving the linear system
\bez
	\frac{1}{\nu} ( \theta - \theta_{-[\nu]}) = \frac{1}{2} J \theta \Delta + \nu^{-1} ( g - g_{-[\nu]} ) \, g^{-1} \, \theta \, , \qquad
	\frac{1}{\mu} (\theta - \theta_{-[\bar{\mu}]}) \, \Delta  
	= \Big( \frac{1}{2} J - \frac{1}{2} ( J g - g_{-[\bar{\mu}]} J ) \, g^{-1} \Big) \, \theta  \, ,   
\eez
and $\eta$ an $n \times m$ matrix over $\mathcal{A}_0$, solving the adjoint linear system
\bez
	\frac{1}{\nu} (\eta_{[\nu]} - \eta ) 
	= - \frac{1}{\nu} \eta \, ( g_{[\nu]} - g ) \, g_{[\nu]}^{-1} - \frac{1}{2} \Gamma \eta J \, , \qquad
	\Gamma \, \frac{1}{\mu} ( \eta_{[\bar{\mu}]} - \eta) = \eta \, \big( \frac{1}{2} ( J g_{[\bar{\mu}]} - g J) \, g_{[\bar{\mu}]}^{-1} - \frac{1}{2} J \big) \, ,
\eez
where $\Delta, \Gamma$ are invertible $n \times n$ matrices with constant entries in $\mathcal{A}_0$. 
Moreover, let $\Omega$ be an $n \times n$ matrix solution of the Sylvester equation 
\bez
	\Gamma \, \Omega - \Omega \, \Delta = \eta \, \theta  \, , 
\eez
and the compatible linear differential equations
\bez
	\frac{1}{\nu} ( \Omega_{[\nu]} - \Omega ) + \frac{1}{2} \eta J \theta_{[\nu]} = 0 \, , \qquad
	\frac{1}{\mu} ( \Omega_{[\bar{\mu}]} - \Omega) \, \Delta +  \frac{1}{\mu} ( \eta_{[\bar{\mu}]} - \eta ) \, \theta_{[\bar{\mu}]} = 0  \, .   
\eez
Then, wherever $\Omega$ is invertible, 
\bez
	g' = g - \theta \, \Omega^{-1} \Gamma^{-1} \eta \, g 
\eez
also solves (\ref{g_mixed_hier}), (\ref{genKN}) and (\ref{opp_genKN}).	
\hfill $\Box$
\end{theorem}

Results similar to those, which we achieved in Section~\ref{sec:AKNS_hier} for the extended generalized AKNS hierarchy, can be derived for 
its Miura-dual, the extended generalized KN hierarchy, given by 
(\ref{g_mixed_hier}), (\ref{genKN}) and (\ref{opp_genKN}).

\subsection{The first branch of the Miura-dual of the mixed generalized AKNS hierarchy}
Using (\ref{g-mixedflow00}), the second flow (\ref{g-mixedflow10}) of this branch can be converted into 
\be
(g_{t_2}g^{-1})_{\bar{t}_1} = \frac{1}{4} [ gJg^{-1} , \{J , g_{t_1}g^{-1} \} ] \, . 
   \label{g-mixedflow10a}
\ee
(\ref{g-mixedflow00}) and (\ref{g-mixedflow10a}) show a common structure, which extends to the 
whole branch.

\begin{proposition}
The first branch (\ref{g-mixed_branch1}) of the Miura-dual of the mixed generalized AKNS hierarchy 
generates the equations
\be
(g_{t_k} g^{-1})_{\bar{t}_1} = \frac{1}{4} \big[ g J g^{-1} , N^{(k)} \big] \qquad
  k = 1,2, \ldots \, ,  \label{g_1st_branch_eqs}
\ee
where
\bez
\sum_{k=0}^\infty N^{(k+1)}\nu^k = \Big( \boldsymbol{1}_m + \sum_{k=1}^\infty g_{t_k} g^{-1} \nu^k \Big) \, J g_{[\nu]} g^{-1}\, .
\eez
\end{proposition}
\begin{proof}
We multiply (\ref{g-mixed_branch1}) from the left by $g^{-1}_{-[\nu]}$ and from the right by $g$   to get
\bez
(g^{-1} g_{\bar{t}_1})_{-[\nu]} -g^{-1} g_{\bar{t}_1} = \frac{\nu}{4} \big[ g^{-1}_{-[\nu]} J g , J \big] \, .
\eez
Differentiation with respect to the parameter $\nu$ and application of a Miwa shift leads to
\bez
\sum_{k=0}^\infty (g^{-1} g_{\bar{t}_1})_{t_{k+1}} \nu^k 
= \frac{1}{4} \, \Big[ J , \Big(g^{-1} - \sum_{k=0}^\infty (g^{-1})_{t_{k+1}} \nu^{k+1} \Big) J g_{[\nu]} \Big] \, .
\eez
Multipling this from the left by $g$ and from the right by $g^{-1}$, we obtain
\bez
 \sum_{k=0}^\infty (g_{t_{k+1}} g^{-1})_{\bar{t}_1} \nu^k = \frac{1}{4} \, \Big[ g J g^{-1} , \Big( \boldsymbol{1}_m + \sum_{k=1}^\infty  g_{t_k} g^{-1} \nu^k \Big) \, J g_{[\nu]} g^{-1} \Big] 
 = \frac{1}{4} \sum_{k=0}^\infty \big[ g J g^{-1} , N^{(k+1)} \big] \, \nu^k \, .
\eez
\end{proof}	

\begin{remark} 
A compatibility condition for any two of the flows (\ref{g_1st_branch_eqs}) is the vanishing of
\bez (g_{t_k} g^{-1})_{\bar{t}_1t_l} - (g_{t_k} g^{-1})_{t_l\bar{t}_1} 
&=& \big((g_{t_k} g^{-1})_{\bar{t}_1}\big)_{t_l} - \big((g_{t_l} g^{-1})_{\bar{t}_1}\big)_{t_k} - \big[ g_{t_l} g^{-1} , g_{t_k} g^{-1} \big]_{\bar{t}_1} \\
&=& \frac{1}{4} 
\big[ g J g^{-1} \, , \, N^{(k)}_{t_l} -N^{(l)}_{t_k} \big] - \big[ g_{t_l} g^{-1} , g_{t_k} g^{-1} \big]_{\bar{t}_1}  \, ,
\eez
so that the flows do not commute, as also expected from Miura-duality.
In particular, for the first two flows, (\ref{g-mixedflow00}) and (\ref{g-mixedflow10a}), we obtain
\bez
 (g_{t_1} g^{-1})_{\bar{t}_1t_2} - (g_{t_1} g^{-1})_{t_2\bar{t}_1} = \frac{1}{4} 
\big[ g J g^{-1} \, , \,[ J , g_{t_2} g^{-1}] - \{J , g_{t_1t_1} g^{-1} \} + 2 (g_{t_1} g^{-1})^2 J \big] \, ,
\eez
which shows that they are compatible if (\ref{genKN1}) holds.
\hfill $\Box$
\end{remark}

\subsection{The second branch of the Miura-dual of the mixed generalized AKNS hierarchy}
By use of the first flow (\ref{g-mixedflow00}), the second flow (\ref{g-mixedflow01}) of the second branch of mixed flows can be replaced by
\be
  (g_{t_1} g^{-1})_{\bar{t}_2} = 
  \frac{1}{4} \big[ g J (g^{-1})_{\bar{t}_1} - g_{\bar{t}_1} J g^{-1} , J \big] \, . \label{g-mixedflow01a}
\ee  
(\ref{g-mixedflow00}) and (\ref{g-mixedflow01a}) exhibit a common structure, which we now show to extend to the whole branch. 

\begin{proposition}
The second branch (\ref{g-mixed_branch1}) of the Miura-dual of the mixed generalized AKNS hierarchy 
generates the equations
\be
(g_{t_1} g^{-1})_{\bar{t}_k} = \frac{1}{4} \big[ P^{(k)} , J \big] \qquad
  k = 1,2, \ldots \, , \label{g_2nd_branch_eqs}
\ee
with $P^{(1)} = g J g^{-1}$ and $P^{(k)}$, $k>1$ defined in Proposition~\ref{prop:opp_genKN}.
\end{proposition}
\begin{proof}
Differentiation of (\ref{g-mixed_branch1}) with respect to the parameter $\mu$, followed by a Miwa shift, leads to
\bez
  \sum_{k=0}^\infty (g_{t_1} g^{-1})_{\bar{t}_{k+1}} \mu^k 
 = \frac{1}{4} \Big[ g J g^{-1}_{[\bar{\mu}]} - \sum_{k=1}^\infty g_{\bar{t}_k} J g^{-1}_{[\bar{\mu}]} \, \mu^k \, , \, J
\Big]   \, .
\eez
Using the definition of the $P^{(k)}$ (see the first equation in the proof of Proposition~\ref{prop:opp_genKN}), 
finishes the proof.
\end{proof}

\begin{remark}
The flows (\ref{g_2nd_branch_eqs}) do not commute,
\bez
 \big( (g_{t_1} g^{-1})_{\bar{t}_k} \big)_{\bar{t}_l} - \big( (g_{t_1} g^{-1})_{\bar{t}_l} \big)_{\bar{t}_k}
 = \frac{1}{4} \big[ P^{(k)}_{\bar{t}_l} - P^{(l)}_{\bar{t}_k} , J \big] \, .
\eez
In particular,
\bez
  P^{(1)}_{\bar{t}_2} - P^{(2)}_{\bar{t}_1} 
 = (g J g^{-1})_{\bar{t}_2} + \Big( g_{\bar{t}_1} J g^{-1} - g J (g^{-1})_{\bar{t}_1}
 	\Big)_{\bar{t}_1}  \, ,
\eez
which vanishes if (\ref{opp_genKN1}) holds.
\hfill $\Box$
\end{remark}

\begin{remark}
Let $\mathcal{A}$ be the algebra of complex functions of $t_1$ and $\bar{\boldsymbol{t}}$. 
Taking the trace of (\ref{g_2nd_branch_eqs}), 
yields
\bez
   \mathrm{tr}\big(g_{t_1} g^{-1}\big)_{\bar{t}_k} 
  = \mathrm{tr}\big(g_{\bar{t}_k} g^{-1}\big)_{t_1} 
  = 0 \qquad
    k=1,2,\ldots \, , 
\eez
which implies
\be
  \det(g)_{\bar{t}_k t_1} 
  = \big( \det(g) \, \mathrm{tr}(g_{\bar{t}_k} g^{-1}) \big)_{t_1}
  = \det(g)_{t_1} \, \mathrm{tr}\big(g_{\bar{t}_k} g^{-1}\big) \, .
  \label{det(g)_deriv}
\ee
Hence, all the flows (\ref{g_2nd_branch_eqs}) preserve the reduction condition $(\det(g))_{t_1} =0$.
\hfill $\Box$
\end{remark}

\subsubsection{Recovering flows of the negative KN hierarchy in the commutative algebra case} 
Let $\mathcal{A}$ now be the algebra of complex functions of $t_1, \bar{t}_1, \bar{t}_2$, $m=2$ and $J=2 \, \mathcal{P}$, $\mathcal{P} = \mathrm{diag}(1,0)$. Setting constants of integration to zero (which can be achieved by a transformation of $g$), (\ref{g-mixedflow00}) and (\ref{g-mixedflow01a}) imply 
\bez
 (g_{t_1} g^{-1})_{11} = (g_{t_1} g^{-1})_{22} = 0 \, .
\eez
As a consequence, we have
\bez
   g_{t_1} = (g_{t_1} g^{-1}) \, g 
  = \left( \begin{array}{cc} 
   (g_{t_1} g^{-1})_{12} \, g_{21} & (g_{t_1} g^{-1})_{12} \, g_{22}  \\
   (g_{t_1} g^{-1})_{21} \, g_{11} & (g_{t_1} g^{-1})_{21} \, g_{12} \end{array} \right) \, .
\eez
Hence, assuming invertibility of $g_{11}$,
\bez
   (g_{12} g_{11}^{-1})_{t_1} 
  &=& (g_{12 t_1} g_{11} - g_{12} g_{11 t_1}) \, g_{11}^{-2}
  = \big( (g_{t_1} g^{-1})_{12} \, g_{22} \, g_{11}
  - g_{12} \, (g_{t_1} g^{-1})_{12} \, g_{21} \big) \, g_{11}^{-2} \\
  &=& \det(g) \, g_{11}^{-2} \, (g_{t_1} g^{-1})_{12} \,  .
\eez
Since $\mathrm{tr}(g_{t_1} g^{-1}) = 0$, we 
have $\det(g)_{t_1} = 0$ and then, as a consequence of (\ref{det(g)_deriv}), also $\det(g)_{\bar{t}_k} = 0$, $k=1,2,\ldots$. 
We introduce new dependent variables,
\bez
    b = - \frac{2}{\det(g)} \, g_{12} \, g_{11}^{-1} \, , \qquad
    c = g_{11} \, g_{21 \bar{t}_1} - g_{11 \bar{t}_1} g_{21} 
    = g_{11}^2 \, \big( g_{21} g_{11}^{-1} \big)_{\bar{t}_1}  \, .
\eez
Then
\be
    b_{t_1} = - 2 (g_{t_1} g^{-1})_{12} \, g_{11}^{-2} \, .  \label{b_t1}
\ee
The off-diagonal parts of (\ref{g-mixedflow00}) read
\bez
   (g_{t_1} g^{-1})_{12 \bar{t}_1} 
  = \frac{1}{\det(g)} g_{11} \, g_{12} 
  = - \frac{1}{2} b \, g_{11}^2 \, , \qquad
    (g_{t_1} g^{-1})_{21 \bar{t}_1}
    = \frac{1}{\det(g)} g_{21} \, g_{22} \, .
\eez
Hence
\be
  b_{t_1 \bar{t}_1} = b - 2 g_{11 \bar{t}_1} g_{11}^{-1} \, b_{t_1}  \label{b_eq}
\ee
and
\bez
  c_{t_1} 
  &=& 2 g_{11} g_{11 t_1} ( g_{21} g_{11}^{-1})_{\bar{t}_1} 
  + g_{11}^2 ( g_{21} g_{11}^{-1} )_{t_1 \bar{t}_1} \\
  &=& 2 g_{11} (g_{t_1} g^{-1})_{12} \, g_{21} \, ( g_{21} g_{11}^{-1})_{\bar{t}_1} 
  + g_{11}^2 \big( g_{21 t_1} g_{11}^{-1} - g_{21} g_{11}^{-2} g_{11 t_1} \big)_{\bar{t}_1} \\
  &=& 2 g_{11} g_{21} \, (g_{t_1} g^{-1})_{12} \, ( g_{21} g_{11}^{-1})_{\bar{t}_1} 
  + g_{11}^2 \big( (g_{t_1} g^{-1})_{21} -  (g_{21} g_{11}^{-1})^2 \, (g_{t_1} g^{-1})_{12} \big)_{\bar{t}_1} \\
  &=& 2 g_{11} g_{21} \, (g_{t_1} g^{-1})_{12} \, ( g_{21} g_{11}^{-1})_{\bar{t}_1} 
  + \frac{g_{11} g_{21}}{\det(g)} \big( g_{11} g_{22} -  g_{12} g_{21} \big) - 2 g_{11} g_{21} (g_{21} g_{11}^{-1})_{\bar{t}_1} (g_{t_1} g^{-1})_{12}  \\
  &=& g_{11} g_{21} \, , 
\eez
which leads to
\be
  c_{t_1 \bar{t}_1} = g_{11 \bar{t}_1} \, g_{21}
  + g_{11}^2 (g_{21} g_{11}^{-1})_{\bar{t}_1} 
  - g_{11}^2 g_{21} (g_{11}^{-1})_{\bar{t}_1}
  = c + 2 g_{11 \bar{t}_1} g_{11}^{-1} \, c_{t_1} \, . 
   \label{c_eq}
\ee
Noting that
\be
   g_{11 t_1} g_{11}^{-1} = (g_{t_1} g^{-1})_{12} \, g_{21} g_{11}^{-1} = - \frac{1}{2} b_{t_1} c_{t_1} 
    \label{g_11_expr->bt1ct1}
\ee
and 
\bez
  ( g_{11 \bar{t}_1} g_{11}^{-1} )_{t_1} 
  = ( g_{11 t_1} g_{11}^{-1} )_{\bar{t}_1} 
  = - \frac{1}{2} ( b_{t_1} c_{t_1} )_{\bar{t}_1} 
  = - \frac{1}{2} (b_{t_1\bar{t}_1} c_{t_1} + b_{t_1} c_{t_1\bar{t}_1} ) 
  = - \frac{1}{2} ( b c )_{t_1} \, , 
\eez
using (\ref{b_eq}) and (\ref{c_eq}), we find
\be
   b_{t_1 \bar{t}_1} = b + a \, b_{t_1} \, \qquad
   c_{t_1 \bar{t}_1} = c - a \, c_{t_1} \, , 
     \label{b,c_eqs}
\ee
where $a_{t_1} = ( b \, c )_{t_1}$. Up to differences in notation, this is the first negative KN flow in \cite{Yang+Zeng07}. 

\begin{remark}
In Section~\ref{subsec:g_eq=ncKN(-1)}, we already derived a similar system from (\ref{g-mixedflow00}), using different dependent variables and $x = \bar{t}_1$, $t = t_1$, so that $\bar{t}_1$ cannot be regarded as the ``time" variable of the first negative flow. Comparison with (\ref{b,c_eqs}) shows that the independent variables are exchanged. 
\hfill $\Box$    
\end{remark}

Let us now turn to the second flow (\ref{g-mixedflow01a}) of the second branch of the mixed generalized KN hierarchy. Its off-diagonal parts are
\bez
  (g_{t_1} g^{-1})_{12 \bar{t}_2}
  &=& \frac{1}{\det(g)} \big( g_{11} g_{12 \bar{t}_1} - g_{11 \bar{t}_1} g_{12} \big) 
  = \frac{1}{\det(g)} \, g_{11}^2 \, (g_{12} g_{11}^{-1})_{\bar{t}_1} 
  = - \frac{1}{2} \, g_{11}^2 \, b_{\bar{t}_1} \, , \\
  (g_{t_1} g^{-1})_{21 \bar{t}_2}
  &=& g_{21} g_{22 \bar{t}_1} - g_{21 \bar{t}_1} g_{22} \, .
\eez
Using (\ref{b_t1}), the first equation becomes
\be 
   b_{t_1 \bar{t}_2} = b_{\bar{t}_1} - 2 g_{11 \bar{t}_2} g_{11}^{-1} \, b_{t_1} \, .\label{b_eq2}
\ee 
We will also use (\ref{opp_genKN1}) and write it in the form
\bez
(g_{\bar{t}_2} + g_{\bar{t}_1\bar{t}_1}) \, \mathcal{P} = g \mathcal{P} \, \big( (g^{-1})_{\bar{t}_1\bar{t}_1} - (g^{-1})_{\bar{t}_2} \big) \, g \, .
\eez
Multiplying its $11$-component by $g_{21}$ and its $21$-component by $g_{11}$, and taking the difference, leads to 
\bez
 g_{11\bar{t}_2} g_{21} - g_{11} g_{21\bar{t}_2} = g_{11} g_{21\bar{t}_1\bar{t}_1} - g_{11\bar{t}_1\bar{t}_1} g_{21}
  = c_{\bar{t}_1} \, .
\eez
With its help, we obtain
 \be 
 c_{t_1\bar{t}_2} = g_{11\bar{t}_2} g_{21} + g_{11} g_{21\bar{t}_2} = 
 2 g_{11\bar{t}_2} g_{21} - c_{\bar{t}_{1}} = - c_{\bar{t}_1} + 2 g_{11\bar{t}_2}g_{11}^{-1}c_{t_1} \, .\label{c_eq2}
 \ee 
 Using (\ref{g_11_expr->bt1ct1}), and then (\ref{b_eq2}) and (\ref{c_eq2}), we find
\bez
   ( g_{11 \bar{t}_2} g_{11}^{-1} )_{t_1} 
  = ( g_{11 t_1} g_{11}^{-1} )_{\bar{t}_2} 
  = - \frac{1}{2} ( b_{t_1} c_{t_1} )_{\bar{t}_2} 
  = - \frac{1}{2} (b_{\bar{t}_1} c_{t_1} - b_{t_1} c_{\bar{t}_1} ) \, , 
\eez
(\ref{b_eq2}) and (\ref{c_eq2}) now take the form
\bez
 b_{t_1\bar{t}_2}=b_{\bar{t}_1}+\tilde{a} \,b_{t_1}\, ,\qquad c_{t_1\bar{t}_2}=-c_{\bar{t}_1}-\tilde{a}\,c_{t_1}\, ,
\eez
where $\tilde{a}_{t_1}=b_{\bar{t}_1}c_{t_1}-b_{t_1}c_{\bar{t}_1}$, which is the second negative KN flow in \cite{Yang+Zeng07} (up to differences in notation).

\section{Conclusions}
\label{sec:conclusion}
The first part of this work has been devoted to the 
complex conjugation reduction of the scalar AKNS(-1) system, i.e., the CCD equations, as a concrete and guiding example for the exploitation of a vectorial Darboux transformation. This extends the analysis of the focusing case ($\epsilon=1$) in \cite{MH23}. Whereas, in the latter case, regular solutions prevail, in the defocusing case ($\epsilon=-1$) there is evidence that solutions generically have singularities. But a class of regular dark solitons exists, previously obtained in \cite{FLZ16} via the classical iterative Darboux transformation method and by taking a certain limit of the resulting singular solutions. We obtained this class directly. Of particular interest is here the fact that these solutions correspond to spectral data, for which the Lyapunov equation is degenerate in the sense that the spectrum condition is \emph{not} satisfied. They thus evade the usual iterative Darboux transformation method, which throughout assumes that the spectrum condition holds.  

We restricted our considerations to the trivial and the plane wave seed 
solution. In \cite{Chang+Zhaq25} the classical (iterative) Darboux transformation has been applied with a seed, which is a Jacobi elliptic function solution of the CCD equation, generalizing the plane wave solution. 
Of course, also this case can be explored using the vectorial Darboux transformation in Corollary~\ref{cor:CCD_vDT}. 

We also considered a noncommutative version of the AKNS(-1) system, i.e., the generalized CID equations. This includes, in particular, 2- and 4-component vector versions of the CCD and Konno-Oono systems, by use of the algebra of quaternions, respectively biquaternions. We derived corresponding vectorial Darboux transformations. 

Moreover, we extended the main results to a hierarchy, containing the ncAKNS(-1) system as one of its members, 
for a special choice of the constant matrix $J$. Choosing  $J$ different from the standard, leads to different integrable hierarchies. This has still to be explored more comprehensively (also see Appendices~\ref{app:phi_eq_m=2_J_Jordan} and \ref{app:m=3_example}). 

The extended generalized AKNS hierarchy in Section~\ref{subsec:bidiff_big_hier} (also see \cite{DMH10AKNS}) consists of the ``positive" flows generated by (\ref{AKNS_hier}), only involving derivatives with respect to $t_1,t_2,\ldots$, another hierarchy generated by (\ref{nonlin_part_of_ncKP_hier}), only involving derivatives with respect to $\bar{t}_1,\bar{t}_2,\ldots$, and the ``mixed hierarchy" obtained from 
(\ref{AKNS_mixed_hier}), where derivatives 
with respect to independent variables from both sets appear. What is called a ``negative flow" in the literature is a (consequence of a) mixed flow in the present framework. More precisely, such flows are obtained, in the commutative algebra setting, and with the standard choice of $J$, from  
members of a certain branch (conditional subhierarchy) of the mixed hierarchy. But there is an independent branch, also extending the AKNS(-1) flow to a conditional subhierarchy. The mixed flows do not form a hierarchy in the strict sense, since the flows do not commute.

The generalization (\ref{genAKNS(-1)}) of the AKNS(-1) flow is invariant under $J \mapsto J + 
c \, \boldsymbol{1}$, with $c$ in the center of the algebra $\mathcal{A}$, whereas other hierarchy equations are not. As a consequence, it possesses different extensions to ``hierarchies". 
 
All integrable equations dealt with in the present work are realizations of the ``abstract" equations (\ref{bidiff_phi_eq}) or (\ref{bidiff_g_eq}) in bidifferential calculus. Since the latter admit a vectorial binary Darboux transformation (which has a simple proof in this abstract framework), 
the former inherit such a solution generating method. Only in case of a (further) reduction, some more work is required, since one has to impose a suitable restriction on the binary Darboux transformation such that it preserves the reduction. Of course, a vectorial Darboux transformation for an integrable system can certainly also be obtained, with some individual efforts, in a different way, see e.g. \cite{Manas96} for the NLS equation. But the efficiency of bidifferential calculus is striking, in our opinion. 

The extended generalized AKNS hierarchy had already been obtained in \cite{DMH10AKNS}. But only the present work revealed its rich and, in particular, nontrivial compatibility structure. 
Let us recall the origin of the ``opposite" of the generalized AKNS hierarchy, which is the nonlinear part of the potential ncKP hierarchy, in bidifferential calculus \cite{DMH10AKNS}. Dropping all summands involving a bar in (\ref{big_AKNS_bidiff}), with the resulting reduced bidifferential calculus, (\ref{bidiff_phi_eq}) now only yields the generalized AKNS hierarchy. Then, by exchanging $\d$ and $\bar{\d}$ in (\ref{bidiff_phi_eq}) and replacing the independent variables by a new set (here indicated by a bar over the variables), a bidifferential calculus formulation of the nonlinear part of the potential ncKP hierarchy is obtained. (\ref{big_AKNS_bidiff}) is then simply the combination of the two bidifferential calculi, which automatically leads to more, namely the additional ``mixed hierarchy". In the present work, we took a different route, 
concentrating on negative AKNS flows, respectively their generalization to 
what we call ``mixed flows". The generalized AKNS hierarchy and its opposite then essentially emerge as compatibility conditions.

An important new insight is that some ``hierarchies", originally obtained in \cite{DMH10AKNS}, are \emph{not} strict hierarchies, since flows do not commute, in general. 
In case of a (strict) integrable hierarchy, each of its equations possesses a Lax pair. Summing all these Lax pairs  into a formal power series, using powers of an indeterminate, 
we obtain a Lax pair for the whole hierarchy. An example is the generalized AKNS (or KN) hierarchy. 
In contrast, the extended generalized AKNS (or KN) hierarchy is an infinite system of equations, which possesses a Lax pair. But not all of its equations admit a Lax pair, some of them only possess a \emph{conditional} Lax pair. 
The method proposed in \cite{DMH10AKNS}, intended to treat whole hierarchies within the bidifferential calculus framework, thus actually goes far beyond! We expect that also other integrable hierarchies admit a corresponding extension. 

Given two PDEs in evolutionary form, it is easy to elaborate the corresponding compatibility condition. If the latter is satisfied, then we know that solutions of one equation can be extended to common solutions.
The non-local mixed equations in the present work are not evolution equations and the partial compatibility conditions, we worked out, do not allow such a conlusion. This is where our vectorial binary Darboux transformation theorem, obtained via bidifferential calculus,  comes into play. It guarantees the existence of an infinite set of common solutions of arbitrary complexity, generated from solutions of linear equations.

There are further integrability features, beside a vectorial Darboux transformation, arising from 
a bidifferential calculus representation of an integrable system (or hierarchy), in particular a construction of an infinite tower of conservation laws \cite{DMH00a}. This has not yet been elaborated for the extended generalized AKNS hierarchy and its Miura-dual.

\makeatletter
\newcommand\appendix@section[1]{
	\refstepcounter{section}
	\orig@section*{\@Alph\c@section. #1}
	\addcontentsline{toc}{section}{\@Alph\c@section. #1}
}
\let\orig@section\section
\g@addto@macro\appendix{\let\section\appendix@section}
\makeatother

\renewcommand{\theequation}{\thesection.\arabic{equation}}

\begin{appendix}

\section{Traveling waves of an extension of (\ref{CCD})}
\label{app:CCD_beyond_integrability}
Allowing $a$ to be complex, (\ref{CCD}) is equivalent to the third-order nonlinear PDE
\bez
	\left( \frac{f_{xt}}{f} \right)_t + 2 \, \epsilon \, (f^\ast f)_x  = 0 \, .   
\eez
Assuming $f(x,t)=f(x-v t)$, with a real constant $v$, this
becomes the second order nonlinear ODE
\bez
	f'' + \frac{2 \epsilon}{v^2} \, f^2 f^\ast - k \, f = 0 \, ,
\eez
with a complex constant $k$. Here (and only in this appendix) a prime indicates a derivative with respect to $x-v t$. Decomposing $f$ into real and imaginary parts, $f = f_0 + \mathrm{i} \, f_1$, and $k$ correspondingly, this becomes 
the coupled nonlinear ODE system 
\bez
	f_0'' + \frac{2 \epsilon}{v^2} \, (f_0^2+f_1^2) \, f_0 
	- k_0 f_0 + k_1 f_1 = 0 \, , \qquad
	f_1'' + \frac{2 \epsilon}{v^2} \, (f_0^2+f_1^2) \, f_1 
	- k_0 \, f_1 - k_1 f_0 = 0 \, ,
\eez
which implies
\bez
	W(f_0,f_1)' = 2 k_1 \, (f_0^2 + f_1^2)  \, ,
\eez
where $W(f_0,f_1) = f_0 f_1' - f_0' f_1$ is a Wronskian.  
If $k_1 = \mathrm{Im}(k) = 0$, the ODE system admits the reduction $f_1 = \kappa \, f_0$, $\kappa \in \mathbb{R}$, to a single equation, which can be solved in terms of Jacobi elliptic functions \cite{MH23} (also see \cite{LZL11}).
If $k_1 \neq 0$, the functions $f_0$ and $f_1$ must be linearly independent. Not a single non-zero exact solution 
is known in this case, to the best of our knowledge.

\section{Generalized AKNS(-1) system with $m=2$ and $J$ a Jordan block with eigenvalue $0$}	
\label{app:phi_eq_m=2_J_Jordan}
Let $m=2$, $\mathcal{A}$ the algebra of functions on $\mathbb{R}^2$ 
with values in a unital associative algebra, 
\bez
     J = \left( \begin{array}{cc} 0 & 0 \\ \boldsymbol{1} & 0 \end{array} \right) \, ,
\eez 	
and we decompose $\phi$ as in (\ref{phi_decomp}). 
The first mixed generalized AKNS hierarchy equation (\ref{genAKNS(-1)}), which is (\ref{00-flow}), becomes the noncommutative Riccati equation
\bez
  \big( f_{t_1} + \frac{1}{2} f^2 \big)_{\bar{t}_1} = 0 
\eez  
together with the linear equations
\bez
&&  (p+\tilde{p})_{t_1\bar{t}_1} 
    + \frac{1}{2} \{ f_{\bar{t}_1} , p+\tilde{p} \} 
    + \frac{1}{2} [f,(p-\tilde{p})_{\bar{t}_1}] = 0 
          \, , \qquad 
 \big( (p-\tilde{p})_{t_1} + \frac{1}{2} [f,p+\tilde{p}] \, \big)_{\bar{t}_1} = 0 \, , \nonumber \\
&&  u_{t_1\bar{t}_1} + \frac{1}{2} \big( f - 
 \{ f , u_{\bar{t}_1} \} - (p + \tilde{p}) \, p_{\bar{t}_1}
 - \tilde{p}_{\bar{t}_1} (p + \tilde{p}) \big) = 0 \, .
\eez	
The first generalized AKNS hierarchy equation (\ref{ncAKNS(+1)}) takes the form
\bez
  (f_{t_1} + \frac{1}{2} f^2)_{t_1} = 0 \, , \qquad f_{t_2} = 0 \, , \qquad
  (p+\tilde{p})_{t_2} - (p-\tilde{p})_{t_1t_1} + p_{t_1} f - f \, \tilde{p}_{t_1} + [p+\tilde{p},f_{t_1}] = 0 \, ,  
\eez
where $u$ does not appear and there is no evolution equation for $p-\tilde{p}$. The compatibility condition $(p+\tilde{p})_{t_2t_1\bar{t}_1} = (p+\tilde{p})_{t_1\bar{t}_1t_2}$ 
is indeed satisfied.

\section{Proof that the solution (\ref{pw_n=2_Jordan_imag_gamma_solution}) generically has singularities}
\label{app:pw_n=2_Jordan(2)}

\begin{proposition}
	Let $4|C|^2 > (\beta+k)^2$. If $a_1 \neq 0$ and either $c_0 \neq 0$, or $c_0=0$ and $c_1 \neq 0$, then
	$f$, given by (\ref{pw_n=2_Jordan_imag_gamma_solution}), has singularities.
\end{proposition}
\begin{proof}
Using expressions from part (2) of Example~\ref{ex:pw_2x2Jordan}, we have
\bez
	\det(\Omega) &=&
	\frac{|a_1|^4 |C|^2}{64 r^6} e^{4 \theta} + \Big( \frac{2 c_0 |a_1|^2}{r} \rho^2 - \frac{1}{2 r^3} \big(c_0 \, (|a_1|^2 \tilde{\gamma} + 4 \mathrm{i} r^2 \, \mathrm{Im}(a_1 a_2^\ast)) + 2 \mathrm{i} c_1 |a_1|^2 r^2 \big) \, \rho \\
	&& - \frac{c_0 |a_1|^2}{4 r^2} \big( \frac{\mathrm{i} \alpha}{\gamma^3}
	(2 \gamma \tilde{\gamma} + \mathrm{i} \gamma \beta - 8 r^2) \, x + t \big) + \frac{1}{r^3} \mathrm{Re}\big( a_1 a_2^\ast (z_1 r^2 - \frac{1}{2} c_0 r + \frac{1}{4} c_0 \tilde{\gamma}) \big) \\
	&& - \frac{1}{8 r^5} \big( |a_1|^2 (4 c_2 r^4 
	- 2 r^3 \, \mathrm{Re}(z_1) - \mathrm{i} c_1 r^2 \tilde{\gamma} + c_0 |C|^2) + 8 c_0 |a_2|^2 r^4 \big) \Big) \, e^{2 \theta} + \frac{c_0^3 \, |C|^2}{|a_1|^2 r^3} e^{-2 \theta} \\
	&& + 8 c_0^2 \, \rho^2 - 4 \mathrm{i} c_0 
	\big( \mathrm{Im}(z_1) +\frac{2 c_0\mathrm{Im}(a_1 a_2^\ast)}{|a_1|^2} \big) \, \rho
	+ \frac{c_0^2}{r} \big( \frac{\mathrm{i} \alpha}{\gamma^3}
	(2 \gamma \tilde{\gamma} + \mathrm{i} \gamma \beta - 8 r^2) \, x + t \big) \\
	&&	+ 2 c_0 c_2 - \frac{c_0^2 \, |C|^2}{4 r^4} - |z_1|^2 \, .
\eez
Hence,
\bez
	\det(\Omega)\sim \frac{|a_1|^4 |C|^2}{64 \, r^6} \, e^{4 \theta} > 0 \qquad \mbox{as} \quad \theta \to \infty \, .
\eez
Furthermore,
\bez
	\det(\Omega) \sim \frac{c_0^3 \, |C|^2}{|a_1|^2 \, r^3} \, e^{-2 \theta} \qquad \mbox{as} \quad \theta \to -\infty \, ,
\eez
which is negative if $c_0/r<0$. In this case, by continuity, $\det(\Omega)$ has a zero and the generated solution therefore has singularities. If $c_0/r>0$, we find 
\bez
	\det(\Omega) \sim -2 \, (4 c_0^2 + \frac{c_0 |a_1|^2}{r}) \, |\rho|^2 < 0 \qquad \mbox{as} \quad t \to \pm \infty 
\eez
on the line $t = \alpha x/k$, where $\theta = 0$, and $\det(\Omega)$ thus has a zero. 
If $c_0=0$, we have
\bez
	\lim_{\theta \to -\infty} \det(\Omega) = - c_1^2 \, ,
\eez 
which is negative if $c_1 \neq 0$, in which case $\det(\Omega)$ also has a zero and $f$ therefore has singularities.
\end{proof}

\section{The first few linear systems of the mixed generalized AKNS hierarchy}
\label{app:Lax_pairs}
Expansion of (\ref{hier_linsys}) with (\ref{phi-hier_A,barA}) leads, 
to the respective order in the parameters $\nu,\mu$, to
\be
\nu^0: && \theta_{t_1} = \frac{1}{2}J \theta \Delta + \frac{1}{2}[J,\Phi] \, \theta \, , \label{ls_t1} \\
\mu^0: &&   \theta_{\bar{t}_1} \Delta = - \Phi_{\bar{t}_1} \, \theta \, , \label{ls_bt1} \\ 
\nu^1: && \theta_{t_2} = \theta_{t_1t_1} + \Phi_{t_1} J \theta \, , \nonumber \\
\mu^1: && (\theta_{\bar{t}_2} - \theta_{\bar{t}_1 \bar{t}_1} ) \, \Delta 
= - (\Phi_{\bar{t}_2} - \Phi_{\bar{t}_1 \bar{t}_1}) \, \theta \, .
\nonumber
\ee
The first two equations constitute a Lax pair for (\ref{00-flow}).\footnote{Up to differences in notation, and with $\Delta$ replaced by $\lambda^{-1}$, with a parameter $\lambda$, this is the Lax pair in equations (18)-(21) in \cite{Kaku+Konno96}.} 
Using them in the last two equations, they can be replaced by
\be
\theta_{t_2} &=& \frac{1}{4}J^2 \theta \Delta^2+\frac{1}{4}[J^2,\Phi] \, \theta \Delta + \frac{1}{2} \lbrace J,\Phi_{t_1}\rbrace \, \theta + \frac{1}{4} [J,\Phi]^2 \, \theta \, , 
\label{ls_t2} \\
\theta_{\bar{t}_2} \, \Delta &=& (\Phi_{\bar{t}_1})^2 \, \theta \Delta^{-1} - \Phi_{\bar{t}_2} \theta \, , \label{ls_bt2}
\ee
assuming invertibility of $\Delta$. (\ref{ls_t1}) and (\ref{ls_t2}) is a Lax pair for (\ref{ncAKNS(+1)}), and (\ref{ls_bt1}) and (\ref{ls_bt2}) a Lax pair for (\ref{nlncKP1}). In contrast, (\ref{ls_t1}) and (\ref{ls_bt2}),
respectively (\ref{ls_bt1}) and (\ref{ls_t2}), are \emph{conditional} Lax pairs for (\ref{10-flow}), respectively (\ref{01-flow}). Their compatibility condition is (\ref{10-flow}), respectively (\ref{01-flow}), only under the condition that (\ref{00-flow}) holds.

\section{The generalized AKNS hierarchy}
\label{app:ncAKNS_eqs}	
Taking $\mu \to 0$ in (\ref{AKNS_hier}), we obtain
\be
(J \Phi - \Phi_{-[\nu]} J)_{t_1} = \nu^{-1} \big( [J , \Phi] - [J , \Phi]_{-[\nu]} \big) 
+ \frac{1}{2} [J , \Phi]_{-[\nu]} (J \Phi - \Phi_{-[\nu]} J) 
- \frac{1}{2} (J \Phi - \Phi_{-[\nu]} J) \, [J , \Phi]  \, .
   \label{genAKNS_mu->0}
\ee
To order $\nu$ we get (\ref{ncAKNS(+1)}). To order
$\nu^2$ and $\nu^3$, respectively, we obtain
\be
&& [J , \Phi_{t_3}] - \frac{3}{2} J \, \Phi_{t_1t_2}
 + \frac{1}{2} J \, \Phi_{t_1t_1t_1} 
 + \Phi_{t_1t_1t_1} J 
 + \frac{3}{4} [J,\Phi] \, (\Phi_{t_2}-\Phi_{t_1t_1}) J \nonumber \\
&& \qquad - \frac{3}{4} J (\Phi_{t_2}-\Phi_{t_1t_1}) \, [J,\Phi]
- \frac{3}{2} [J,\Phi_{t_1}] \, \Phi_{t_1} J = 0 \, ,
  \label{ncAKNS(+2)} \\
&& [J,\Phi_{t_4}] - \frac{4}{3} J \Phi_{t_1t_3}  - \frac{1}{2} [J,\Phi_{t_2t_2}] + \{ J, \Phi_{t_1t_1t_2} \} - \frac{1}{6} J \Phi_{t_1t_1t_1t_1}
- \frac{1}{2} \Phi_{t_1t_1t_1t_1} J \nonumber  \\
&& \qquad + \frac{2}{3} \big( [J,\Phi] \, \Phi_{t_3} J - J \Phi_{t_3} [J,\Phi] \big)
- \big( [J,\Phi] \, \Phi_{t_1} J \big)_{t_2} 
- [J,\Phi_{t_1}] \, \Phi_{t_2} J + J \Phi_{t_1t_2} [J,\Phi] \nonumber \\
&& \qquad + \frac{1}{3} \big( [J,\Phi] \, \Phi_{t_1t_1t_1} J - J \Phi_{t_1t_1t_1} [J,\Phi] \big) 
+ \big( [J,\Phi_{t_1}] \, \Phi_{t_1} J \big)_{t_1} = 0 \, .
  \label{ncAKNS(+3)} 
\ee
We are used to be able to eliminate certain partial derivatives in a hierarchy equation by use of lower order hierarchy equations. But here, for example, it is not possible to eliminate the derivatives with respect
to $t_2$ in (\ref{ncAKNS(+2)}) by use of (\ref{ncAKNS(+1)}).
Using the latter, (\ref{ncAKNS(+2)}) can be 
written in the zero curvature form 
\bez
    L_{t_3} - M^{(3)}_{t_1} + [L,M^{(3)}] = 0 \, ,
\eez 
with $L = \frac{1}{2} [J,\Phi]$ and $M^{(3)}$ given in 
(\ref{M^{(3)}}). This extends to
\be
    L_{t_k} - M^{(k)}_{t_1} + [L,M^{(k)}] = 0 
    \qquad k=1,2,\ldots \, , \label{AKNS-hier_L,M_series}
\ee
according to a general result formulated in the next proposition (recall that $M^{(1)}=L$). We note that the generalized AKNS hierarchy, generated by (\ref{AKNS_hier}), can be expressed as
\be
   K(\nu)_{-[\mu]} \, K(\mu) = K(\mu)_{-[\nu]} \, K(\nu) 
\, ,     \label{AKNS-hier_K}
\ee
with $K$ given by (\ref{K}), and (\ref{genAKNS_mu->0}) 
takes the form
\be
    K_{t_1} = L_{-[\nu]} K(\nu) - K(\nu) \, L  \, . \label{K_t1}
\ee

\begin{proposition}
\label{prop:AKNS_zero_curv}	
The generating formula (\ref{AKNS_hier}) for the generalized AKNS hierarchy implies the zero curvature equations
\bez
	M^{(i)}_{t_j} - M^{(j)}_{t_i} + [M^{(i)},M^{(j)} ] = 0
	\qquad i,j = 1,2,\ldots  \, ,
\eez
with $M^{(i)}$ defined in (\ref{K->Ms}).
This shows that the generalized AKNS flows commute.
\end{proposition}
\begin{proof}
Differentiation of (\ref{AKNS-hier_K}) with respect to the parameter $\mu$ leads to
\bez
	\frac{d}{d\mu} K(\nu)_{-[\mu]} + K(\nu)_{-[\mu]} \,  \frac{dK(\mu)}{d\mu} \, K(\mu)^{-1} &=& \big( \frac{d}{d\mu} K(\mu)_{-[\nu]} \big) \, K(\nu) \, K(\mu)^{-1} \\
	&=& \Big( \frac{dK(\mu)}{d\mu}  
	\, K(\mu)^{-1} \Big)_{-[\nu]} \, K(\nu)_{-[\mu]} \, ,
\eez
where we used (\ref{AKNS-hier_K}) again in the last step. 
With the help of 
\bez
	\frac{d}{d\mu} K(\nu)_{-[\mu]} = -\sum_{k=0}^\infty \big(K(\nu)_{t_{k+1}}\big)_{-[\mu]}\,\mu^k \, ,\qquad
	\frac{dK(\mu)}{d\mu} \, K(\mu)^{-1} = - \sum_{k=0}^\infty M^{(k+1)}_{-[\mu]} \, \mu^k 
\eez
(cf. the proof of Proposition~\ref{prop:1stbranch_M}), and 
a Miwa shift $[\mu]$, we obtain
\bez
	K(\nu)_{t_{k+1}} = M^{(k+1)}_{-[\nu]} \, K(\nu) - K(\nu) \, M^{(k+1)} \qquad k=0,1,2, \ldots \, .
\eez
Thus
\bez
  \big(\frac{d}{d\nu} K(\nu)\,K(\nu)^{-1}\big)_{t_{k+1}} &=& \frac{d}{d\nu} M^{(k+1)}_{-[\nu]} + \big[ M^{(k+1)}_{-[\nu]} \, , \, \frac{dK(\nu)}{d\nu} \, K(\nu)^{-1} \big] \\
  &=& -\sum_{l=0}^\infty\big(M^{(k+1)}_{t_{l+1}}\big)_{-[\nu]} \, \nu^l + \big[ M^{(k+1)}_{-[\nu]} \, , \, \frac{dK(\nu)}{d\nu} \, K(\nu)^{-1} \big] \, ,
\eez
which, after a Miwa shift $[\nu]$, implies  
\bez
 \sum_{l=0}^\infty \big( M^{(l+1)}_{t_{k+1}} 
 - M^{(k+1)}_{t_{l+1}} - \big[ M^{(k+1)} \, , \, M^{(l+1)} \big] \big) \, \nu^l = 0 \qquad k,l=0,1,2, \ldots \, ,
\eez
and thus the statement of the proposition.
\end{proof}	
 \vspace{.2cm} 

\subsection{Recovering positive AKNS flows}
In the commutative algebra case, with the decomposition (\ref{phi_decomp}) and the choice $J = 2 \, \mathrm{diag}(1,0)$, (\ref{ncAKNS(+1)}) becomes the \emph{nonlinear Schr\"odinger} (NLS) system\footnote{More precisely, (\ref{NLS}) is the NLS system if $t_2$ is imaginary.}
\be
   f_{t_2} - f_{t_1t_1} - 2 p_{t_1} f = 0 \, , \qquad
   u_{t_2} + u_{t_1t_1} + 2 p_{t_1} u = 0 \, , \qquad
   (p_{t_1} - f u)_{t_1} = 0 \, .   \label{NLS}
\ee
We note that this implies
\bez
 (p_{t_2} + f u_{t_1} - f_{t_1} u)_{t_1t_1} = 0 \, .
\eez

Correspondingly, (\ref{ncAKNS(+2)}) leads to
\be
 && f_{t_3} - f_{t_1t_1t_1} - \frac{3}{2} f \, (f u)_{t_1} 
  - \frac{3}{2} p_{t_2} f - 3 p_{t_1} f_{t_1} = 0 \, , \nonumber \\
  && u_{t_3} - u_{t_1t_1t_1} - \frac{3}{2} u \, (f u)_{t_1} 
  + \frac{3}{2} p_{t_2} u - 3 p_{t_1} u_{t_1} = 0 \, , \nonumber \\
  && (p_{t_2} + f u_{t_1} - f_{t_1} u)_{t_1} = 0 \, , 
      \label{AKNS+2}
\ee
after use of (\ref{NLS}). Setting ``constants" of integration 
(over $t_1$) to zero, we have 
\be
   p_{t_1} = f u \, , \qquad 
   p_{t_2} = f_{t_1} u - f u_{t_1} \, . \label{AKNS_p_t1,p_t2}
\ee
Then the last system reduces to the \emph{modified Korteweg-deVries} (mKdV) system
\bez
   f_{t_3} - f_{t_1t_1t_1} - 3 (f^2)_{t_1} \, u = 0 \, , \qquad
   u_{t_3} - u_{t_1t_1t_1} - 3 (u^2)_{t_1} \, f = 0 \, .    
\eez 

(\ref{ncAKNS(+3)}) leads to
\bez
&& f_{t_4}-f_{t_1t_1t_1t_1}-4p_{t_1}f_{t_1t_1}-4f_{t_1}(fu)_{t_1}-2p_{t_2}f_{t_1}-2p_{t_1}^2f-\frac{5}{3}(fu)_{t_1t_1}f-\frac{4}{3}p_{t_3}f-p_{t_1t_2}f = 0 \, ,\\
&& u_{t_4}+u_{t_1t_1t_1t_1}+4p_{t_1}u_{t_1t_1}+4u_{t_1}(fu)_{t_1}-2p_{t_2}u_{t_1}+2p_{t_1}^2u+\frac{5}{3}(fu)_{t_1t_1}u+\frac{4}{3}p_{t_3}u-p_{t_1t_2}u = 0 \, , \\
&& (p_{t_3}-uf_{t_1t_1}+u_{t_1}f_{t_1}-fu_{t_1t_1}-3p_{t_1}fu)_{t_1} = 0 \, ,
\eez
after use of (\ref{NLS}) and (\ref{AKNS+2}). Setting again a ``constant" of integration (over $t_1$) to zero, we have
\be
  p_{t_3}=uf_{t_1t_1}-u_{t_1}f_{t_1}+fu_{t_1t_1}+3f^2u^2 \, .
    \label{AKNS_p_t3}
\ee
The last system now reduces to 
\bez
&& f_{t_4}-f_{t_1t_1t_1t_1}-8fuf_{t_1t_1}-2f^2u_{t_1t_1}-6uf_{t_1}^2-4ff_{t_1}u_{t_1}-6f^3u^2=0 \, , \\
&& u_{t_4}+u_{t_1t_1t_1t_1}+8fuu_{t_1t_1}+2u^2f_{t_1t_1}+6fu_{t_1}^2+4uf_{t_1}u_{t_1}+6f^2u^3=0 \, ,
\eez
which, for imaginary $t_4$, can be reduced to the \emph{Lakshmanan–Porsezian–Daniel} (LPD) equation \cite{LPD88}, a higher order counterpart of the NLS equation.

\section{First generalized AKNS flow with $m=3$ and a 
	special choice of $J$}
\label{app:m=3_example}
We set $m=3$, $\Phi = (\Phi_{ij})$, with commutative entries, and 
choose for $J$, as a simple example, the Jordan block
\bez
    J = \left( \begin{array}{ccc} 0 & 0 & 0 \\
    	1 & 0 & 0 \\ 0 & 1 & 0 \end{array} \right) 
\eez
with zero eigenvalue. Then (\ref{genAKNS_mu->0}) becomes the following 
system of coupled Burgers-type equations,
\bez
 &&  \Phi_{12,t_2} + \Phi_{12,t_1t_1} + \frac{1}{2} (\Phi_{12}{}^2)_{t_1}
   + \Phi_{13} \, \Phi_{22,t_1} = 0 \, , \\
 && \Phi_{23,t_2} - \Phi_{23,t_1t_1} - \frac{1}{2} (\Phi_{23}{}^2)_{t_1} - \Phi_{13} \, \Phi_{22,t_1}
   = 0 \, , \\
 &&   \Phi_{13,t_2} + \Phi_{13,t_1t_1} + \Phi_{12} \, \Phi_{13,t_1}
 + \Phi_{13} \, \Phi_{23,t_1} = 0 \, , \\
 &&   \Phi_{13,t_2} - \Phi_{13,t_1t_1} - \Phi_{13} \, \Phi_{12,t_1}
 - \Phi_{23} \, \Phi_{13,t_1} = 0 \, , \\
 && -(\Phi_{11,t_2} - \Phi_{11,t_1t_1}) + \Phi_{22,t_2} + \Phi_{22,t_1t_1} - \Phi_{11,t_1} \, \Phi_{12} + (\Phi_{21}-\Phi_{32}) \, \Phi_{13,t_1} \\
 && \hspace{1cm} + (\Phi_{23}-\Phi_{12}) \, \Phi_{22,t_1} - \Phi_{13} \, \Phi_{23,t_1} = 0 \, , \\
 && -(\Phi_{12,t_2} - \Phi_{12,t_1t_1}) + \Phi_{23,t_2} + \Phi_{23,t_1t_1} - (\Phi_{11} - 2 \Phi_{22} + \Phi_{33}) \, \Phi_{13,t_1}  \\
 && \hspace{1cm}  - \Phi_{13} \, (\Phi_{11} + \Phi_{33})_{t_1} + \frac{1}{2} ( (\Phi_{12} - \Phi_{23})^2)_{t_1}  = 0 \, , \\
 && -(\Phi_{21,t_2} - \Phi_{21,t_1t_1}) + \Phi_{32,t_2} + \Phi_{32,t_1t_1} -\Phi_{12} \, \Phi_{21,t_1} + (\Phi_{11} - 2 \Phi_{22} + \Phi_{33}) \, \Phi_{22,t_1} \\
 && \hspace{1cm}  - (\Phi_{21} - \Phi_{32})  (\Phi_{12} - \Phi_{23})_{t_1} 
 - \Phi_{23} \, \Phi_{32,t_1} = 0 \, ,  \\
 && -(\Phi_{22,t_2} - \Phi_{22,t_1t_1}) + \Phi_{33,t_2} + \Phi_{33,t_1t_1} + (\Phi_{32} - \Phi_{21}) \, \Phi_{13,t_1} 
 - \Phi_{13} \, \Phi_{21,t_1}  \\
 && \hspace{1cm} + (\Phi_{12} - \Phi_{23}) \, \Phi_{22,t_1} - \Phi_{23} \, \Phi_{33,t_1} = 0 \, .
\eez
Subtracting the fourth from the third equation leads to
\bez
    ( 2 \Phi_{13,t_1} + \Phi_{12} \, \Phi_{13} + \Phi_{13} \, \Phi_{23} )_{t_1} = 0 \, .
\eez
If $\Phi_{13}=0$, the first two equations are indeed Burgers equations. 
This should give an idea of what we will meet with $m>2$ and various choices of $J$. A systematic exploration 
of the corresponding cases and reductions is beyond the scope of our present work.

\end{appendix}

\end{document}